%% file: main.tex
\pdfoutput=1
\documentclass[12pt]{article}
\usepackage[utf8]{inputenc}
\usepackage{graphicx}
\usepackage{amsmath,amssymb}
\usepackage{caption}
\usepackage{chemformula}   
\usepackage[version=4]{mhchem}
\usepackage{siunitx}     
\usepackage{subcaption}
\usepackage{textcomp}
\usepackage{newunicodechar}
\newunicodechar{−}{\textminus}
\usepackage{longtable}
\usepackage{booktabs}
\usepackage{makecell}
\usepackage{array}
\usepackage{ltablex}
\keepXColumns
\usepackage{hyperref}
\usepackage[margin=1in]{geometry}
\usepackage{float}
\usepackage{authblk}
\usepackage{setspace}
\title{Chemical Design and Discovery of Large-Bandgap Quaternary Zintl Semiconductors}

\author[1,$\dagger$]{Yagmur Coban}
\author[2,$\dagger$]{Genevieve Amobi}
\author[2,3,4,5]{Gayatri Viswanathan}
\author[6,7]{Obadiah Reid}
\author[1,4,5]{Zhenkun Yuan}
\author[2,3,*]{Kirill Kovnir}
\author[1,4,5,*]{Geoffroy Hautier}

\affil[1]{Thayer School of Engineering, Dartmouth College, Hanover, NH, USA}
\affil[2]{Department of Chemistry, Iowa State University, Ames, Iowa, USA}
\affil[3]{US Department of Energy, Ames National Laboratory, Ames, Iowa, USA}
\affil[4]{Materials Science and NanoEngineering, Rice University, Houston, TX, USA}
\affil[5]{Rice Advanced Materials Institute, Rice University, Houston, TX 77005}
\affil[6]{National Laboratory of the Rockies, U.S. Department of Energy, Golden, CO, USA}
\affil[7]{RASEI, University of Colorado Boulder, Boulder,
CO, USA}

\affil[$\dagger$]{These authors contributed equally to this work.}
\affil[*]{Corresponding authors: kovnirlab@gmail.com, 
geoffroy.t.f.hautier@dartmouth.edu}

\date{}  

\begin{document}
\maketitle

\clearpage  
\begin{abstract}
Ternary $\ch{AM2P2}$ Zintl phosphides in the \ch{CaAl2Si2} structural prototype have emerged as promising optoelectronic materials, showing good optical absorption, stability, and long carrier lifetimes. However, within this class of materials, there is interest in identifying compounds with larger direct bandgaps ($>1.8$ eV), for instance, for top-cell solar absorbers. Targeting larger bandgap Zintl materials, we explore a new quaternary chemical space derived from the \ch{AM2P2} prototype structures by aliovalent substitution, replacing the A-site with an alkali element and the two M-sites with a charge-balanced combination of divalent and trivalent cations to form $\mathrm{AMM^{\prime}P_2}$ (A=Na, K, Rb, Cs; M = Mg, Ca, Zn, Cd; $\mathrm{M^{\prime}}$ = Al, Sc, Ga, In) compounds. Through first-principles computational screening, we predict 46 new $\mathrm{AMM^{\prime}P_2}$ quaternaries with good computed thermodynamic stability,  many of which exhibit large bandgaps. Among the predicted compounds, \ch{NaZnAlP2} stands out as it combines a large bandgap with earth-abundant elements and favorable intrinsic defect properties. Through solid-state synthesis guided by \textit{in situ} powder X-ray diffraction, we synthesize the novel \ch{NaZnAlP2} and establish an optimized route for obtaining phase-pure powders. Our diffuse reflectance measurements confirm the large bandgap (2.18 eV) for this novel quaternary material, and the initial results indicate that it shares the good stability and long carrier lifetime observed in ternary Zintl phosphides.  A few other predicted quaternary Zintl materials are synthesized as well: \ch{KZnAlP2}, \ch{KZnInP2}, and \ch{NaMgInP2} with bandgaps ranging from 1.5 eV to 2.4 eV. Our work unveils a new family of alkali-based quaternary $\mathrm{AMM^{\prime}P_2}$ materials with promising optoelectronic properties for photovoltaic applications, especially tandem solar cells, and highlights how combining theoretical screening and experiments can lead to the discovery of novel functional materials.

\end{abstract}

\clearpage 

\section{Introduction}
Materials with strong optical absorption and long carrier lifetimes are central to the development of next-generation photovoltaic and optoelectronic technologies, including solar cells, LEDs, and photodetectors \cite{kirchartz2025state,wang2022cation,sun2024device,yuan2026long,kumar2023photodetector}. Recently, through high-throughput calculations, Yuan et al. \cite{yuan2024discovery} identified  \ch{CaAl2Si2}-type \ch{BaCd2P2}, whose layered structure is composed of edge- and corner-sharing [\ch{CdP4}] tetrahedra that form [\ch{Cd2P2}]  slabs separated by Ba atoms, as a long-carrier-lifetime single-junction solar absorber \cite{yuan2024discovery,quadir2024low}. \ch{BaCd2P2} showed a bandgap of 1.4 eV, and very long carrier lifetimes ranging from approximately 30 ns in powder samples to 300 ns in single crystals \cite{kassa2025bacd2p2}. Following \ch{BaCd2P2}, a series of isostructural phosphides (i.e., \ch{CaZn2P2}, \ch{SrZn2P2} and \ch{CaCd2P2}) have shown promising optoelectronic properties not only as powders but also as thin films \cite{quadir2024low, dugu2026thin, esparza2026cacd2p2}. With an eye on the use of these materials in a top cell for tandem solar cells \cite{yu2016selecting,karade2025opportunities,he2025top}, a comprehensive computational mapping of ternary \ch{AM2P2} compounds (A = Ca, Sr, Ba, Yb, Mg; M = Zn, Cd, Mg) showed that the bandgap could be increased, but it was challenging to keep it direct \cite{pike2025map}. Bandgap tuning through alloying on the M site has been explored as one strategy to access the desired range, with Mg-Cd alloys such as  $\ce{Ca(Cd_{0.8}Mg_{0.2})2P2}$  approaching the 1.8 eV bandgap targeted for Si-based tandem top cells while retaining a direct transition \cite{pike2026alloying}. Unfortunately, this alloy has yet to be synthesized.

Here, we pursue an alternative strategy for increasing the bandgap of \ch{AM2P2} Zintl phosphides by increasing the electronegativity difference between the A-site cation and the anionic framework \cite{jaffe1984theory,di1997semiempirical}. Following this design principle, we explore quaternary compounds with the general formula of $\mathrm{AMM^{\prime}P_2}$ (A = Na, K, Rb, Cs; M = Mg, Ca, Zn, Cd; $\mathrm{M^{\prime}}$ = Al, Sc, Ga, In). These compositions were generated by replacing the divalent alkaline-earth metal on the A site with a less electronegative monovalent alkali metal, while partially introducing a trivalent cation on the M site to maintain charge balance. We hypothesize that this aliovalent substitution will widen the bandgap while preserving the favorable optoelectronic characteristics of the \ch{AM2P2} family, including intrinsic defect tolerance, long carrier lifetimes, strong optical absorption, and dispersive electronic bands associated with low carrier effective masses \cite{yuan2024discovery,quadir2024low,esparza2026cacd2p2,kassa2025bacd2p2}. We combine first-principles calculations of thermodynamic stability and electronic structure across the $\mathrm{AMM^{\prime}P_2}$ chemical space with targeted experimental synthesis and characterization. Our calculations reveal a broad range of stable alkali-based quaternaries with bandgaps extending to approximately 2.3 eV. We focus experimentally on the predicted compound \ch{NaZnAlP2}, for which we report synthesis, crystal structure, thermal and environmental stability, optical properties, and carrier-lifetime measurements. We additionally confirm the formation of three other predicted phases, \ch{KZnAlP2}, \ch{KZnInP2}, and \ch{NaMgInP2}. Together, these results establish alkali-based quaternary phosphides as an experimentally-accessible materials family and demonstrate that aliovalent substitution provides a viable route toward large-bandgap Zintl semiconductors relevant to tandem photovoltaic applications.

\section{Results \& Discussion}
\subsection*{Computational Exploration of the Alkali-based Quaternary \ce{AMM\textquotesingle P2} Solar Absorbers}

\begin{figure}[H]
  \centering
\includegraphics[height=8.5 cm]{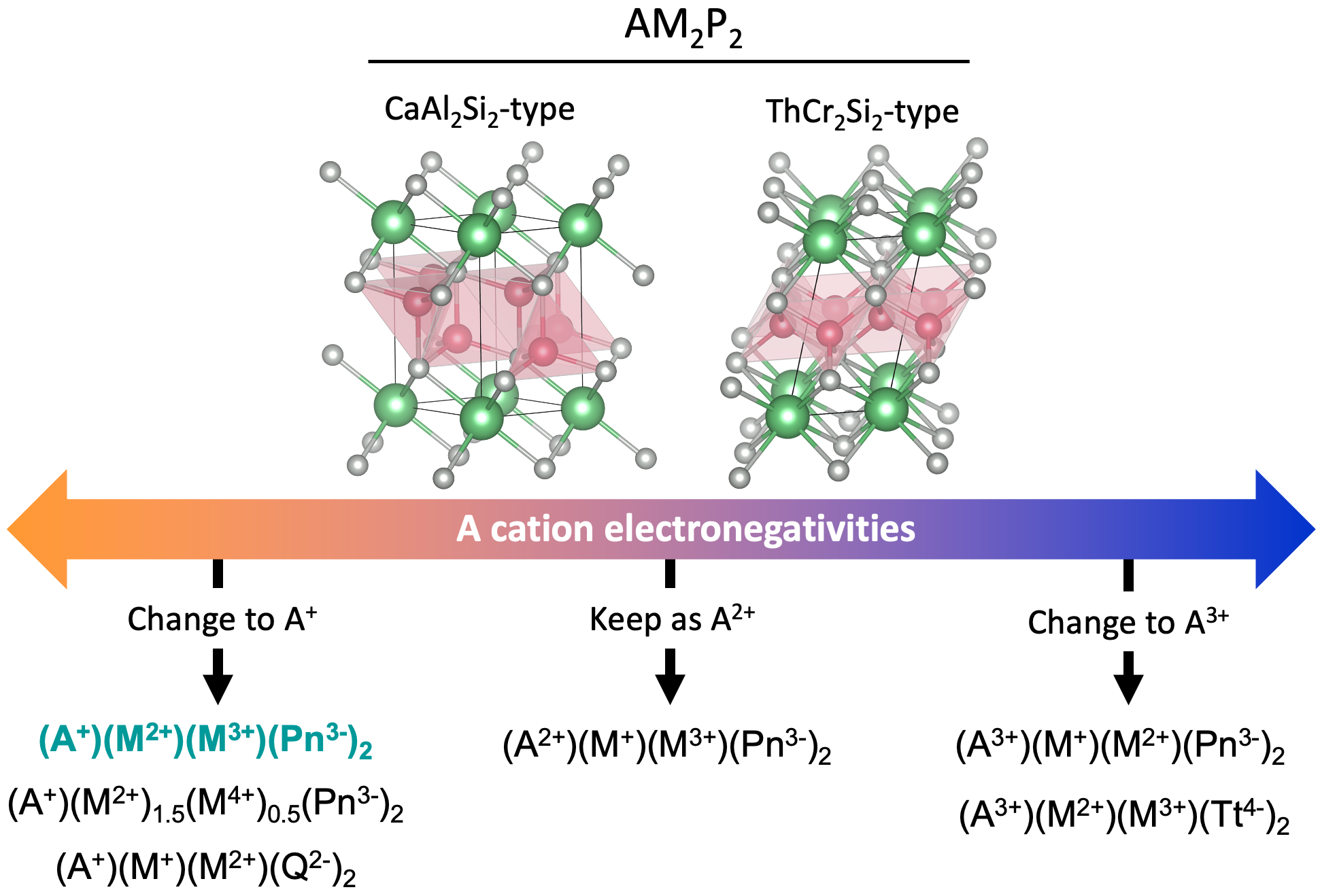}%
    \label{fig:stability}
    \caption{Summary of charge-balanced quaternary $AMM'X_2$ combinations that can be derived from the \ch{AM2P2} chemical space by varying the nominal oxidation state of the $A$ cation. The color bar indicates the electronegativity of the $A$-site element, where electronegativity increases from the left to right side. The two main structure types that form for \ch{AM2P2} compositions, \ch{CaAl2Si2} and \ch{ThCr2Si2}, are shown. Green atoms represents A, red atoms represents M, and grey atoms represents P. $Pn$, $Tt$, and $Q$ denote pnictogens, tetrels, and chalcogens, respectively. The chemical space investigated in this work is highlighted in cyan. }
\end{figure}

Starting from the \ch{AM2P2} Zintl phase, various charge-balanced quaternary $\mathrm{AMM^{\prime}X_2}$ combinations can be derived by varying the nominal oxidation state of the A and X sites and adjusting the M and $M^{\prime}$ sites accordingly., as shown in Fig. 1. We hypothesize that substituting alkaline earth metals with less electronegative alkali metals on the A site will widen the bandgap by increasing the electronegativity contrast between the cations and framework. Hence, we screened a series of 64 different $\mathrm{AMM^{\prime}P_2}$ (A=Na, K, Rb, Cs; M = Mg, Ca, Zn, Cd; $\mathrm{M^{\prime}}$ = Al, Sc, Ga, In) compositions, where M metals are divalent and M' metals are trivalent. To the best of our knowledge, no alkali-based $\mathrm{AMM^{\prime}P_2}$ quaternary compounds have been reported experimentally before. In the Inorganic Crystal Structure Database (ICSD), most reported trigonal 1112 quaternaries have  nominal charge combinations of $(A^{3+})(M^{+})(M^{2+})(Pn^{3-})_2$ and $(A^{+})(M^{+})(M^{2+})(Q^{2-})_2$, where Pn and Q denote pnictogens and chalcogens, respectively. A comprehensive list of \ch{CaAl2Si2}-type quaternary compounds reported in the ICSD database with these combinations can be found in the SI. 

Substituting a divalent and a trivalent metal for the two available tetrahedral M sites in the \ch{CaAl2Si2}-type \ch{AM2P2} structure yields a hypothetical non-centrosymmetric $P3m1$ structure, as shown in Fig. 2a. However, other orderings of +2 and +3 cations are possible within this crystal structure. To explore this, we considered a \(2 \times 1 \times 1\) supercell (10 atoms) and found three plausible cation orderings, as shown in Fig. S1. We realized that a specific ordering of +2 and +3 cations in the $P2/m$ structure shown in Fig. 2b is preferred energetically over the other orderings considered. This preference, where the total bond strength of the M/$\mathrm{M^{\prime}}$ cations surrounding each P balances its formal charge of $-3$, can be rationalized by the octet rule. Among the considered ordered models, this condition is satisfied only by the $P2/m$ structure (Fig. S2). In addition to the \ch{CaAl2Si2}-type structure, the \ch{ThCr2Si2}-type structure, which crystallizes in the \textit{I}4/\textit{mmm} space group, is another common structure type for \ch{AM2P2} Zintl compounds and their derived quaternaries \cite{shatruk2019thcr2si2,sarkar2024bacu}. Therefore, we also evaluated each $\mathrm{AMM^{\prime}P_2}$ composition in an ordered $I\bar{4}m2$ structure derived from the \ch{ThCr2Si2}-type parent structure (see Fig. 2c).  Bärnighausen trees illustrating the symmetry relationships of \(P\bar{3}m1 \rightarrow P2/m\) and \(I4/mmm \rightarrow I\bar{4}m2\) are provided in Figs. S3 and S4, respectively. 

Fig. 2d shows the computed thermodynamic stability of the $\mathrm{AMM^{\prime}P_2}$ compounds, quantified by the energy above the convex hull, $E_\text{hull}$, relative to competing phases in the Materials Project \cite{jain2013commentary,horton2025accelerated}. For phases on the convex hull, we report the inverse $E_\text{hull}$ as a negative value, indicating the extent to which a phase lowers or ``breaks,' the hull, and whether it is strongly or only mildly stable relative to competing phases. The thermodynamic analysis presented here was performed at 0 K and, therefore, does not account for entropic effects. Among the 64 possible compositions, 33 compounds are thermodynamically stable, with negative $E_\text{hull}$ values, while 13 compounds are slightly above the hull, with $E_\text{hull}$ values below 35 meV/atom (see Table S1). We note that compounds slightly above the hull in our analysis may be experimentally stable when finite-temperature effects, such as vibrational and configurational entropy, as well as typical DFT errors, are taken into account \cite{sun2016thermodynamic,hautier2012accuracy}. Our analysis shows that, generally, alkali-based $\mathrm{AMM^{\prime}P_2}$ phosphides preferentially adopt the octet-rule-satisfying $P2/m$ structure, which is derived from the \ch{CaAl2Si2}-type parent structure, as the 0 K ground state, in conmparison to the  other competing prototypes considered. We note that cation disorder is probable during synthesis at typical solid-state reaction temperatures (500 to 1000°C), as the orderings in $P3m1$ are only slightly higher in energy compared to the octet-rule-satisfied $P2/m$ phase  (Table S1). The DFT-relaxed lattice parameters and unit-cell volumes of the computed compounds are reported in Table S2. 

Fig. 2e shows the bandgaps of the 46 compounds within 35 meV/atom of the hull, calculated using the Heyd–Scuseria–Ernzerhof (HSE) hybrid functional. The calculated bandgaps span a wide range from 0.86 eV (\ch{CsCdGaP2}) to 2.24 eV (\ch{CsMgScP2}), with the majority of the compounds exhibiting bandgaps exceeding 1.5 eV. These results corroborate our hypothesis that a large bandgap is statistically promoted by the presence of an alkali at the A site. The following ten compounds show direct bandgaps greater than 1.5 eV: \ch{NaZnGaP2}, \ch{NaZnInP2}, \ch{NaZnAlP2}, \ch{KCdAlP2}, \ch{KZnInP2},
\ch{KZnAlP2}, \ch{RbCdAlP2}, \ch{RbZnInP2}, \ch{RbZnAlP2}, and \ch{CsZnInP2}. This highlights their significant potential as top-layer absorbers for tandem solar cells. Except for \ch{AMScP2} analogs, other compounds with indirect bandgaps mostly possess a narrow energy separation between their indirect and direct transitions (see Table S3). In general, our bandgap calculations show that most of the compounds have promising bandgaps for single-junction or multi-junction solar absorbers. We note, however, that all these computations are performed on 
ordered derivatives of the parent prototype structures, and we expect the likely disorder on the M/$\mathrm{M^{\prime}}$ cation sites to influence the bandgap of experimentally synthesized samples \cite{chen2021origin,greenaway2022zinc,cordell2022bandgap,lany2017monte,ke2024first,makin2019alloy,wang2022cation}.

\begin{figure}[H]
  \centering
\includegraphics[height=12.5cm]{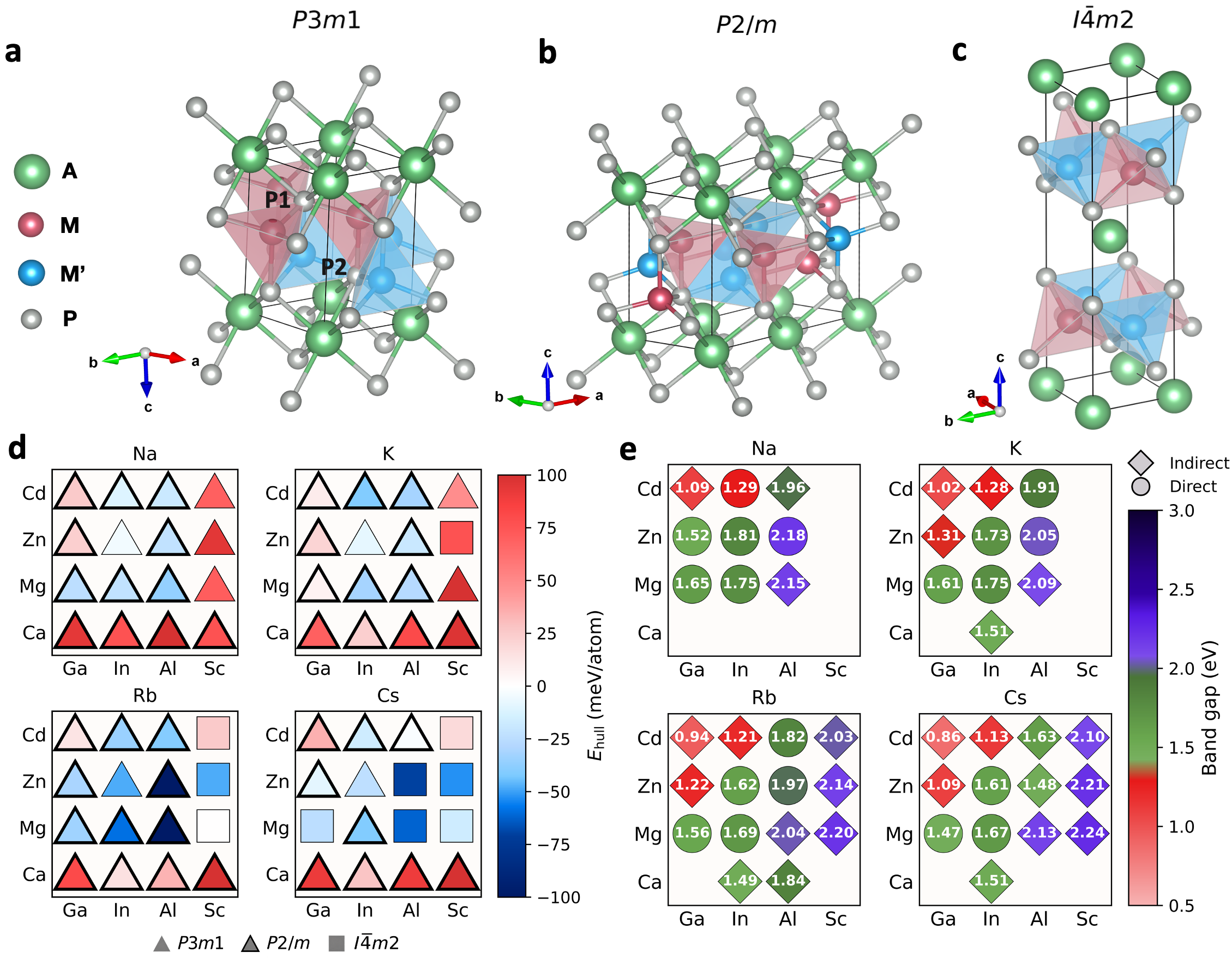}%
    \label{fig:prototypes}
    \caption{Representations of three competing crystal structure prototypes for $\mathrm{AMM^{\prime}P_2}$: a) $P3m1$, b) $P2/m$, and c) $I\bar{4}m2$, respectively. Red and blue polyhedra depict M- and M'-centered tetrahedra, respectively. P1 and P2 represent two different phosphorus sites in the $P3m1$ structure. d) Predicted thermodynamic stability of $\mathrm{AMM^{\prime}P_2}$ (A=Na, K, Rb, Cs; M = Mg, Ca, Zn, Cd; $\mathrm{M^{\prime}}$ = Al, Sc, Ga, In) compounds in their ground state using PBE-calculated formation energies. Here, triangles, bold triangles, and squares denote the $P3m1$, $P2/m$, and $I\bar{4}m2$ phases, respectively. e) HSE-calculated bandgaps for the 46 structures that are stable and metastable within 35 meV of the convex hull. Diamonds and circles indicate indirect and direct computed bandgaps, respectively. For materials with nearly degenerate direct and indirect transitions ($\Delta E \leq 0.02$ eV), only the direct transition energies are presented in the figure. Both direct and indirect bandgaps, are reported in Table S3. In both panels (d) and (e), the compositions are arranged in order of decreasing electronegativity for the elements, as greater differences in electronegativity tend to widen the bandgap. Therefore, each matrix's bottom-right corner is expected to highlight the highest calculated bandgap for the respective A cation.}
\end{figure}
\subsection*{Band structure and defects in \ch{NaZnAlP2}}

Among our list of stable \textbf{$\mathrm{AMM^{\prime}P_2}$} compounds, \ch{NaZnAlP2} stands out due to its stability, earth-abundance, non-toxicity, and attractive computed direct 2.18 eV bandgap. Fig. 3a shows the HSE band structure of \ch{NaZnAlP2} calculated in the $P2/m$ ground-state structure. Other octet-rule-violating orderings of \ch{NaZnAlP2} are predicted to be around 10 meV/atom higher in energy than the ground-state structure (see Fig. S1), indicating that  Zn/Al crystallographic disorder is probable during high-temperature synthesis. To probe the effect of cation disorder on the electronic properties, we computed the band structure of the octet-rule-violating $P3m1$ structure (Fig. 3b). An indirect bandgap of 1.86 eV is observed, while a direct transition appears at 2.18 eV. Fig. 3c compares the density of states (DOS) of both ordered models, in which variation in local coordination leads to a broadening of the conduction bands near the band edges in the $P3m1$ phase relative to the ground state \cite{cordell2022bandgap,lany2017monte,schnepf2020utilizing,makin2019alloy,ke2024first}.  Specifically, the conduction-band minimum (CBM) in $P3m1$ is primarily derived from mixed Al-s and Zn-s states, whereas the CBM of the ground-state structure is dominated by Zn-s orbitals. This mixed cation-s character at the CBM in the $P3m1$ phase indicates more delocalized conduction-band states and enhanced band broadening, which correlates with the reduction of the bandgap relative to the ground state. In all cases, the valence-band edge is dominated by P-p states, consistent with covalent P-M bonding. These findings suggest that the electronic properties of \ch{NaZnAlP2} are sensitive to cation ordering; therefore, more advanced methods, such as Monte Carlo simulations, may be needed to assess the bandgap accurately.

Beyond the electronic bandgap, a semiconductor's practical performance is also governed by its intrinsic defect properties. The absence of deep defects is especially important for emerging photovoltaic materials, as such defects can introduce trap states that act as recombination centers and reduce carrier lifetimes and device efficiency \cite{shockley1952statistics,hall1952electron,queisser1998defects,blank2017selection,das2020deep}. In this context, the ternary \ch{AM2P2} Zintl phosphides generally exhibit good defect tolerance, resulting in long carrier lifetimes \cite{kassa2025bacd2p2,yuan2024discovery,quadir2024low}. To assess whether \ch{NaZnAlP2} exhibits similar defect tolerance, we computed the formation energies of intrinsic defects. Figs. 3d and 3e show the calculated defect formation energies as a function of the Fermi level under P-poor and P-rich conditions, respectively. These calculations were performed using the HSE06 functional, considering the $P3m1$ phase. 
 
In the ternary $AM_2\mathrm{P}_2$ ($M=\mathrm{Cd},\mathrm{Zn}$) Zintl phosphides, cation–anion antisites are the most likely deep recombination-active defects; however, due to their high formation energies, their concentrations are expected to remain low \cite{yuan2024discovery,quadir2024low,dugu2026thin}. In \ch{NaZnAlP2}, the $P_{\text{Zn}}$, $P_{\text{Al}}$, $Zn_{\text{P}}$ and $Al_{\text{P}}$ cation-anion antisites also exhibit high formation energies ($>$1.0 eV), similar to the ternary $AM_2\mathrm{P}_2$ ($M=\mathrm{Cd},\mathrm{Zn}$).  The only notable low-formation-energy defects are $Zn_{\text{Al}}$ and $Al_{\text{Zn}}$. This alludes that Al/Zn cation disorder is likely in this material and suggests that a complete picture of defect behavior may require a more advanced theoretical treatment of disorder \cite{chen2021origin}.  Overall, our defect calculations indicate that \ch{NaZnAlP2} preserves some of the favorable defect behavior observed in the ternary $AM_2\mathrm{P}_2$ ($M=\mathrm{Cd},\mathrm{Zn}$) phosphides. The transition levels can be found in Table S4.

\begin{figure}[H]
  \centering
\includegraphics[height=11
cm]{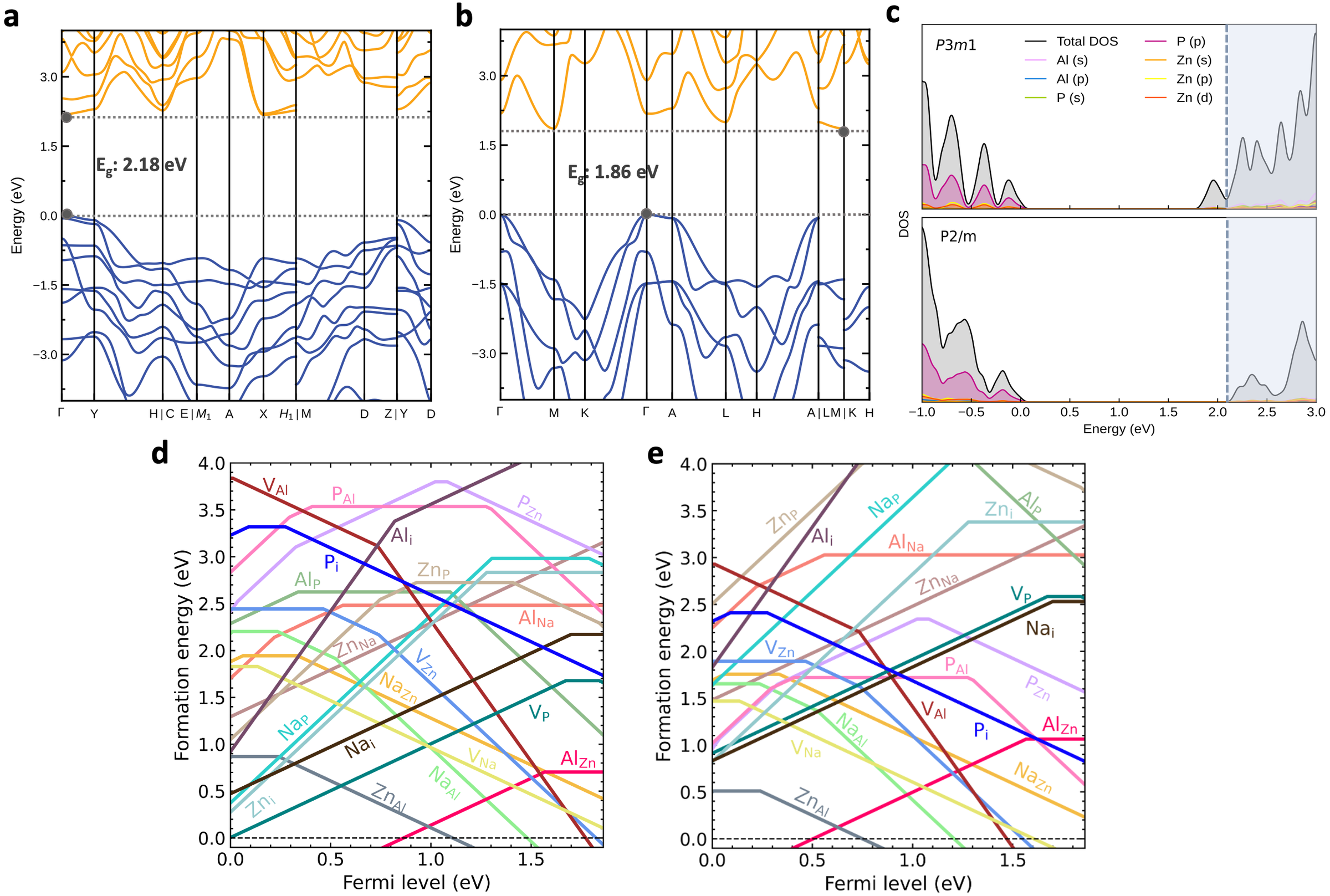}%
    \label{fig:NaZnAlP2}
    \caption{HSE electronic band structure of \ch{NaZnAlP2} in the a) $P2/m$ and b) $P{3}m1$ structures. c) Partial density of states (DOS) of both the $P{3}m1$ and $P2/m$  phases, respectively. HSE-calculated defect formation energies as a function of Fermi level under d) P-poor and e) P-rich conditions.  }
\end{figure}

Together, our computational results identify \ch{NaZnAlP2} as a promising, earth-abundant, large-bandgap semiconductor of interest as a top-cell solar absorber. Following these theoretical results, we next focus on the synthesis and characterization of \ch{NaZnAlP2}, including its crystal structure, optical bandgap, and thermal and environmental stability. We also provide the first results on the synthesis of novel \ch{KZnAlP2}, \ch{KZnInP2}, and \ch{NaMgInP2}.

\subsection*{\textit{In situ} PXRD-guided Synthesis of \ch{NaZnAlP2} }

Initial \textit{ex situ} attempts to synthesize \ch{NaZnAlP2} were plagued by admixtures, such as crystals of \ch{NaZn4P3} and \ce{\textit{m}-ZnP2} or by minor amounts of binary AlP, as determined by powder X-ray diffraction (PXRD). \ch{NaZn4P3} is a previously unreported compound, and its crystallographic information is provided in  Table S6. To determine the thermal window in which \ch{NaZnAlP2} forms and remains stable, we performed a synchrotron-based variable-temperature \textit{in situ} PXRD experiment at the National Synchrotron Light Source II at Brookhaven National Laboratory (NSLS-II BNL), starting from a nominal \ch{NaP2} precursor (see Methods), Zn, and Al powders as shown in Fig. 4a. This approach provides direct insight into the reaction pathway by identifying the onset of crystallization, the evolution of intermediate phases, and the temperature range where competing phases emerge.  

At room temperature, diffraction peaks corresponding to the crystalline starting materials, i.e., elemental Zn, elemental Al, and \ch{Na3P11}, were observed. Upon heating, a \ch{NaZnP} intermediate begins to form at 474 °C, while the starting reagents undergo melting until approximately 636 °C. At this temperature, the target phase, \ch{NaZnAlP2}, begins to crystallize. Although several unidentified transient phases appear between 636 °C  and 776 °C, \ch{NaZnAlP2} continues to grow in intensity and becomes the major crystalline phase by the maximum temperature, 900 °C. During cooling, additional reflections corresponding to \ch{AlP} and the previously unreported \ch{NaZn4P3} phase appeared. At the same time, reflections from \ch{NaZnAlP2} continued to grow in intensity, indicating that the crystallization of \ch{NaZnAlP2} competes with secondary phase formation upon cooling. This behavior is consistent with laboratory syntheses, which often yielded the target phase together with segregated \ch{NaZn4P3} crystals and, in some cases, \ch{AlP} in the bulk powder. This indicates that the yield of \ch{NaZnAlP2} is limited by secondary reactions that occur as the system cools down. Notably, the \textit{in situ} PXRD data provided insight into the formation of the impurity phases that were observed in the \textit{ex situ} samples.

Leveraging these insights, phase-pure \ch{NaZnAlP2} powders were synthesized\textit{ ex situ} in a two-step reaction: the elements were quickly heated to 850 °C for a short time to homogenize the reactants, then the obtained powder was ground and annealed a second time at 750 °C for 72 h. During our synthetic optimization of \ch{NaZnAlP2}, we observed that an additional annealing step at 750 °C, or using smaller Al flakes instead of Al chunks as elemental precursors,  reduces AlP binary impurities. To further prevent the formation of AlP, less than stoichiometric amounts of Al (0.85, 0.90, and 0.95 equivalents) may be used (Fig. 4b). The highest phase purity was achieved using 0.85 equivalents of Al, as confirmed by Rietveld refinement (Fig. S6). DSC measurements were used to optimize the reaction profiles and determine appropriate thermal treatments, as detailed in the SI.

In addition to a direct reaction of the elements, we explored alternative synthesis routes to achieve \ch{NaZnAlP2}, by starting from binary and ternary phosphide precursors. These precursor-based routes mitigated the direct handling of alkali metals, a safer and more facile synthetic approach overall. A summary of the various reaction pathways explored and corresponding phase analyses are provided in Table S7. Using a pre-reacted binary \ch{NaP2} enabled reactions under milder and more controlled conditions. Reacting the ternary compound \ch{NaZnP}, which was observed as an intermediate in the \textit{in situ} PXRD experiment, with Al and P promoted direct formation of the quaternary target phase. However, both these approaches resulted in the occasional formation of secondary phases, such as \ch{NaZn4P3} and \ch{AlP}, alongside the target phase \ch{NaZnAlP2} (Figs. S7-S8). A mixture of ternary Na-Zn-P and Na-Al-P could also be used to form \ch{NaZnAlP2}, probably aided by favorable reactions between these intermediate phases (Fig. S9). Although only elemental synthesis of \ch{NaZnAlP2} was optimized to produce phase-pure powder samples, these alternative routes demonstrate that complex Zintl phosphides can be accessed through different precursor combinations. This flexibility in precursor selection may provide a safer and more general strategy for synthesizing quaternary phosphides by reducing, or in some cases entirely avoiding, the use of highly reactive elemental alkali metals. Further, the diversity and varying reactivity of these synthetic routes may open avenues for systematic exploration of thin-film synthesis of \ch{NaZnAlP2} and related phases as solar absorbers.

\subsection*{Structure Determination of \ch{NaZnAlP2}}

Single crystal X-ray diffraction (SCXRD) revealed that \ch{NaZnAlP2} crystallizes in the \ch{CaAl2Si2}-type parent structure, which is isostructural with the reference compound \ch{BaCd2P2} \cite{yuan2024discovery}. In this structure, Zn and Al atoms share the same crystallographic site with equal (50\%:50\%) occupancies, indicating random atomic mixing in the average structure, as shown in Fig. 4c. Although first-principles calculations at 0 K suggested an ordered $P2/m$ ground state, other cation orderings were found to be close in energy, indicating that configurational disorder would be likely at high temperature. The experimentally observed mixed Zn/Al occupancy is consistent with this picture. The calculated diffraction pattern based on the SCXRD structure agrees well with the experimental PXRD patterns, with no detectable secondary-phase reflections, as shown in Fig. 4b, thereby supporting the phase purity of the synthesized powder.

\begin{figure}[H]
  \centering
\includegraphics[height=5.7cm]{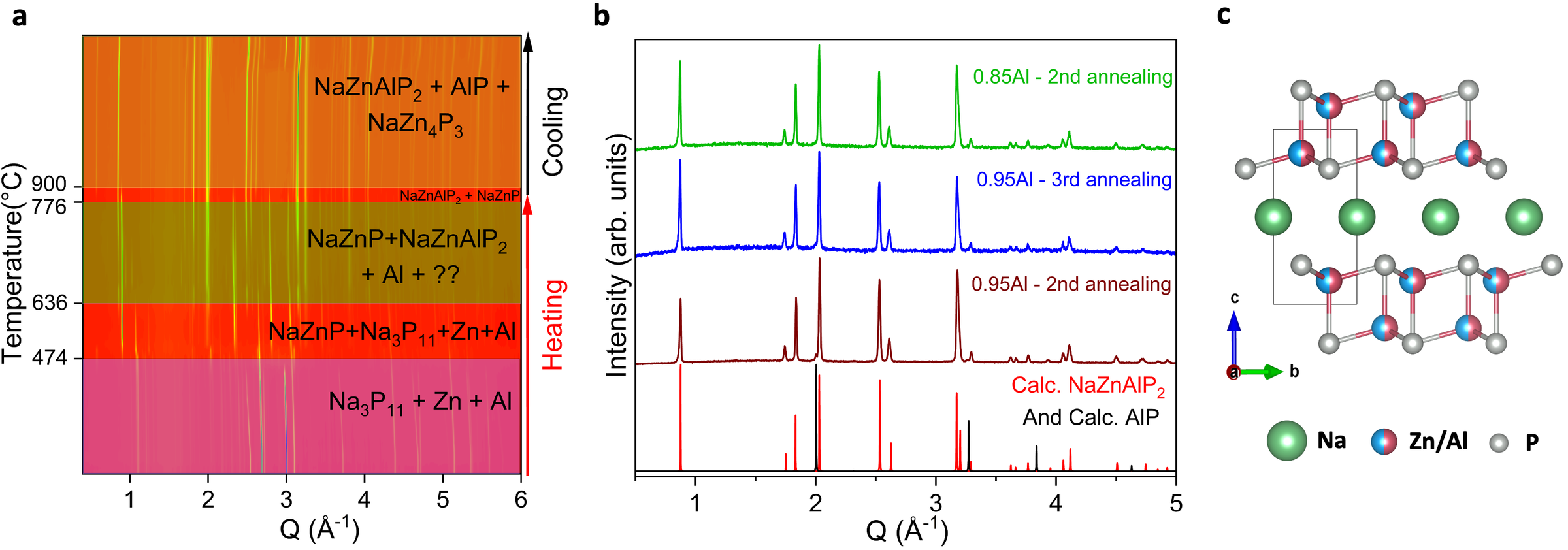}%
    \label{fig:experimental results of NaZnAlP2}
    \caption{ a) Contour plot of temperature-dependent \textit{in situ} PXRD data collected at beamline 28-ID-2-D at NSLS-II BNL, showing the formation of \ch{NaZnAlP2}  at 636°C upon heating. The phase persists up to the maximum reaction temperature of 900°C and throughout the  cooling segment. The crystalline phases observed in each temperature range are indicated on the right side of the plot. Unindexed diffraction peaks were observed in the 636–776°C range and are denoted by the question marks. b) Comparison of lab PXRD patterns for \textit{ex situ }synthesis of \ch{NaZnAlP2} against the calculated patterns of \ch{NaZnAlP2} (red) and AlP (black). Patterns are labeled with the nominal stoichiometry of Al and the number of annealing steps. c) The crystal structure of cation-disordered \ch{NaZnAlP2}, as determined by SCXRD, viewed down the \textit{a}-direction.  }
\end{figure}

\subsection*{Optoelectronic Properties of \ch{NaZnAlP2}}

We further evaluated the optical bandgap and the lifetime of the synthesized \ch{NaZnAlP2} powder using diffuse reflectance spectroscopy (DRS) and time-resolved microwave conductivity (TRMC), respectively. The greenish-yellow color of the synthesized powder (the brown appearance in the image is due to lighting and the microscope camera), shown in Fig. 5a, provides a qualitative indication of visible-light absorption, consistent with the DRS measurements. As shown in Fig. 5b, \ch{NaZnAlP2} exhibits indirect and direct bandgaps of 2.18 eV and 2.51 eV, respectively. The large bandgap agrees with the general computed tendency that $\mathrm{AMM^{\prime}P_2}$ quaternary phosphides could lead to bandgaps above 1.5 eV. While the computed bandgap in the $P2/m$ structure (2.18 eV) and the experimental indirect bandgap are in very good agreement, we note that the nature of these bandgaps is different. The $P2/m$ ground-state HSE computation shows a direct bandgap, while the experiment shows a large 300 meV difference between direct and indirect bandgaps. To address questions about the use of the typical 25\% exact-exchange parameter, we tuned the fraction of exact exchange to enforce Koopmans' condition following the approach of Bischoff et al.\cite{bischoff2019adjustable}. However, we did not find large deviations from the standard 25\% mixing parameter (Fig. S10). 

Motivated by the very long carrier lifetime found in ternary Zintl phosphides, ranging from 10 ns to 300 ns, we next examined photoexcited carrier dynamics in \ch{NaZnAlP2} using TRMC \cite{savenije_revealing_2013, reid_quantitative_2017,hempel_predicting_nodate, reid_conductivity_2026}. Fig. 5c shows the TRMC transients measured under 532 nm laser excitation. Global biexponential fitting of the fluence-dependent TRMC data reveals two characteristic decay lifetimes, $\tau_1 = 44.2$ ns and $\tau_2 = 1.38~\mu\mathrm{s}$. While more careful characterization will be necessary to understand the exact nature of these two processes, we note that both are long and in the range or even exceeding ternary Zintl phosphides and other inorganic photovoltaic materials \cite{metzger2008long,li2022unveiling}. These preliminary results align with our defect computations and indicate that it is likely that the alkali-based Zintl phosphides have similar defect-tolerance to their ternary counterparts.

\subsection*{Thermal and Environmental Stability of \ch{NaZnAlP2}}

Thermal and environmental stabilities of solar absorbers are important for practical deployment, as illustrated by the inherent limitations of halide perovskites in this respect  \cite{zhang2020intrinsic,senocrate2019thermochemical,pei2025stability}. \ch{NaZnAlP2} shows promising stability. Differential scanning calorimetry (DSC) experiments performed under vacuum revealed a high melting point exceeding 1000~$^\circ$C, indicating substantial thermal robustness (Fig. 5d). This high melting behavior is consistent with a rigid, strongly bonded framework that resists thermal decomposition, but also suggests that crystal growth using conventional flux or self-reaction conditions may be challenging. The thermal stability of \ch{NaZnAlP2} was further investigated by thermogravimetric analysis coupled with DSC (TG--DSC) measurements, performed in an open crucible under air (Fig 5e). \ch{NaZnAlP2} remains stable up to approximately 300~$^\circ$C, after which a gradual mass increase is observed together with weak features in the DSC curve. These changes are consistent with slow oxidation, likely initiated at the powder surface. Rapid oxidation and decomposition occur at much higher temperatures, near 875~$^\circ$C, as indicated by a sharp mass increase and a pronounced DSC event. Beyond its resistance to heat, \ch{NaZnAlP2} exhibits notable environmental durability (Fig. 5f). PXRD measurements confirm that the material remains structurally unchanged after one month of exposure to ambient conditions. In addition, no structural degradation was observed after immersion of the \ch{NaZnAlP2} sample in water for up to two weeks .

\begin{figure}[H]
    \centering
    \includegraphics[height=9cm]{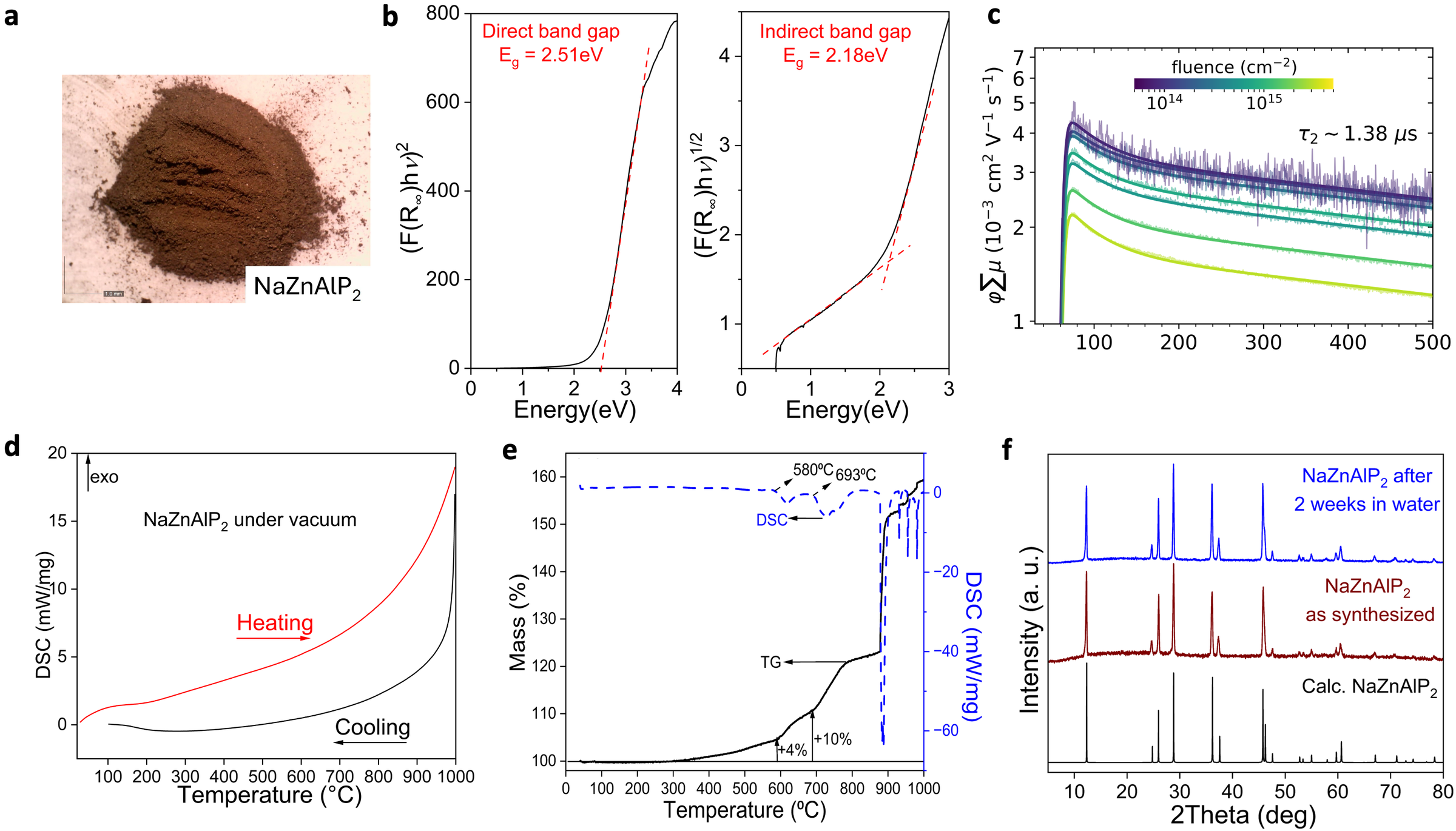}
    \caption{Thermal and optical properties of \ch{NaZnAlP2}. a) Photograph of synthesized polycrystalline \ch{NaZnAlP2} powder. b) Tauc plots obtained from UV-Vis DRS depicting direct and indirect observed transitions of 2.51 eV and 2.18 eV, respectively. c) Fluence-dependent TRMC transients measured using 532 nm laser excitation. d) DSC thermogram for sample  under vacuum during heating and cooling cycles. e) TG-DSC measured in air showing mass change (black solid line) and heat flow (blue dashed line) as a function of temperature. f) PXRD patterns of \ch{NaZnAlP2} powder before and after immersion in water for 2 weeks.}
\end{figure}

\subsection*{Other Compositional Analogs: \ch{KZnAlP2}, \ch{KZnInP2} and \ch{NaMgInP2}}


We also synthesized three other computationally predicted quaternary $\mathrm{AMM^{\prime}P_2}$ compounds, \ch{KZnAlP2}, \ch{KZnInP2}, and \ch{NaMgInP2}, from elements to corroborate their thermodynamic stability, crystal structure, and optical bandgap. Rietveld refinements on PXRD data, shown in Figs. 6a-c, indicate that these compositions also crystallize in the \ch{CaAl2Si2}-type, with $>80\%$ yield of the target quaternary compositions (refined lattice parameters are listed in Table S8). While these unoptimized reactions yielded significant amounts of \ch{AlP} and \ch{InP} impurities, systematic variation of reaction profiles and precursors may promote phase-pure synthesis. In any case, our work confirms the existence of three additional alkali-based quaternary phosphides in the \ch{CaAl2Si2}-type, leading to a total of four new phases reported herein. Diffuse reflectance measurements, as shown in Fig. 6d, reveal the optical bandgaps, which can be compared with theoretical results (choosing the $P2/m$ ground-state structures). Both \ch{KZnInP2} and \ch{NaMgInP2} present direct bandgaps of 1.8 eV and 1.5 eV in very close agreement with the HSE bandgap of 1.75 eV and 1.56 eV. \ch{KZnAlP2} shows an indirect bandgap of 2.1 eV and a direct bandgap of 2.38 eV, close to the HSE bandgap of 2.05 eV. We note that the experimental bandgap of 1.8 eV for \ch{NaMgInP2} is well suited for use as a top-cell absorber in a silicon-based tandem solar cell \cite{he2025top}.

\begin{figure}[H]
    \centering
    \includegraphics[height=9cm]{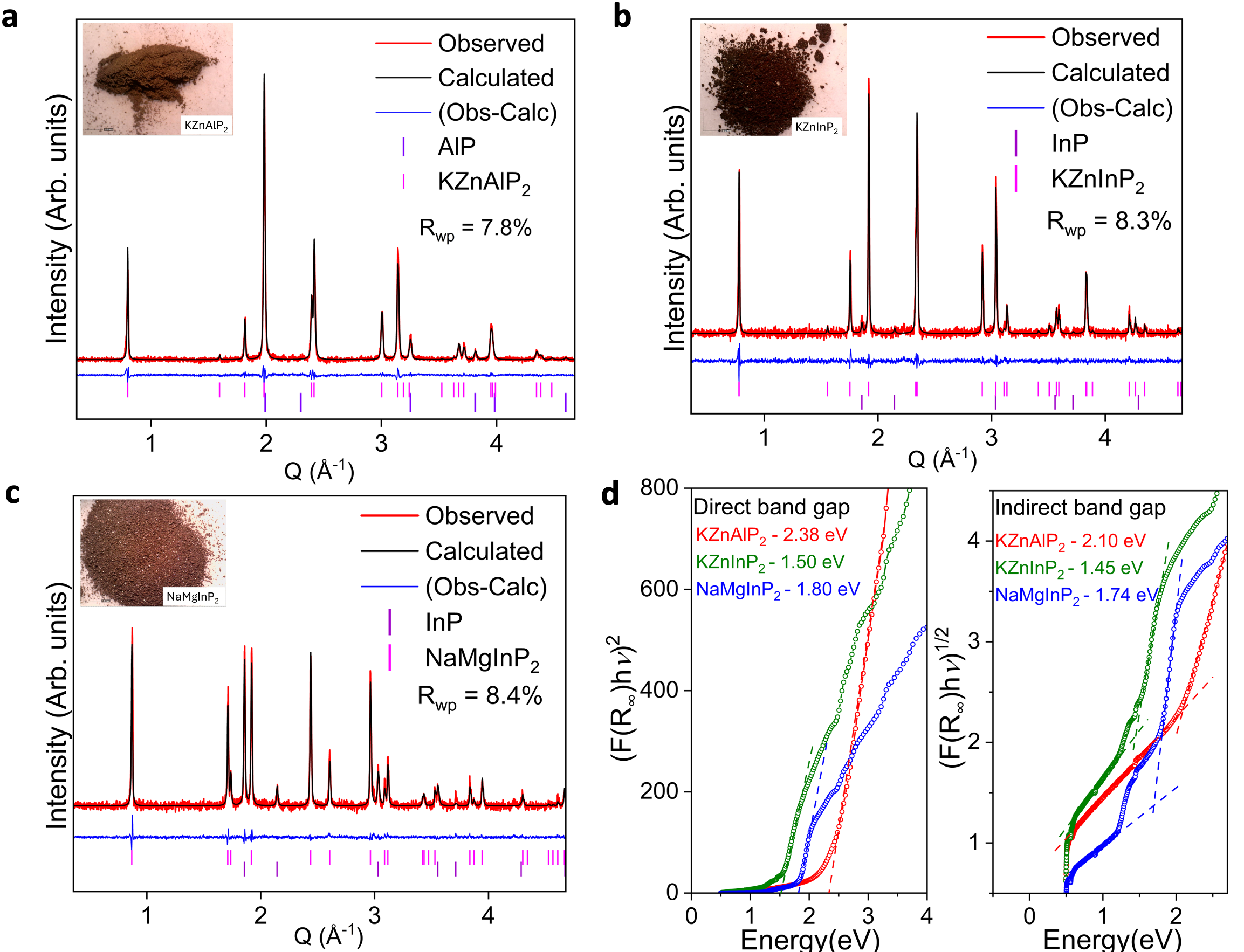}
    \caption{Rietveld refinements of a) KZnAlP\textsubscript{2} , b) KZnInP\textsubscript{2}  and c) NaMgInP\textsubscript{2}. Powder diffraction data were collected on a laboratory diffractometer using Cu K$\alpha$ radiation. Insets show photographs of the synthesized powders. 
    d) Tauc plots derived from UV-Vis DRS measurements showing the optical bandgaps of KZnAlP\textsubscript{2}, KZnInP\textsubscript{2} and NaMgInP\textsubscript{2}.}
\end{figure}

\section{Conclusion}

Motivated by the promising optoelectronic performance of ternary \ch{AM2P2} Zintl phosphides as solar absorbers, we explored whether alkali substitution at the A site can extend the bandgap beyond 1.5 eV for top-cell absorbers in tandem solar cells. We systematically screened  the charge-balanced quaternary $\mathrm{AMM^{\prime}P_2}$ (A=Na, K, Rb, Cs; M = Mg, Ca, Zn, Cd; $\mathrm{M^{\prime}}$ = Al, Sc, Ga, In) Zintl family by considering three different structures; $P3m1$, $P2/m$, and $I\bar{4}m2$, which were derived from two common prototype structures of \ch{AM2P2} Zintl phosphides: \ch{CaAl2Si2}-type and \ch{ThCr2Si2}-type. Our computational screening identified 33 compounds on the convex hull and 13 within a reasonable distance from the hull at 0 K. including a series of promising materials for top cell absorbers.  Among these candidates, we focused on \ch{NaZnAlP2} due to its large direct bandgap, earth-abundant and non-toxic composition, and promising intrinsic defect properties. Through high-temperature solid-state synthesis guided by variable-temperature \textit{in situ }PXRD, we obtained phase-pure \ch{NaZnAlP2} powders and characterized its structure, optical properties, and thermal and environmental stability. Our DRS measurements revealed indirect and direct bandgaps of 2.18 eV and 2.51 eV, respectively. TRMC measurements showed long carrier lifetimes of at least  40 ns, which aligns with our intrinsic defect calculations. TG--DSC measurements showed that \ch{NaZnAlP2} retains thermal stability in air at elevated temperatures, while PXRD confirmed excellent ambient stability in air and water. Additionally, our preliminary experiments for the synthesis of three other novel $\mathrm{AMM^{\prime}P_2}$ quaternaries, \ch{KZnAlP2}, \ch{KZnInP2} and \ch{NaMgInP2}, further supports the experimental viability of $\mathrm{AMM^{\prime}P_2}$ chemical space. Together, these results establish a new family of alkali-based Zintl quaternary as a chemically diverse and tunable class of semiconductors, encompassing numerous candidate materials with the combination of suitable bandgaps, thermal and environmental stability, and long carrier lifetimes for photovoltaic applications. Our work also demonstrates how theoretical screening and experiment can work hand-in-hand to discover new materials with promising optoelectronic properties.

\section{Methods}

\textbf{Computational Details.}
In this study, we performed density functional theory (DFT) calculations using the Vienna Ab initio Simulation Package (VASP) \cite{kresse1996efficiency,kresse1996efficient,kresse1993software}. To determine the equilibrium crystal structure for each composition, we considered three different structures (Fig. 2a--c), which were first relaxed using the GGA functional of Perdew-Burke-Ernzerhof (PBE) \cite{perdew1996generalized} with the MPRelaxSet generated by the Python Materials Genomics (pymatgen) library \cite{ong2013python}. This ensures consistency with the Materials Project database \cite{horton2025accelerated,jain2013commentary} for accurate energy above the convex hull ($E_\text{hull}$) calculations. Electronic properties were then computed using the standard Heyd-Scuseria-Ernzerhof hybrid functional (HSE06) \cite{heyd2003hybrid} with version 54 of VASP PBE projector augmented wave (PAW) pseudo-potentials \cite{kresse1999ultrasoft}. A kinetic energy cutoff of 400 eV was employed, and $\Gamma$-centered Monkhorst--Pack $\mathbf{k}$-point meshes of $7 \times 7 \times 5$, $5 \times 10 \times 6$, and $6 \times 6 \times 2$ were used to sample the Brillouin zone of the $P3m1$, $P2/m$, and $I\bar{4}m2$ phases, respectively. The electronic band structures and DOS curves were plotted using the sumo Python toolkit \cite{ganose2018sumo}. 

Defect calculations were performed using the fully relaxed $P3m1$ structure of \ch{NaZnAlP2}, where the equilibrium lattice parameters were obtained from HSE06 calculations, yielding \textit{a} = 3.97 \AA, \textit{b} =3.97 \AA, and \textit{c} = 7.20 \AA. Point defects were then introduced in a $4 \times 4 \times 3$ 240-atom supercell generated from this reference using the pyCDT code \cite{broberg2018pycdt}. For each defect supercell, internal atomic coordinates were fully relaxed while keeping the supercell lattice vectors fixed until the residual forces were below 0.01~$\mathrm{eV}$/\AA. For this, $\Gamma$-point-only sampling was used. Defect formation energies were subsequently evaluated using the standard first-principles formalism \cite{freysoldt2014first}, with the Kumagai-Oba correction scheme \cite{kumagai2014electrostatics} applied to charged defects. P-rich and P-poor conditions were considered for the formation energies. The corresponding chemical potentials calculated with the CPLAP software \cite{buckeridge2014automated} are provided in Table S9. 
 
\textbf{Experimental characterizations}. Powder X-ray diffraction (PXRD) data were collected using a Rigaku MiniFlex 600 diffractometer with Cu K$\alpha$ radiation and a Ni K$\beta$ filter. Finely ground powder samples were dispersed onto a zero-background silicon crystal sample holder. Diffraction patterns were recorded over a $2\theta$ range of $3^\circ$ to $80^\circ$ with a scan speed of  $10^\circ$/min and a step size of  $0.2^\circ$. Rietveld refinements of PXRD data were performed using the GSAS-II software package.

Variable-temperature \textit{in situ} synchrotron X-ray diffraction experiments were conducted at beamline 28-ID-2 at the National Synchrotron Light Source II at Brookhaven National Laboratory using monochromatic radiation ($\lambda$= 0.1811 Å). To study the synthesis of \ch{NaZnAlP2}, a stoichiometric mixture of Na and P were first prereacted at 400°C in a furnace to form a precursor with \ch{NaP2} nominal composition. The resulting product, containing \ch{Na3P11} and amorphous phases as confirmed by PXRD, was ground and mixed with powdered Zn and Al in stoichiometric ratios, then loaded into a silica capillary (0.7 mm OD, 0.5 mm ID), and flame-sealed under vacuum. 
At the beamline, measurements were carried out in a horizontal flow cell setup, positioned between two resistive heating coils. The sample was aligned to the X-ray beam and temperatures were evaluated on heating/cooling using an IR sensor. Heating and cooling were performed according to a predefined reaction profile: the sample was heated to $550\,^{\circ}\mathrm{C}$ at $25\,^{\circ}\mathrm{C}\,\mathrm{min}^{-1}$, then to $900\,^{\circ}\mathrm{C}$ at $15\,^{\circ}\mathrm{C}\,\mathrm{min}^{-1}$, followed by an immediate cooling to $500\,^{\circ}\mathrm{C}$ at $15\,^{\circ}\mathrm{C}\,\mathrm{min}^{-1}$. Upon reaching $500\,^{\circ}\mathrm{C}$, the heating coils were turned off, allowing the sample to cool naturally to room temperature. PXRD data  were collected at one-minute intervals throughout the reaction. 

Backscattered electron (BSE) imaging and energy-dispersive X-ray spectroscopy (EDS) were performed using an FEI Quanta 250 field-emission scanning electron microscope (SEM) equipped with an Oxford X-Max 80 EDS detector (Thermo Fisher Scientific). Powder samples were mounted on carbon tape for analysis. Measurements were carried out at an accelerating voltage of 10 kV and 15 kV, and quants were analyzed using the AZtec software package.

Single-crystal X-ray diffraction (SCXRD) data were collected on a Bruker D8 Venture diffractometer equipped with a Photon100 CMOS detector using Mo K$\alpha$ radiation ($\lambda$  = 0.71073 Å). Data were acquired at 173 K under a nitrogen stream using a series of $\varphi$ - and $\omega$ -scans with 0.3°  frame widths. Data integration and reduction were performed using the Bruker SAINT software package\cite{bruker2002bruker}, followed by multiscan absorption correction. Structure solution and refinement were carried out using the SHELX software suite\cite{sheldrick2015crystal}.

Diffuse reflectance spectroscopy measurements were conducted using a Perkin Elmer Lambda 1050+ UV/Vis/NIR spectrophotometer equipped with a 150 mm Spectralon-coated integrating sphere. Data were collected on powdered \textit{AMM'}P\textsubscript{2}  quaternary compounds in the range of 250-2500 nm. Samples were finely ground and loaded in a spherical holder, pressed against a quartz lens, then held in place with a spring. The sample holder was placed at the reflectance port while the specular port was open, and beam size was adjusted and focused to the sample powder only. A Spectralon reference standard was used as a blank. Diffuse reflectance data were converted to the corresponding absorption spectra using the Kubelka-Munk function. The bandgap of the title compounds was determined by constructing Tauc plots to extrapolate direct and indirect transitions.

Thermogravimetric analysis (TGA) and differential scanning calorimetry (DSC) of NaZnAlP\textsubscript{2} powder were performed using a NETZSCH STA 449F1 Thermal Analyzer from 40 to 1000 °C at a heating rate of 10 °C/min in 20 mL/min air flow using alumina crucibles. DSC study of the sample was also carried out under vacuum conditions in sealed silica ampoules using Netzsch DSC 404 F3 Pegasus instrument at a heating/cooling rate of 10 °C/min up to 1000 °C. 

Time-resolved microwave conductivity (TRMC) measurements were performed as previously described in Ref. \cite{reid_quantitative_2017}. The powder samples was packed into a 3 mm EPR tube and measured in a special designed sample cavity.\cite{peters_shifting_2026} Measurements were performed at approximately 9 GHz. The sample was optically excited at 532 nm with a laser pulse duration of 7 ns over an excitation fluence range of $5\times10^{13}-6\times10^{16}$ photons cm$^{-2}$ pulse$^{-1}$. Electromagnetic simulations of the microwave cavity response were performed using the RF module of COMSOL Multiphysics (version 6.3) \cite{comsol2024} to quantify the equilibrium conductivity and photoconductivity of the sample. The effective dark conductivity and relative permittivity, 3.6 $\times$ 10$^{-4}$ S/cm and 3.2, respectively, were obtained by fitting the simulated cavity response to the experimental resonance curves. The effective sensitivity factor (5160) used to quantify the transient photoconductivity was determined from the partial derivative of the microwave power reflectance with respect to conductivity. The transient photoconductivity was used to determine the product of the free-carrier generation yield and the sum of electron and hole mobilities ($\phi\sum\mu$). The TRMC transients were fitted using a bi-exponential fit numerically convolved with the known instrument response function to extract the characteristic photoconductivity decay times.

\section*{Acknowledgments}
This work was supported by the U.S. Department of Energy, Office of Science, Basic Energy Sciences, Division of Materials Science and Engineering, Physical Behavior of Materials program under award number DE-SC0023509. This research used resources of the National Energy Research Scientific Computing Center (NERSC), a DOE Office of Science User Facility supported by the Office of Science of the U.S. Department of Energy under contract no. DE-AC02-05CH11231 using NERSC award BES-ERCAP0023830. Use of Beamline 28-ID-2 at the National Synchrotron Light Source II was supported by the U.S.  Department of Energy (DOE) Office of Science User Facility operated for the DOE Office of Science by Brookhaven National Laboratory under Contract No. DE-SC0012704.

This work was authored in part by the National Laboratory of the Rockies (NLR)  operating under contract No. DE-AC36-08GO28308 of the Alliance for Energy Innovation, LLC for the U.S. Department of Energy (DOE). The development and application microwave conductivity measurements (TRMC) on semiconductor powders were funded via the Materials Chemistry Program, Materials Sciences and Engineering (MSE) Division, Office of Basic Energy Sciences, U.S. Department of Energy (DE-SC0023316). Any and all views expressed in the article do not necessarily represent the views of the DOE or the U.S. Government. The U.S. Government retains, and the publisher by accepting the article for publication acknowledges, that the U.S. Government retains a nonexclusive, paid-up, irrevocable, worldwide license to publish or reproduce the published form of this work, or allow others to do so, for U.S. Government purposes.

We thank Prof. J. V. Zaikina (Iowa State University) for access to the UV/Vis/NIR spectrophotometer, and Dr. J.M Bai and Dr. H. Zhong (NSLS-II BNL) for help with conducting \textit{in situ} PXRD measurements at beamline 28-ID-2. 

G.V. acknowledges support from the Rice Advanced Materials Institute (RAMI) at Rice University as a RAMI Postdoctoral Fellow.

\section*{Data Availability Statement}

CSD \textbf{2552855} and \textbf{2604372}  contains the supplementary crystallographic data for this paper. These data can be obtained free of charge via www.ccdc.cam.ac.uk/data\_request/cif, or by emailing data\_request@ccdc.cam.ac.uk, or by contacting The Cambridge Crystallographic Data Centre, 12 Union Road, Cambridge CB2 1EZ, UK; fax: +441223336033.

\bibliographystyle{unsrt}
\bibliography{references}

\clearpage
\newgeometry{hscale=0.7,vscale=0.7}   
\singlespacing                        
\setcounter{page}{1}
\setcounter{figure}{0}
\setcounter{table}{0}
\setcounter{equation}{0}
\captionsetup{labelfont=bf}
\input{SI/SI.tex}

\end{document}

%% file: SI/SI.tex

\renewcommand{\thepage}{S\arabic{page}}
\renewcommand{\thefigure}{S\arabic{figure}}
\renewcommand{\thetable}{S\arabic{table}}

\begin{center}
    {\large\bfseries Supporting Information for\par}
    \vspace{1.0em}

    {\large\bfseries
    Chemical Design and Discovery of Large-Bandgap Quaternary Zintl Semiconductors\par}
    \vspace{1.0em}

    Yagmur~Coban\textsuperscript{1,\(\dagger\)},
    Genevieve~Amobi\textsuperscript{2,\(\dagger\)},
    Gayatri~Viswanathan\textsuperscript{2,3,4,5},
    Obadiah~Reid\textsuperscript{6,7},
    Zhenkun~Yuan\textsuperscript{1,4,5},
    Kirill~Kovnir\textsuperscript{2,3,*}, and
    Geoffroy~Hautier\textsuperscript{1,4,5,*}
    \par\vspace{0.9em}

    {\small
    \textsuperscript{1}Thayer School of Engineering, Dartmouth College,
    Hanover, NH, USA\par
    \textsuperscript{2}Department of Chemistry, Iowa State University,
    Ames, Iowa, USA\par
    \textsuperscript{3}US Department of Energy, Ames National Laboratory,
    Ames, Iowa, USA\par
    \textsuperscript{4}Materials Science and NanoEngineering,
    Rice University, Houston, TX, USA\par
    \textsuperscript{5}Rice Advanced Materials Institute,
    Rice University, Houston, TX 77005\par
    \textsuperscript{6}National Laboratory of the Rockies,
    U.S. Department of Energy, Golden, CO, USA\par
    \textsuperscript{7}RASEI, University of Colorado Boulder,
    Boulder, CO, USA\par

    \vspace{0.8em}
    \textsuperscript{\(\dagger\)}These authors contributed equally
    to this work.\par

    }
\end{center}
\clearpage

\textbf{Supplementary Method 1: General Synthesis and Sample Handling}

\textbf{\textit{Warning}}: \textit{Alkali metals are highly reactive, particularly with moisture and oxygen, and can ignite spontaneously in air or upon contact with water. To avoid accidents, the handling of the starting reagents must be performed under an inert Ar atmosphere. At elevated temperatures, the reaction of the alkali metals with silica or overpressurization due to P vapor pressure may cause ampoule shattering and explosions. Placing reaction furnaces in a well-ventilated space, such as a fume hood, is highly recommended.}

All weighing and handling of starting materials for the synthesis was carried out in an argon-filled glovebox (\textit{p}(O\textsubscript{2}) less than 0.5 ppm). The following starting reagents were used as received: Na (Strem Chemicals, 99.95\%), K (metal, Alfa Aesar, 99.95\%), Rb (metal, Thermo Scientific, 99.75\%), Cs (metal, Thermo Scientific, 99.80\%), Al (flakes, Alfa Aesar, 99.7\%; granulated, Merck), Zn (powder, Alfa Aesar, 99.9\%; Fisher Scientific, 99.9\%), In shots (99.9, Alfa Aesar), Mg turnings (Alfa Aesar, 99.98\%) and red phosphorus (powder, Alfa Aesar, 98.9\%). 

Initial reaction attempts used carbonized fused silica ampoules; however, violent reactions between the reactants and the ampoule walls caused the ampoules to shatter. To prevent this, subsequent syntheses were performed using alumina crucibles (Ø13 × 25 mm; 1.5 mL), in which stoichiometric elements were weighed in one alumina crucible covered with another, and then placed in a fused silica ampoule. The ampoules were evacuated and flame-sealed under vacuum before being transferred to a muffle furnace.

\clearpage

\textbf{Supplementary Method 2: Synthesis  of Polycrystalline NaZnAlP\textsubscript{2} from Elements}

Phase-pure synthesis of \ch{NaZnAlP2} was achieved following a two-step heating profile. In the first annealing, the samples were rapidly heated to 850°C at 412°C/h, held at this temperature for 2 hours, and then furnace-cooled to room temperature. In the second step, the resulting product was ground to a fine powder inside a glovebox, placed back into the original alumina crucibles, vacuum-sealed, and heated to 750°C at 60.4°C/h, where it was annealed for 72 hours. 

After the second annealing, a spontaneous separation was consistently observed in the crucibles: crystals of \ch{NaZn4P3} and monoclinic \ch{ZnP2} crystallized in the upper crucible, while a fine powder of \ch{NaZnAlP2} was found in the lower crucible. If any crystals were present in the lower crucible, they were carefully removed to obtain a phase-pure powder sample of the target quaternary phase. 
In some cases, the powdery fraction contained trace amounts of \ch{AlP}, which could be effectively minimized by an additional annealing step at  700°C. 

The first set of reactions was performed using Al chunks (granulated, Merck), which resulted in a higher amount of AlP impurities in comparison to reactions with smaller Al flakes (Alfa Aesar, 99.7\%). To further prevent the formation of AlP, less than stoichiometric amounts of Al (0.85, 0.90, and 0.95 equivalents) were explored (Fig. 3b). The highest phase purity was achieved using 0.85 equivalents of Al. 

Full details of the reaction conditions attempted, including the use of different precursors, reaction containers, temperature profiles, and the resulting products, are compiled in Table S7.

\clearpage

\textbf{Supplementary Method 3: Synthesis Explorations of NaZnAlP\textsubscript{2} Using Binary/Ternary Precursors and Differential Scanning Calorimetry (DSC)}

Multiple precursor-based synthesis routes were explored, including starting from binary and ternary precursors, to reach \ch{NaZnAlP2}. All sample preparation and loading were conducted inside an argon-filled glovebox. Precursors were synthesized from  a stoichiometric reaction of elements in sealed carbonized silica ampoules,  following the profiles below:

NaP\textsubscript{2}: The starting materials were heated to 400 °C at a rate of 125 °C/h, held at this temperature for 9 hr, and then allowed to cool to room temperature.

NaZnP: The starting materials were heated to 500 °C at a rate of 63.3 °C/h, held at this temperature for 72 hr, and then allowed to cool to room temperature.

Na\textsubscript{3}AlP\textsubscript{2}: The starting materials were heated to 700 °C at a rate of 56.3 °C/h, held at this temperature for 72 hr, and then allowed to cool to room temperature.

NaZn\textsubscript{4}P\textsubscript{3}: The starting materials were heated to 700 °C at a rate of 56.3 °C/h, held at this temperature for 72 hr, and then allowed to cool to room temperature.

The experimentally probed reaction pathways for \ch{NaZnAlP2} include:

1. \textbf{Direct combination of elements:} \ce{Na + Al + Zn + 2P -> NaZnAlP2}

This conventional route involves all elements in their elemental form.

2. \textbf{Use of pre-reacted binary NaP\textsubscript{2}:} \ce{NaP2 + Zn + Al -> NaZnAlP2}

The "NaP\textsubscript{2}" precursor is composed of \ch{Na3P11} and amorphous phases (based on PXRD) and serves as a safer source of sodium and phosphorus, facilitating the reaction under milder and more controllable conditions. 

3. \textbf{Simplified route from ternary and elemental reactants:} \ce{NaZnP + Al + P -> NaZnAlP2}

This reaction leverages a ternary precursor, NaZnP, with elemental aluminum and phosphorus to access the quaternary compound directly.

4. \textbf{Reaction of multiple binary and ternary precursors:} \ce{NaZn4P3 + Na3AlP2 + 3Al + 3P -> 4NaZnAlP2}

\ch{NaZnAlP2} can be formed from a mixture of ternary precursors, probably aided by favorable reactions between intermediate phases.

Inside the glovebox, synthesized binary and ternary precursors were ground with powders of the other elements and then loaded into necked DSC tubes (approximately 25 mg of sample). The filled tubes were capped with Parafilm and carefully transferred to a vacuum line, where they were evacuated and flame-sealed. DSC measurements to study synthesis were carried out under vacuum by heating the samples to 900 °C at a ramp rate of 10 °C/min. DSC thermograms and corresponding powder X-ray diffraction (PXRD) patterns collected before and after the DSC experiments are shown in Figs. S7--S9.

\clearpage

\textbf{Supplementary Note 1: Phase Purity of \ch{KZnAlP2}, \ch{KZnInP2}, and \ch{NaMgInP2} Analogs}

A synthesis route analogous to that optimized for \ch{NaZnAlP2} was applied to the preparation of the \ch{KZnAlP2}, \ch{KZnInP2}, and \ch{NaMgInP2} analogs from elemental starting materials. The target phases formed reproducibly with estimated yields exceeding $>80\%$, indicating that this reaction profile provides a viable route to multiple analogs. However, in contrast to \ch{NaZnAlP2}, which could be obtained as a single phase under these conditions, the \ch{KZnAlP2}, \ch{KZnInP2}, and \ch{NaMgInP2} analogs consistently contained InP and AlP impurities. Systematic reductions in the nominal In or Al content were therefore explored in an effort to suppress the formation of these secondary phases, but phase-pure products were not obtained. Full details of the reaction conditions attempted, including the use of different precursors, reaction containers, temperature profiles, and the resulting products, are compiled in Table S7.

In Fig. 6, the color of the synthesized samples can be seen, where \ch{KZnAlP2} powder exhibits a greenish-yellow color, while the \ch{NaMgInP2} and \ch{KZnInP2} powders display darker green hues.

\clearpage
\textbf{Supplementary Note 2: Characterization of \ch{KZnAlP2}, \ch{KZnInP2}, and \ch{NaMgInP2} }

Single crystals could not be obtained for \ch{KZnAlP2}, \ch{KZnInP2}, and \ch{NaMgInP2} analogs; therefore, their crystal structures were determined  by Rietveld refinement against laboratory PXRD data, as shown in Fig. 6a - 6c. The refined structural model of \ch{NaZnAlP2} served as the initial framework for these analyses, with the corresponding isoelectronic substitutions applied. All refinements converged satisfactorily, and \ch{KZnAlP2}, \ch{KZnInP2}, and \ch{NaMgInP2} were also found to crystallize in the trigonal $P\bar3m1$ space group, isostructural with the reference compound \ch{BaCd2P2}. When compared with theoretical ground-state predictions, the experimentally observed phases exhibit crystallographic disorder, lacking any long-range ordering of M and $\mathrm{M^{\prime}}$ cations. This behavior is experimentally expected, as configurational disorder can be entropically favorable and may stabilize the parent phase at finite temperature.

The refinements also indicate that the bulk of each sample consists of the targeted quaternary phase, with only trace amounts of InP or AlP impurities. The refined weight fractions for these impurity phases correspond to 5.9\% for \ch{KZnAlP2}, 0.5\% for \ch{KZnInP2}, and 13\% for \ch{NaMgInP2}. The refined lattice parameters (\textit{a} and \textit{c}) and unit-cell volumes are summarized in Table S8. 

Ambient air stability was assessed by PXRD and EDS. \ch{KZnInP2} and \ch{NaMgInP2} showed no detectable changes after two weeks of exposure, whereas \ch{KZnAlP2} showed significant oxidation by EDS within 5 minutes, despite retaining its characteristic PXRD reflections.

\clearpage

\begin{figure}[!htbp]
    \includegraphics[width=\linewidth]{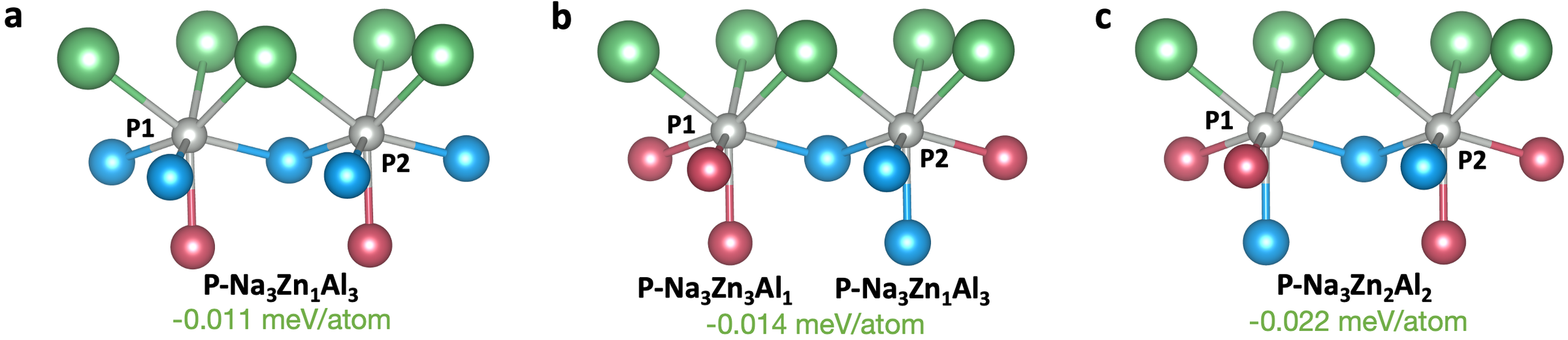}
    \caption*{\textbf{Supplementary Figure 1.} Local Zn/Al coordination environments around P1 and P2 atoms for three distinct 10-atom configurations: a) configuration 1, b) configuration 2, and c) configuration 3, with their corresponding energies. }
\end{figure}

\clearpage

\begin{figure}[!htbp]
    \includegraphics[width=\linewidth]{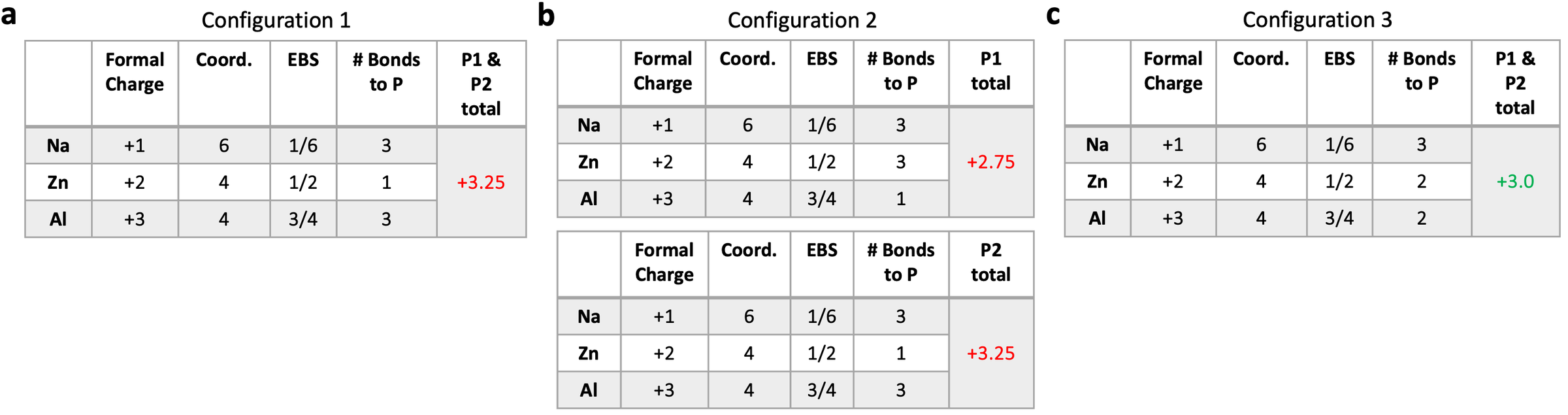}
    \caption*{\textbf{Supplementary Figure 2.} To evaluate local charge balance for the different P-centered motifs, we used Pauling’s electrostatic bond-strength rule. In this approach, each cation–P bond is assigned an electrostatic bond strength equal to the formal charge of the cation divided by its coordination number. For each motif, this value was then multiplied by the number of bonds that each cation type forms to the P atoms, and the contributions from all neighboring cations were summed. The resulting total bond strength was compared with the ideal value of 3.0 expected for $P^{3-}$. a) In the first configuration, P1 and P2 have a total bond strength of 3.25, indicating overbonding. b) In the second configuration, P1 is overbonded with a bond strength of 3.25, and P2 is underbonded with a bond strength of 2.75. c) The third configuration is locally charge-balanced, as P1 and P2 have a bond strength of 3.0. }
\end{figure}

\clearpage

\begin{figure}[!htbp]
    \includegraphics[width=\linewidth]{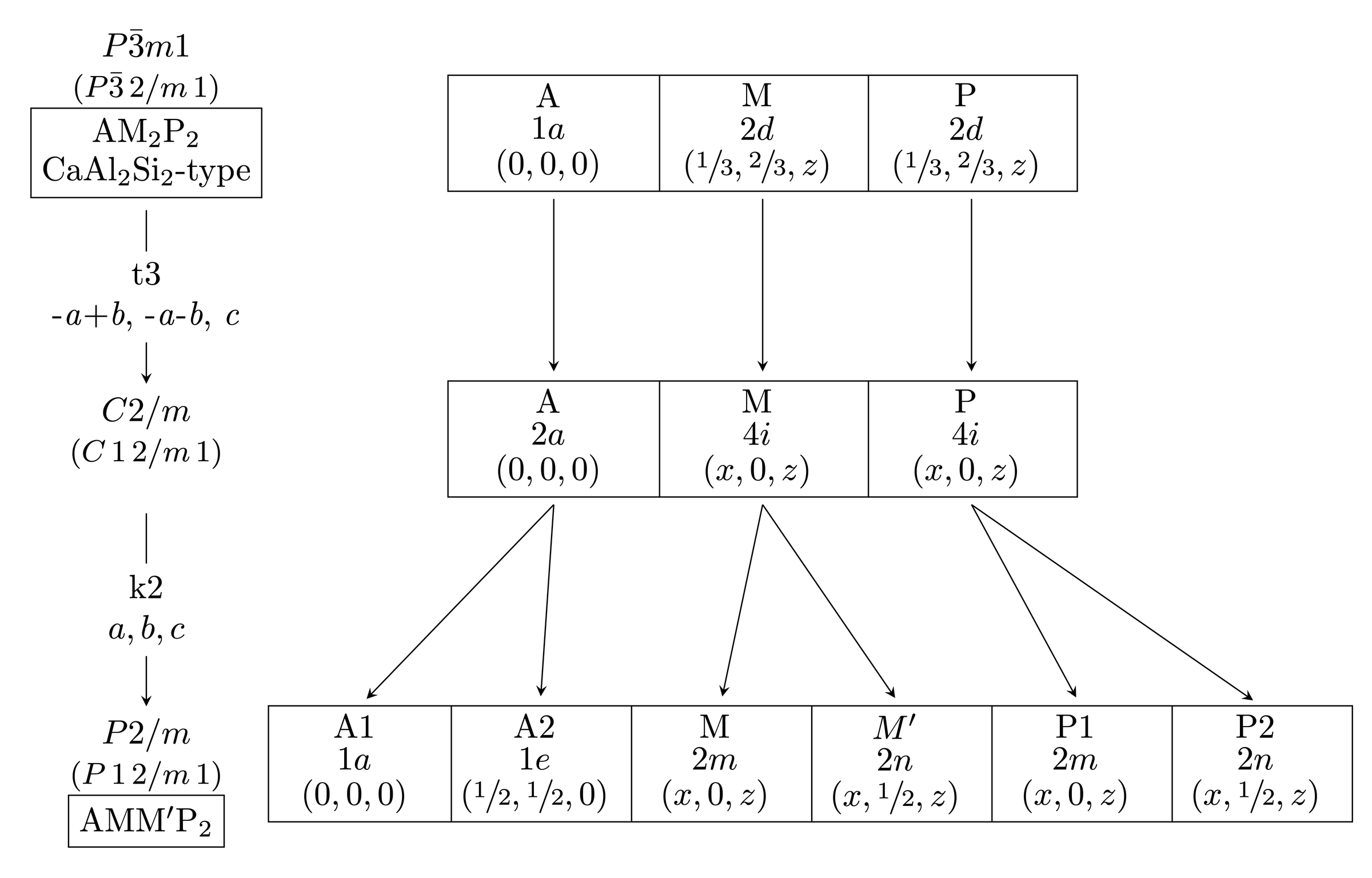}
    \caption*{\textbf{Supplementary Figure 3.} Diagram showing the group–subgroup Wyckoff site splitting from the \ch{CaAl2Si2}-type \ch{AM2P2} into the $P2/m$ $\mathrm{AMM^{\prime}P_2}$.}
\end{figure}

\clearpage

\begin{figure}[!htbp]
    \includegraphics[width=\linewidth]{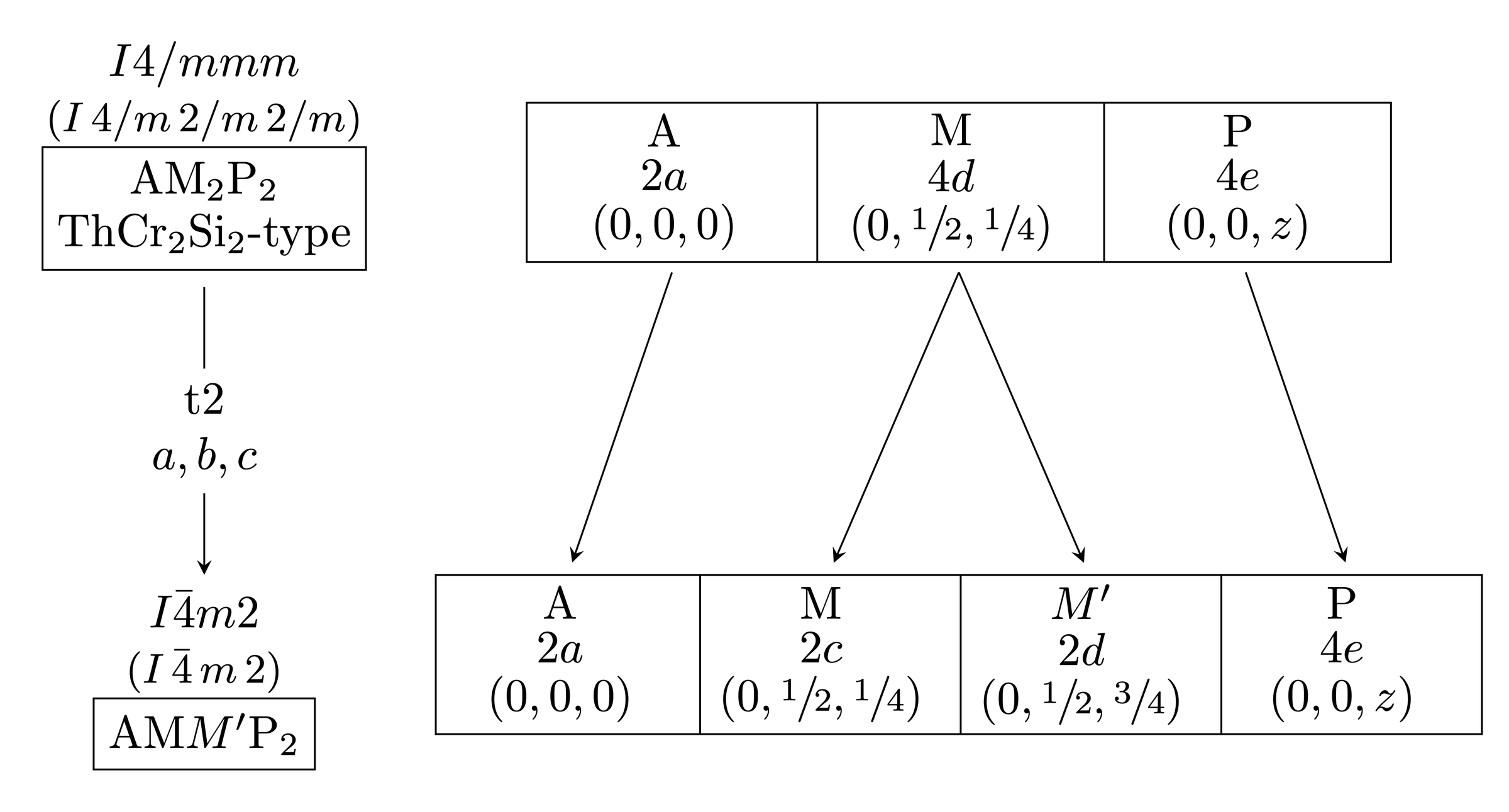}
    \caption*{\textbf{Supplementary Figure 4.} Diagram showing the group–subgroup Wyckoff site splitting from the \ch{ThCr2Si2}-type \ch{AM2P2} into the $I\bar{4}m2$ $\mathrm{AMM^{\prime}P_2}$.}
\end{figure}

\clearpage

\begin{figure}[p]
\centering
\setlength{\tabcolsep}{-2pt}
\begin{tabular}{@{}c@{}c@{}c@{}}

\begin{minipage}{0.370\textwidth}
\centering
\textbf{\ch{NaCdGaP2}}\\[-0.10em]
\includegraphics[width=\linewidth,height=0.50\textheight,keepaspectratio]{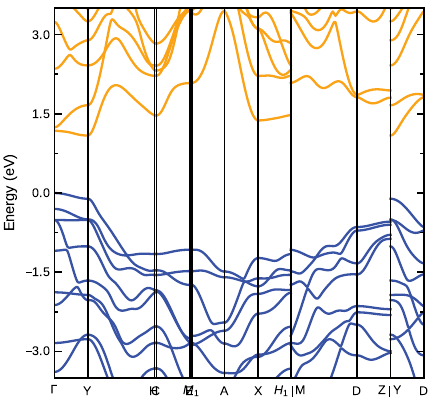}
\end{minipage}
&
\begin{minipage}{0.350\textwidth}
\centering
\textbf{\ch{NaCdInP2}}\\[-0.10em]
\includegraphics[width=\linewidth,height=0.50\textheight,keepaspectratio]{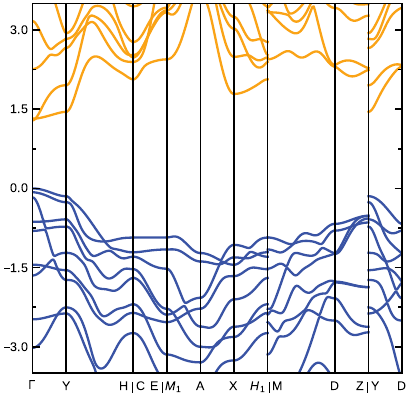}
\end{minipage}
&
\begin{minipage}{0.350\textwidth}
\centering
\textbf{\ch{NaCdAlP2}}\\[-0.10em]
\includegraphics[width=\linewidth,height=0.50\textheight,keepaspectratio]{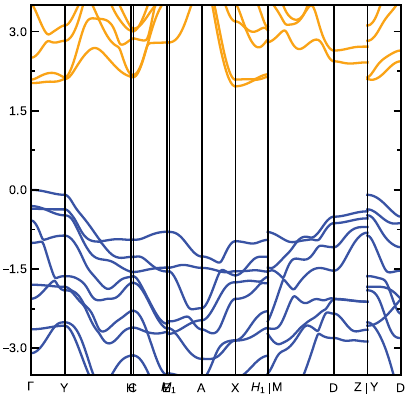}
\end{minipage}
\\[5em]

\begin{minipage}{0.37\textwidth}
\centering
\textbf{\ch{NaZnGaP2}}\\[-0.10em]
\includegraphics[width=\linewidth,height=0.50\textheight,keepaspectratio]{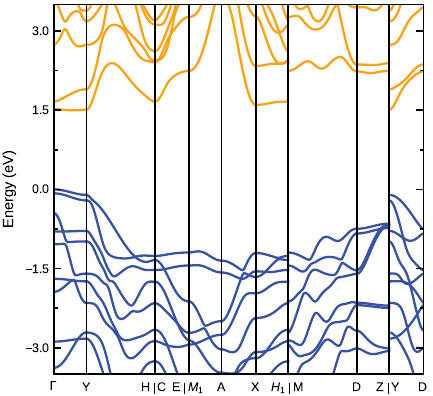}
\end{minipage}
&
\begin{minipage}{0.35\textwidth}
\centering
\textbf{\ch{NaZnInP2}}\\[-0.10em]
\includegraphics[width=\linewidth,height=0.5\textheight,keepaspectratio]{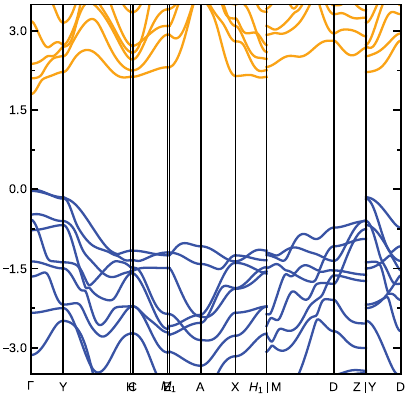}
\end{minipage}
&
\begin{minipage}{0.35\textwidth}
\centering
\textbf{\ch{NaMgGaP2}}\\[-0.10em]
\includegraphics[width=\linewidth,height=0.5\textheight,keepaspectratio]{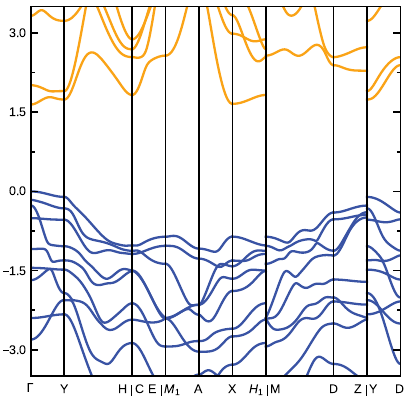}
\end{minipage}
\\[0.6em]

\begin{minipage}{0.37\textwidth}
\centering\textbf{\ch{NaMgInP2}}\\[-0.10em]
\includegraphics[width=\linewidth,height=0.5\textheight,keepaspectratio]{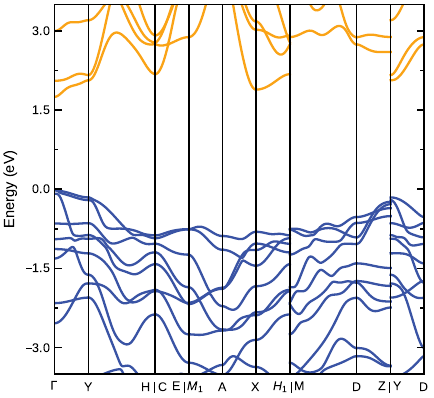}
\end{minipage}
&
\begin{minipage}{0.35\textwidth}
\centering
\textbf{\ch{NaMgAlP2}}\\[-0.10em]
\includegraphics[width=\linewidth,height=0.5\textheight,keepaspectratio]{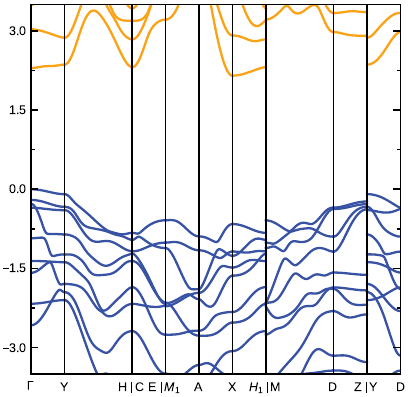}
\end{minipage}
&
\begin{minipage}{0.35\textwidth}
\centering
\textbf{\ch{KCdGaP2}}\\[-0.10em]
\includegraphics[width=\linewidth,height=0.5\textheight,keepaspectratio]{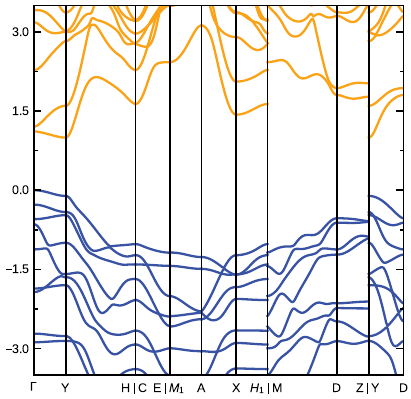}
\end{minipage}
\\[5em]

\end{tabular}

\caption*{\textbf{Supplementary Figure 5 (pages 11--15).} HSE06-calculated electronic band structures of the thermodynamically stable and metastable compounds (within 35 meV/atom above the convex hull) whose bandgaps are presented in Fig. 2e. Calculations were performed using their respective ground-state (Fig. 2d). High-symmetry k-points in the Brillouin zone are labeled following the convention of Setyawan and Curtarolo \cite{setyawan2010high}.}
\end{figure}

\clearpage

\begin{figure}[p]
\centering
\setlength{\tabcolsep}{-2pt}
\begin{tabular}{@{}c@{}c@{}c@{}}

\begin{minipage}{0.37\textwidth}
\centering
\textbf{\ch{KCdInP2}}\\[-0.10em]
\includegraphics[width=\linewidth,height=0.5\textheight,keepaspectratio]{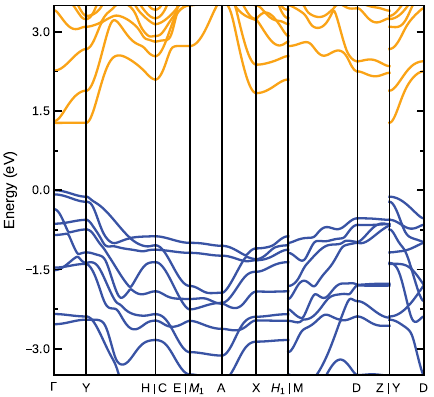}
\end{minipage}
&
\begin{minipage}{0.35\textwidth}
\centering
\textbf{\ch{KCdAlP2}}\\[-0.10em]
\includegraphics[width=\linewidth,height=0.5\textheight,keepaspectratio]{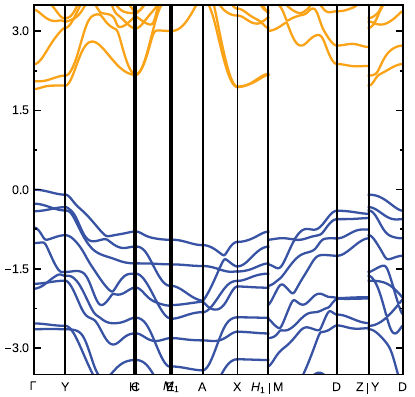}
\end{minipage}
&
\begin{minipage}{0.35\textwidth}
\centering
\textbf{\ch{KZnGaP2}}\\[-0.10em]
\includegraphics[width=\linewidth,height=0.5\textheight,keepaspectratio]{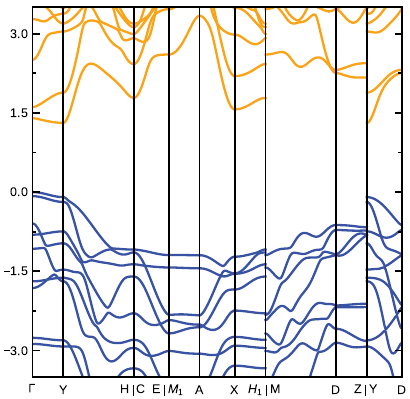}
\end{minipage}
\\[5em]

\begin{minipage}{0.37\textwidth}
\centering
\textbf{\ch{KZnInP2}}\\[-0.10em]
\includegraphics[width=\linewidth,height=0.5\textheight,keepaspectratio]{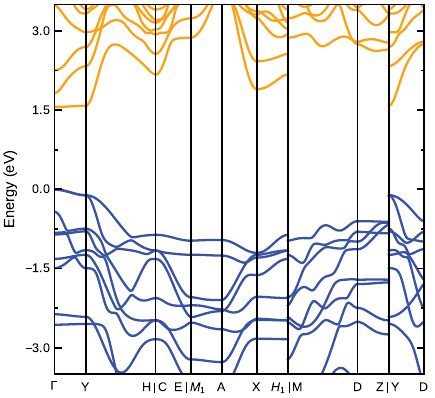}
\end{minipage}
&
\begin{minipage}{0.35\textwidth}
\centering
\textbf{\ch{KZnAlP2}}\\[-0.10em]
\includegraphics[width=\linewidth,height=0.5\textheight,keepaspectratio]{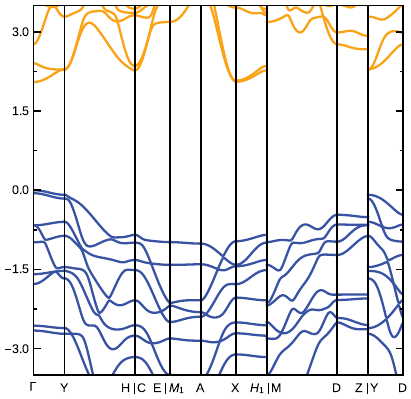}
\end{minipage}
&
\begin{minipage}{0.35\textwidth}
\centering
\textbf{\ch{KMgGaP2}}\\[-0.10em]
\includegraphics[width=\linewidth,height=0.5\textheight,keepaspectratio]{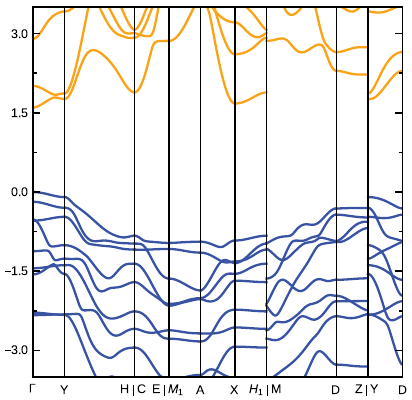}
\end{minipage}
\\[5em]

\begin{minipage}{0.37\textwidth}
\centering
\textbf{\ch{KMgInP2}}\\[-0.10em]
\includegraphics[width=\linewidth,height=0.5\textheight,keepaspectratio]{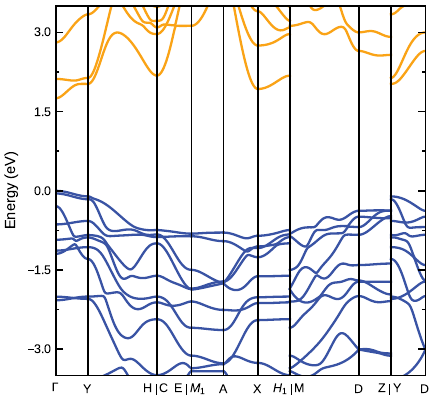}
\end{minipage}
&
\begin{minipage}{0.35\textwidth}
\centering
\textbf{\ch{KMgAlP2}}\\[-0.10em]
\includegraphics[width=\linewidth,height=0.5\textheight,keepaspectratio]{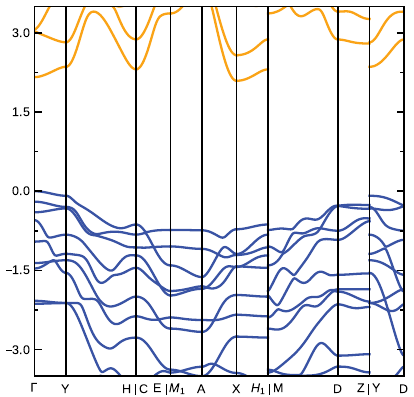}
\end{minipage}
&
\begin{minipage}{0.35\textwidth}
\centering
\textbf{\ch{KCaInP2}}\\[-0.10em]
\includegraphics[width=\linewidth,height=0.5\textheight,keepaspectratio]{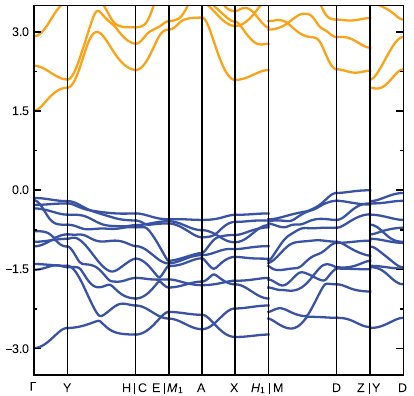}
\end{minipage}
\\[5em]

\end{tabular}
\caption*{\textbf{Supplementary Figure 5. (Continued.)}}
\end{figure}

\clearpage

\begin{figure}[p]
\centering
\setlength{\tabcolsep}{-2pt}
\begin{tabular}{@{}c@{}c@{}c@{}}

\begin{minipage}{0.37\textwidth}
\centering
\textbf{\ch{RbCdGaP2}}\\[-0.10em]
\includegraphics[width=\linewidth,height=0.5\textheight,keepaspectratio]{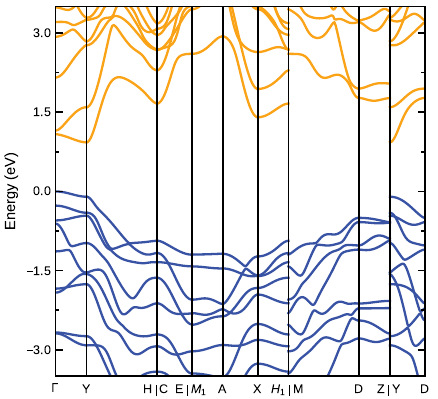}
\end{minipage}
&
\begin{minipage}{0.35\textwidth}
\centering
\textbf{\ch{RbCdInP2}}\\[-0.10em]
\includegraphics[width=\linewidth,height=0.5\textheight,keepaspectratio]{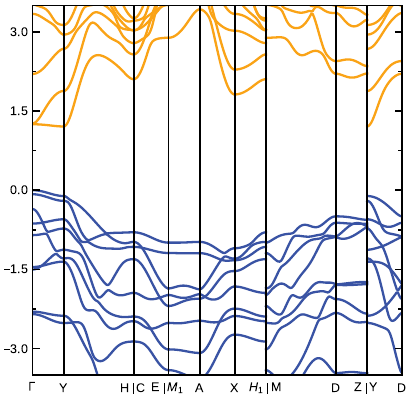}
\end{minipage}
&
\begin{minipage}{0.35\textwidth}
\centering
\textbf{\ch{RbCdAlP2}}\\[-0.10em]
\includegraphics[width=\linewidth,height=0.5\textheight,keepaspectratio]{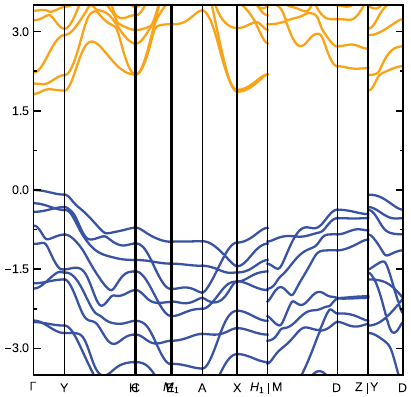}
\end{minipage}
\\[0.6em]

\begin{minipage}{0.37\textwidth}
\centering
\textbf{\ch{RbCdScP2}}\\[-0.10em]
\includegraphics[width=\linewidth,height=0.5\textheight,keepaspectratio]{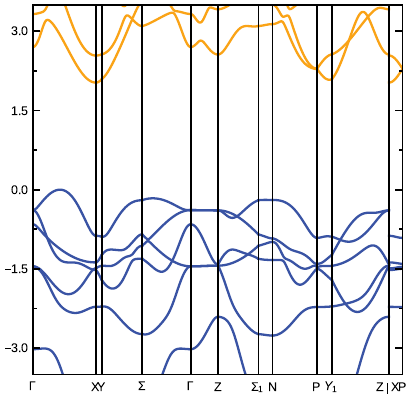}
\end{minipage}
&
\begin{minipage}{0.35\textwidth}
\centering
\textbf{\ch{RbZnScP2}}\\[-0.10em]
\includegraphics[width=\linewidth,height=0.5\textheight,keepaspectratio]{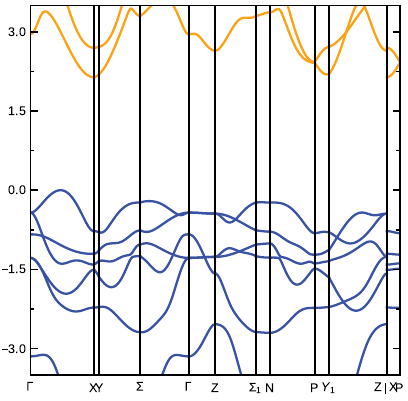}
\end{minipage}
&
\begin{minipage}{0.35\textwidth}
\centering
\textbf{\ch{RbZnInP2}}\\[-0.10em]
\includegraphics[width=\linewidth,height=0.5\textheight,keepaspectratio]{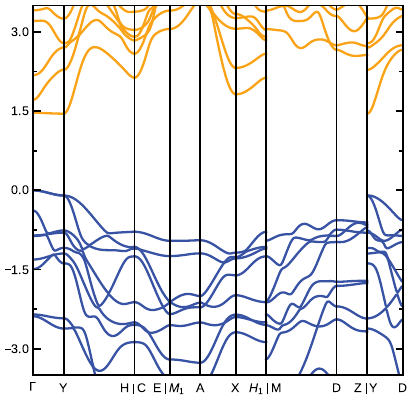}
\end{minipage}
\\[5em]

\begin{minipage}{0.37\textwidth}
\centering
\textbf{\ch{RbZnAlP2}}\\[-0.10em]
\includegraphics[width=\linewidth,height=0.5\textheight,keepaspectratio]{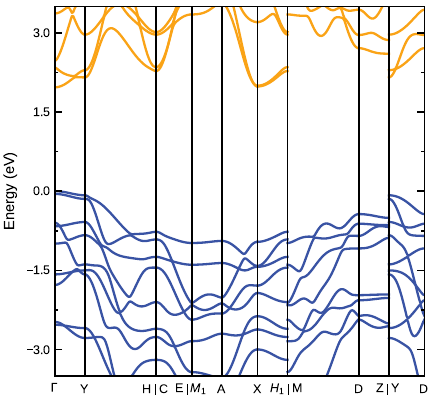}
\end{minipage}
&
\begin{minipage}{0.35\textwidth}
\centering
\textbf{\ch{RbZnScP2}}\\[-0.10em]
\includegraphics[width=\linewidth,height=0.5\textheight,keepaspectratio]{SI/SI_bandgaps/RbZnScP2_bandgap.pdf}
\end{minipage}
&
\begin{minipage}{0.35\textwidth}
\centering
\textbf{\ch{RbMgGaP2}}\\[-0.10em]
\includegraphics[width=\linewidth,height=0.5\textheight,keepaspectratio]{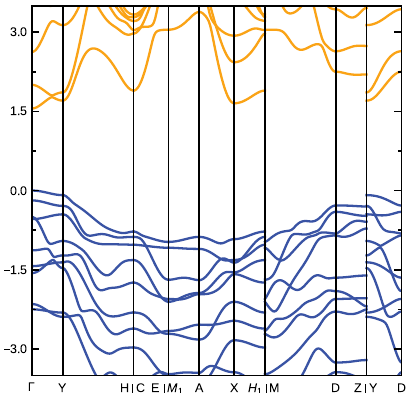}
\end{minipage}
\\[5em]

\end{tabular}
\caption*{\textbf{Supplementary Figure 5. (Continued.)}}
\end{figure}

\clearpage

\begin{figure}[p]
\centering
\setlength{\tabcolsep}{-2pt}
\begin{tabular}{@{}c@{}c@{}c@{}}

\begin{minipage}{0.37\textwidth}
\centering
\textbf{\ch{RbMgInP2}}\\[-0.10em]
\includegraphics[width=\linewidth,height=0.5\textheight,keepaspectratio]{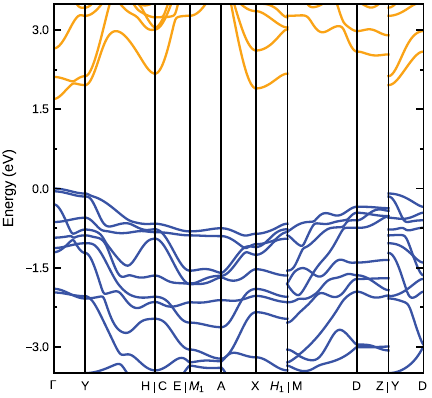}
\end{minipage}
&
\begin{minipage}{0.35\textwidth}
\centering
\textbf{\ch{RbMgAlP2}}\\[-0.10em]
\includegraphics[width=\linewidth,height=0.5\textheight,keepaspectratio]{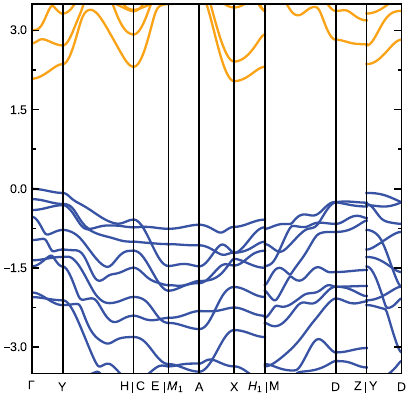}
\end{minipage}
&
\begin{minipage}{0.35\textwidth}
\centering
\textbf{\ch{RbMgScP2}}\\[-0.10em]
\includegraphics[width=\linewidth,height=0.5\textheight,keepaspectratio]{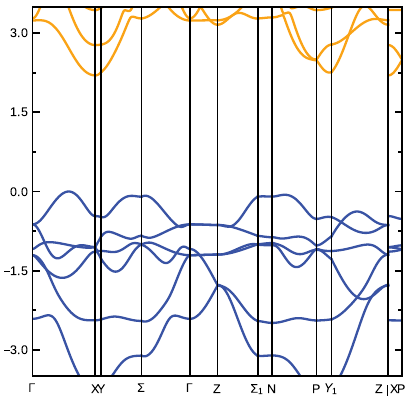}
\end{minipage}
\\[0.6em]

\begin{minipage}{0.37\textwidth}
\centering
\textbf{\ch{RbCaInP2}}\\[-0.10em]
\includegraphics[width=\linewidth,height=0.5\textheight,keepaspectratio]{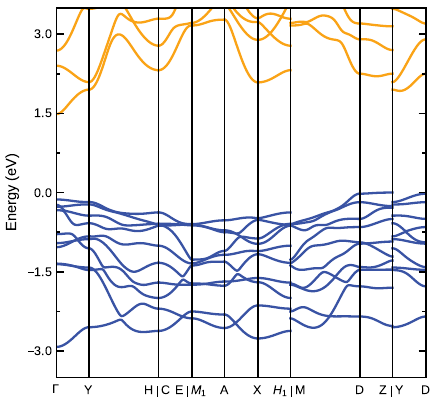}
\end{minipage}
&
\begin{minipage}{0.35\textwidth}
\centering
\textbf{\ch{RbCaAlP2}}\\[-0.10em]
\includegraphics[width=\linewidth,height=0.5\textheight,keepaspectratio]{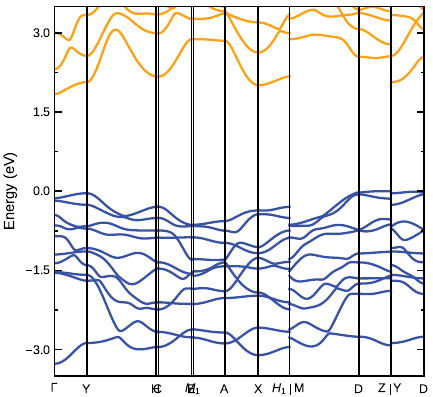}
\end{minipage}
&
\begin{minipage}{0.35\textwidth}
\centering
\textbf{\ch{CsCdGaP2}}\\[-0.10em]
\includegraphics[width=\linewidth,height=0.5\textheight,keepaspectratio]{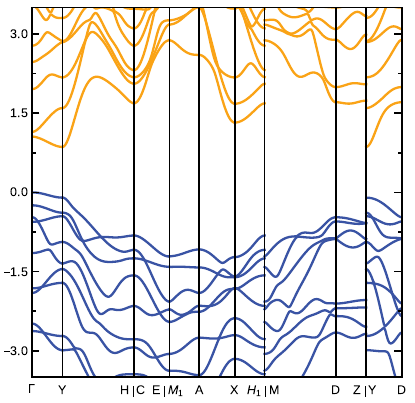}
\end{minipage}
\\[5em]

\begin{minipage}{0.37\textwidth}
\centering
\textbf{\ch{CsCdInP2}}\\[-0.10em]
\includegraphics[width=\linewidth,height=0.5\textheight,keepaspectratio]{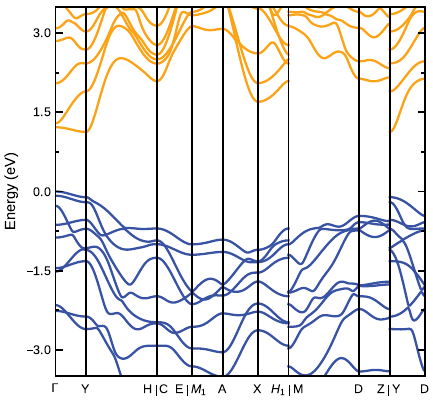}
\end{minipage}
&
\begin{minipage}{0.35\textwidth}
\centering
\textbf{\ch{CsCdAlP2}}\\[-0.10em]
\includegraphics[width=\linewidth,height=0.5\textheight,keepaspectratio]{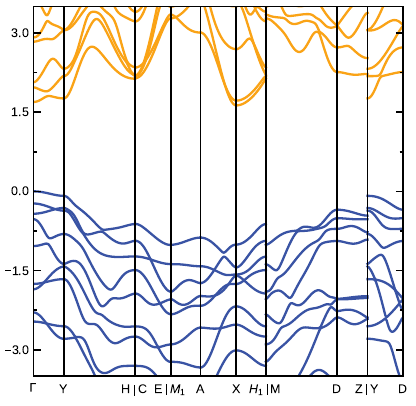}
\end{minipage}
&
\begin{minipage}{0.35\textwidth}
\centering
\textbf{\ch{CsCdScP2}}\\[-0.10em]
\includegraphics[width=\linewidth,height=0.5\textheight,keepaspectratio]{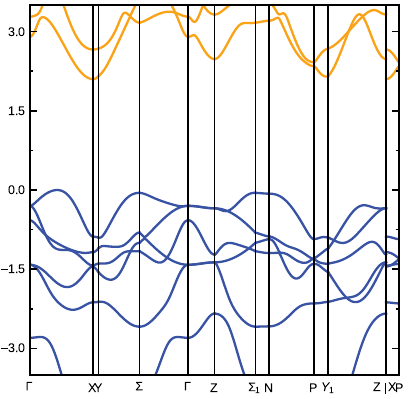}
\end{minipage}
\\[5em]

\end{tabular}
\caption*{\textbf{Supplementary Figure 5. (Continued.)}}
\end{figure}

\clearpage

\begin{figure}[p]
\centering
\setlength{\tabcolsep}{-2pt}
\begin{tabular}{@{}c@{}c@{}c@{}}

\begin{minipage}{0.37\textwidth}
\centering
\textbf{\ch{CsZnGaP2}}\\[-0.10em]
\includegraphics[width=\linewidth,height=0.5\textheight,keepaspectratio]{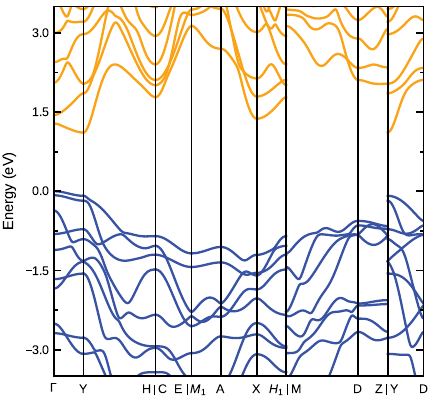}
\end{minipage}
&
\begin{minipage}{0.35\textwidth}
\centering
\textbf{\ch{CsZnInP2}}\\[-0.10em]
\includegraphics[width=\linewidth,height=0.5\textheight,keepaspectratio]{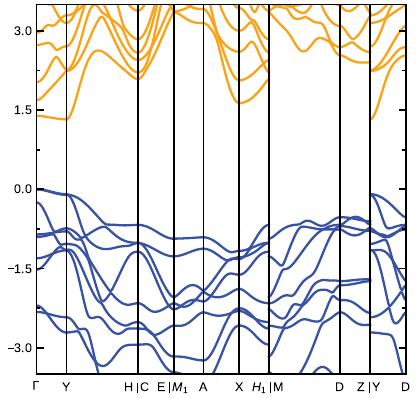}
\end{minipage}
&
\begin{minipage}{0.35\textwidth}
\centering
\textbf{\ch{CsZnAlP2}}\\[-0.10em]
\includegraphics[width=\linewidth,height=0.5\textheight,keepaspectratio]{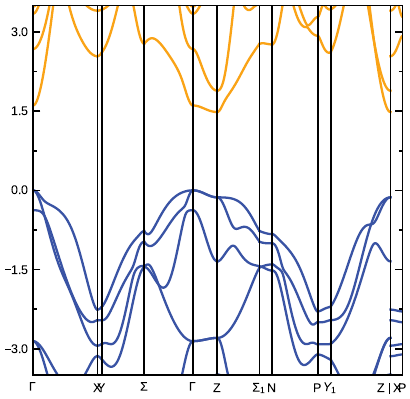}
\end{minipage}
\\[5em]

\begin{minipage}{0.37\textwidth}
\centering
\textbf{\ch{CsZnScP2}}\\[-0.10em]
\includegraphics[width=\linewidth,height=0.5\textheight,keepaspectratio]{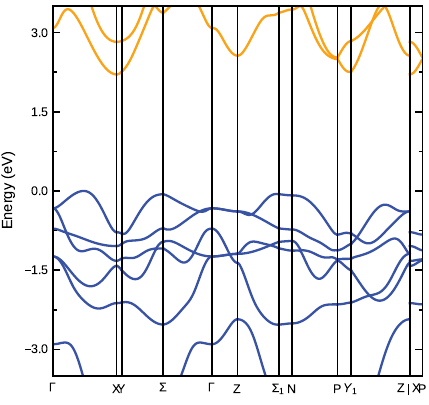}
\end{minipage}
&
\begin{minipage}{0.35\textwidth}
\centering
\textbf{\ch{CsMgGaP2}}\\[-0.10em]
\includegraphics[width=\linewidth,height=0.5\textheight,keepaspectratio]{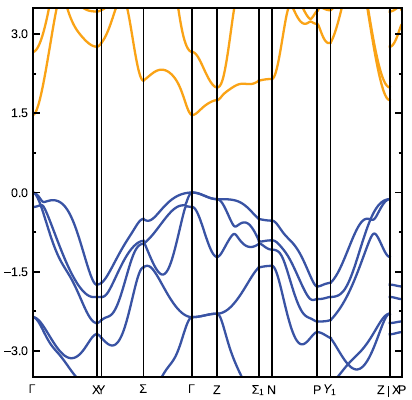}
\end{minipage}
&
\begin{minipage}{0.35\textwidth}
\centering
\textbf{\ch{CsMgInP2}}\\[-0.10em]
\includegraphics[width=\linewidth,height=0.5\textheight,keepaspectratio]{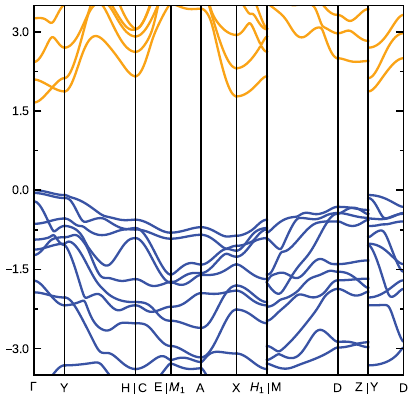}
\end{minipage}
\\[5em]

\begin{minipage}{0.37\textwidth}
\centering
\textbf{\ch{CsMgAlP2}}\\[-0.10em]
\includegraphics[width=\linewidth,height=0.5\textheight,keepaspectratio]{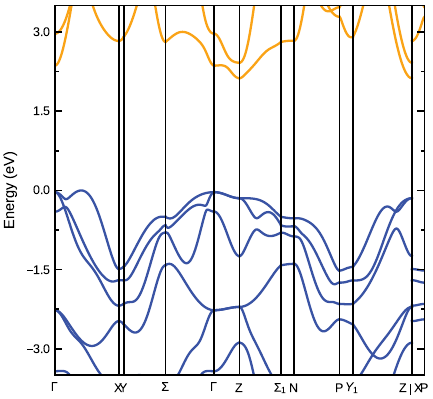}
\end{minipage}
&
\begin{minipage}{0.35\textwidth}
\centering
\textbf{\ch{CsMgScP2}}\\[-0.10em]
\includegraphics[width=\linewidth,height=0.5\textheight,keepaspectratio]{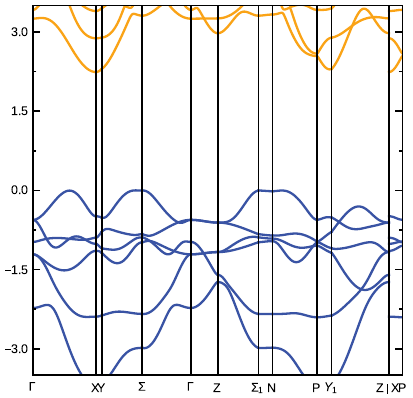}
\end{minipage}
&
\begin{minipage}{0.35\textwidth}
\centering
\textbf{\ch{CsCaInP2}}\\[-0.10em]
\includegraphics[width=\linewidth,height=0.5\textheight,keepaspectratio]{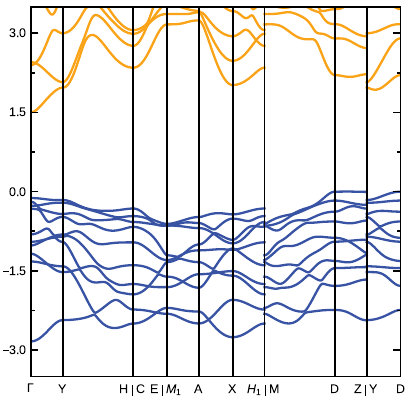}
\end{minipage}
\\[5em]

\end{tabular}
\caption*{\textbf{Supplementary Figure 5. (Continued.)}}
\end{figure}

\clearpage

\begin{figure}[!htbp]
    \centering
    \includegraphics[width=0.70\linewidth]{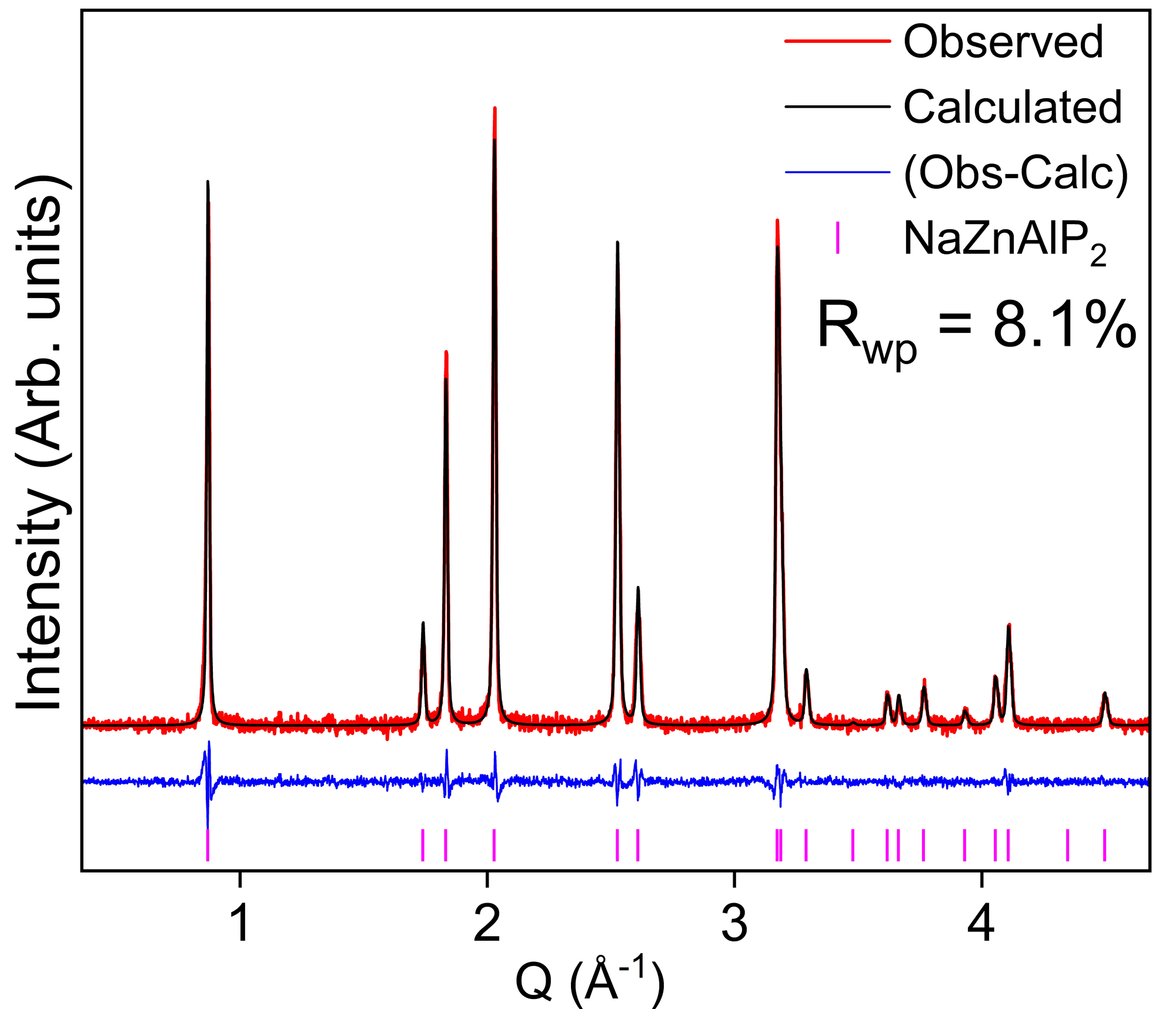}
    \caption*{\textbf{Supplementary Figure 6.} Rietveld refinement of the powder X-ray diffraction (PXRD) pattern of \ch{NaZnAlP2}. The observed (red), calculated (black), and difference (blue) profiles are shown, with vertical tick marks indicating the expected Bragg reflection positions.
    }
\end{figure}

\clearpage

\begin{figure}[!htbp]
    \centering
    \includegraphics[width=1\linewidth]{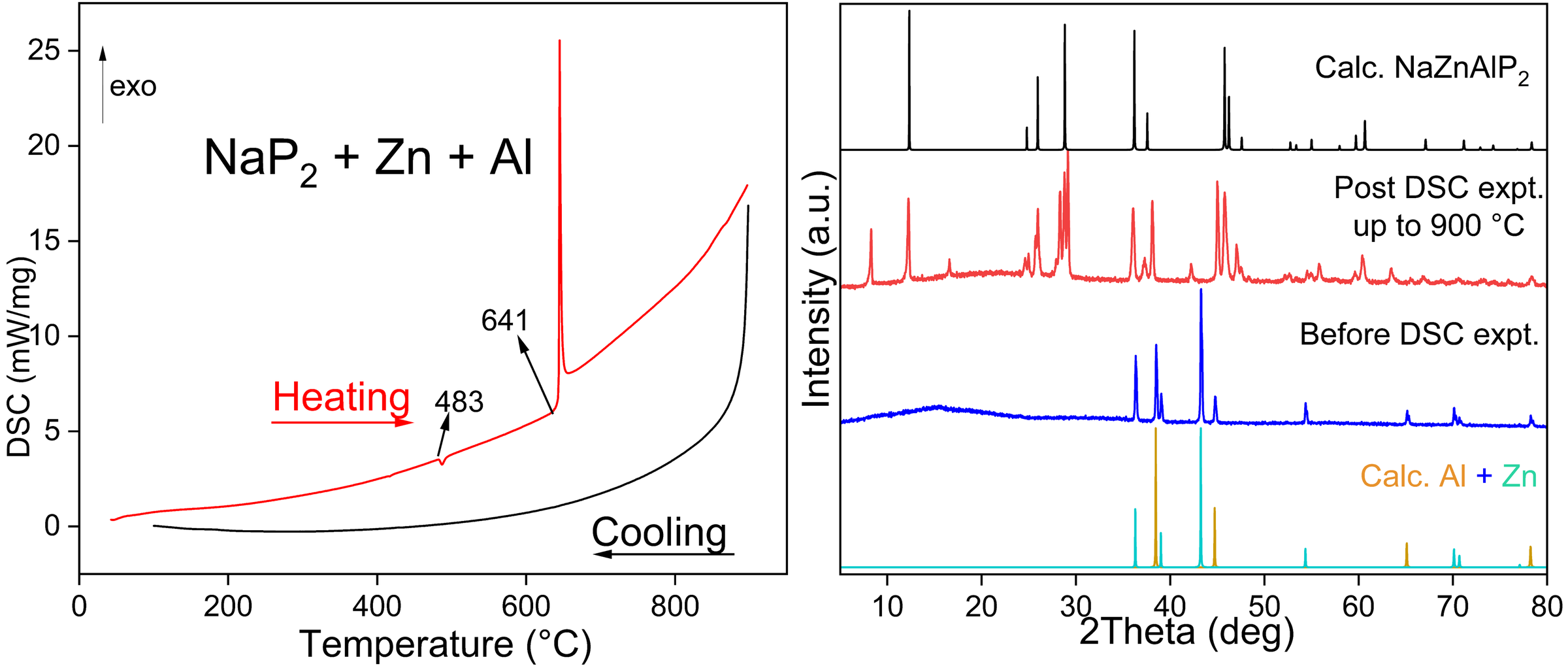}
    \caption*{\textbf{Supplementary Figure 7.} Use of the prereacted binary phase NaP\textsubscript{2}.  DSC  curves (left panel) collected during heating and cooling showing multiple thermal events at 483 °C and 641 °C.  PXRD patterns (right panel) collected before (blue) and after (red) the DSC up to 900 °C, compared with the calculated NaZnAlP\textsubscript{2} pattern (black). The final pattern contains NaZnAlP\textsubscript{2}, as well as NaZn\textsubscript{4}P\textsubscript{3} and AlP impurities.}
\end{figure}

\clearpage

\begin{figure}[!htbp]
    \centering
    \includegraphics[width=1\linewidth]{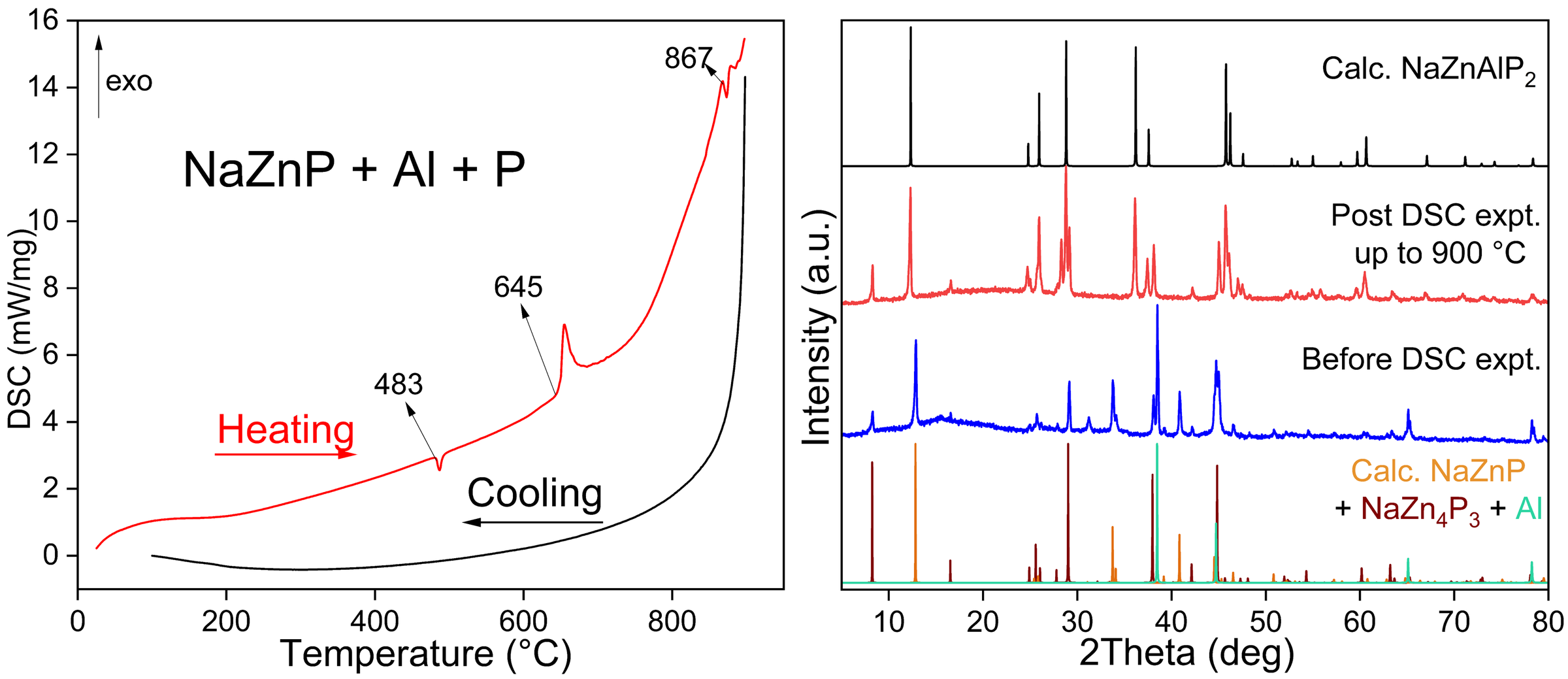}
    \caption*{\textbf{Supplementary Figure 8.} Simplified route from ternary and elemental reactants. DSC  plot (left panel) collected during heating and cooling showing multiple thermal events at 483 °C, 645 °C and 867 °C.  PXRD patterns (right panel) collected before (blue) and after (red) the DSC up to 900 °C, compared with the calculated NaZnAlP\textsubscript{2} pattern (black). The final product  contains NaZn\textsubscript{4}P\textsubscript{3} and AlP as impurities.}
\end{figure}
\clearpage

\begin{figure}[!htbp]
 \includegraphics[width=\linewidth]{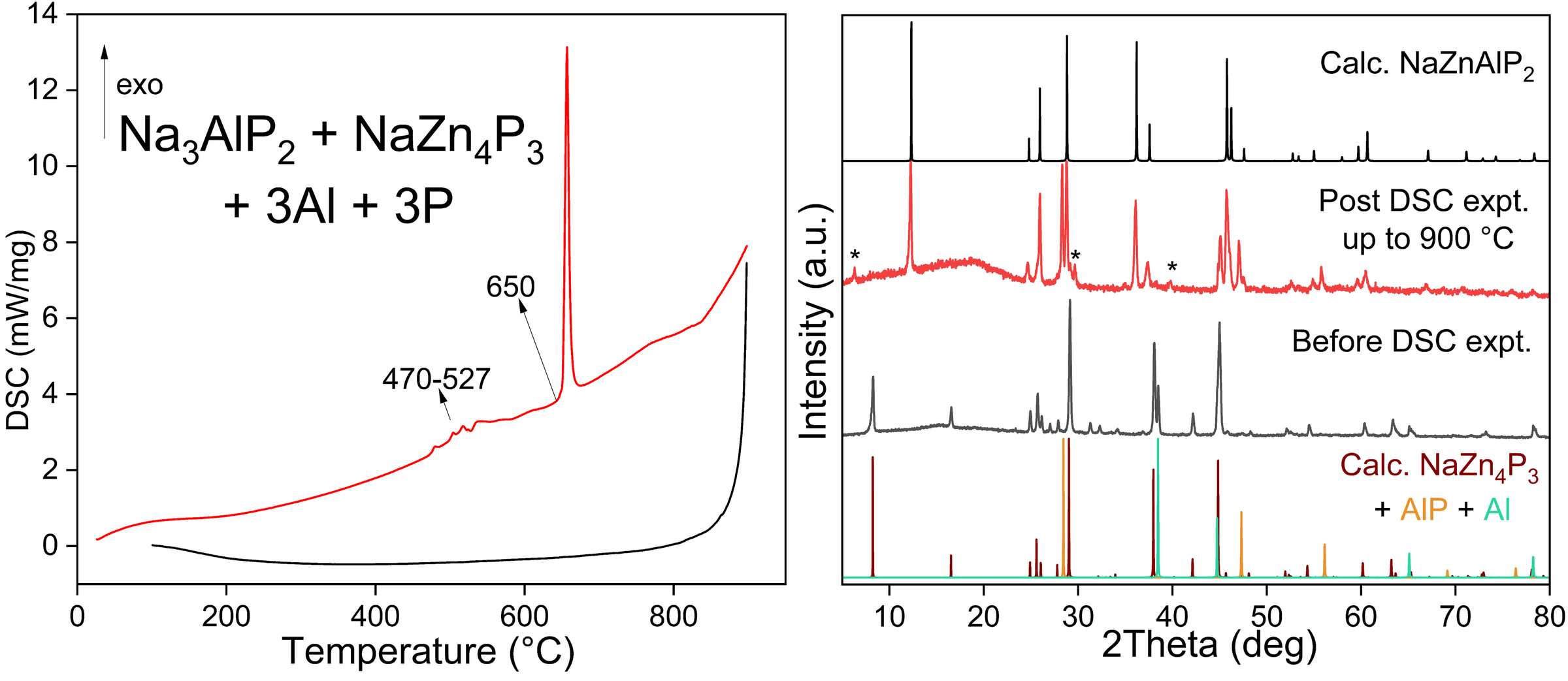}
 \caption*{\textbf{Supplementary Figure 9.} Reaction of multiple binary and ternary precursors. DSC  plot (left panel) collected during heating and cooling showing multiple thermal events between 470 -  527 °C and at 650 °C. PXRD patterns (right panel) collected before (blue) and after (red) the DSC experiment up to 900 °C, compared with the calculated NaZnAlP\textsubscript{2} pattern (black). The final diffraction pattern contains AlP, along with some unidentifiable peaks, which are denoted with asterisks.}
\end{figure}
\clearpage

\begin{figure}[!htbp]
    \centering
    \includegraphics[width=1\linewidth]{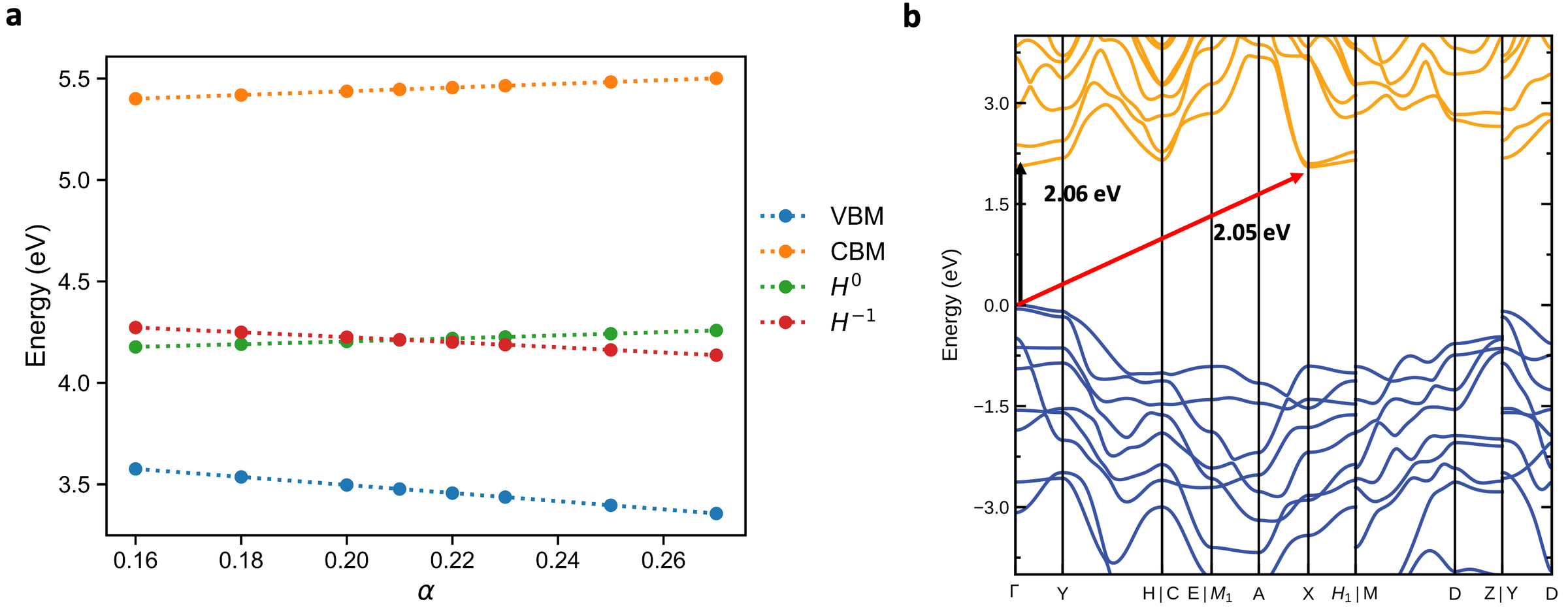}
    \caption*{\textbf{Supplementary Figure 10.} a) The single-particle energy level of the localized hydrogen interstitial in charge states $\mathrm{H}_i^{0}$ (green) and $\mathrm{H}_i^{-1}$ (red) as a function of the exchange fraction ($\alpha$). Valence (blue) and conduction (orange) band edges are shown for reference. b) Calculated bandgap of ground-state \ch{NaZnAlP2} with $\alpha$ = 21\%.
    The exact-exchange fraction, $\alpha$, was determined by satisfying the generalized Koopmans' condition. Following the approach of Bischoff et al., we evaluated the single-particle energy levels of a localized hydrogen interstitial defect in two charge states, $\mathrm{H}_i^{0}$ and $\mathrm{H}_i^{-1}$, as a function of $\alpha$. In this approach, the optimal value of $\alpha$ is identified from the intersection of the occupied defect level of $\mathrm{H}_i^{0}$ and the corresponding unoccupied defect level of $\mathrm{H}_i^{-1}$.To apply this procedure, a $2 \times 4 \times 3$ supercell containing 240 atoms was constructed, and a hydrogen interstitial defect, $\mathrm{H}_i$, was introduced using the Python Charge Defects Toolkit (PyCDT). The defect levels were then calculated over a range of $\alpha$ values for both charge states. The two levels intersect at $\alpha$ = 21\%, indicating fulfillment of the generalized Koopmans' condition. This value was therefore used as the exact-exchange fraction for the subsequent hybrid-functional calculations.

    }
\end{figure}

\clearpage
\begin{figure}
    \centering
    \includegraphics[width=0.5\linewidth]{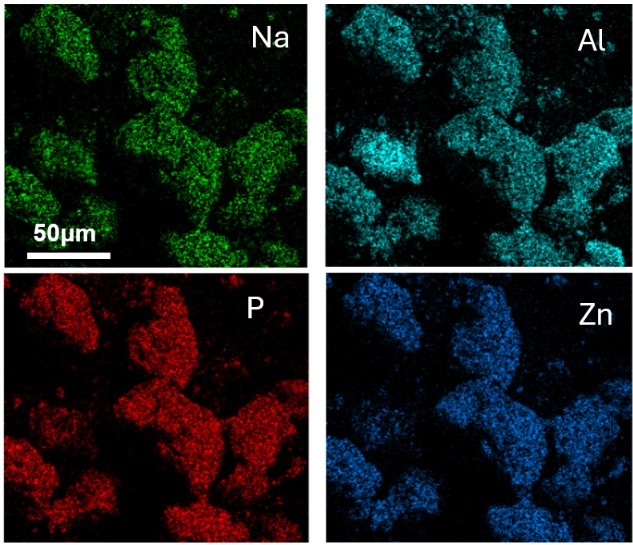}
    \caption*{\textbf{Supplementary Figure 11.} Elemental mapping from energy-dispersive X-ray spectroscopy (EDS) to illustrate the distribution of Na, Zn, Al and P in a NaZnAlP\textsubscript{2} sample. The scale is the same for all EDS maps. The brighter regions in the Al map corresponds to AlO\textsubscript{3}, from the alumina crucible used. 
  \textit{Below:} Quantitative EDS results from multiple spots, normalized to Na = 1, giving an average composition of \textbf{NaZn\textsubscript{0.9(1)}Al\textsubscript{0.95(3)}P\textsubscript{1.8(1)}} for the quaternary compound.}
\end{figure}

\begin{table}
\centering

\begin{tabular}{|c|l |l |l |l|}\hline   
 & \textbf{Na} & \textbf{Zn} & \textbf{Al} & \textbf{P} \\\hline
 & 1 & 1.03 & 0.93 & 1.95 \\\hline
 & 1 & 0.94 & 0.91 & 1.81 \\\hline
 & 1 & 0.90 & 0.95 & 1.70 \\\hline
 & 1 & 0.99 & 1.00 & 1.88 \\\hline
 & 1 & 0.85 & 0.95 & 1.63 \\\hline
\textbf{AVER.} & \textbf{1} & \textbf{0.9} & \textbf{0.95} & \textbf{1.8} \\\hline
\textbf{ST.DEV} & \textbf{0} & \textbf{0.1} & \textbf{0.03} & \textbf{0.1} \\ \hline

\end{tabular}

\end{table}

\clearpage
\begin{figure}
    \centering
    \includegraphics[width=0.5\linewidth]{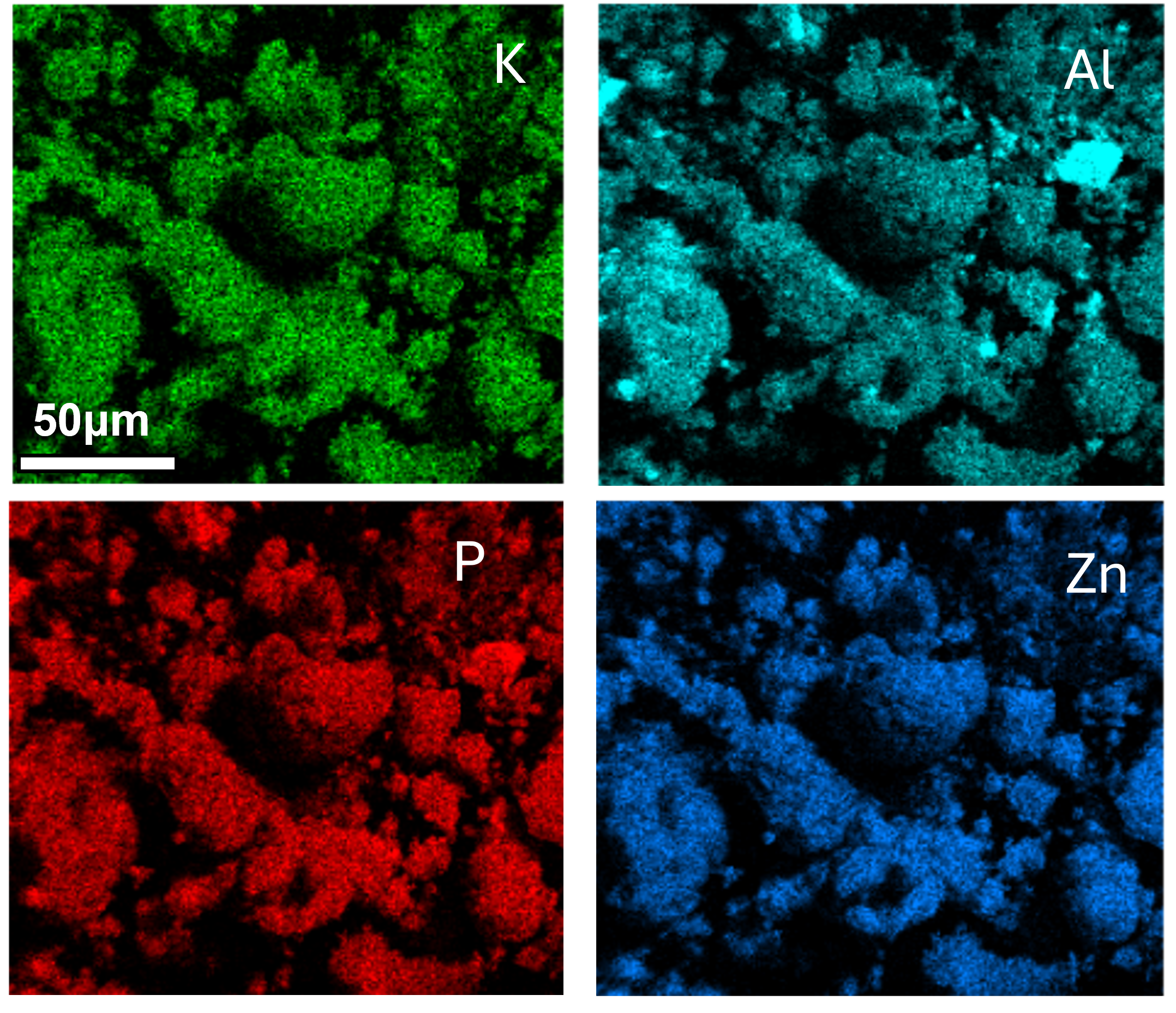}
    \caption*{\textbf{Supplementary Figure 12.} Elemental mapping from energy-dispersive X-ray spectroscopy
to illustrate the distribution of K, Zn, Al and P in a KZnAlP\textsubscript{2} sample. The scale is the same for all EDS maps. The brighter regions in the Al map corresponds to the impurity phase, AlP.
\textit{Below: }Quantitative EDS results from multiple spots,
normalized to K = 1, giving an average composition of KZn\textsubscript{0.9(1)}Al\textsubscript{1.2(2)}P\textsubscript{1.9(1)} for
the quaternary compound.}
\end{figure}

\begin{table}
\centering

\begin{tabular}{|c|c|c|c|c|}\hline   
 & \textbf{K} & \textbf{Zn} & \textbf{Al} & \textbf{P} \\\hline
 & 1 & 0.88 & 1.00 & 1.77 \\\hline
 & 1 & 0.84 & 1.09 & 1.73 \\\hline
 & 1 & 1.04 & 1.22 & 1.98 \\\hline
 & 1 & 0.94 & 1.40 & 1.86 \\\hline
 & 1 & 1.04 & 1.26 & 2.01 \\\hline
\textbf{AVER.} & \textbf{1} & \textbf{0.9} & \textbf{1.2} & \textbf{1.9} \\\hline
\textbf{ST.DEV} & \textbf{0} & \textbf{0.1} & \textbf{0.2} & \textbf{0.1} \\ \hline

\end{tabular}

\end{table}

\clearpage

\begin{figure}
    \centering
    \includegraphics[width=0.5\linewidth]{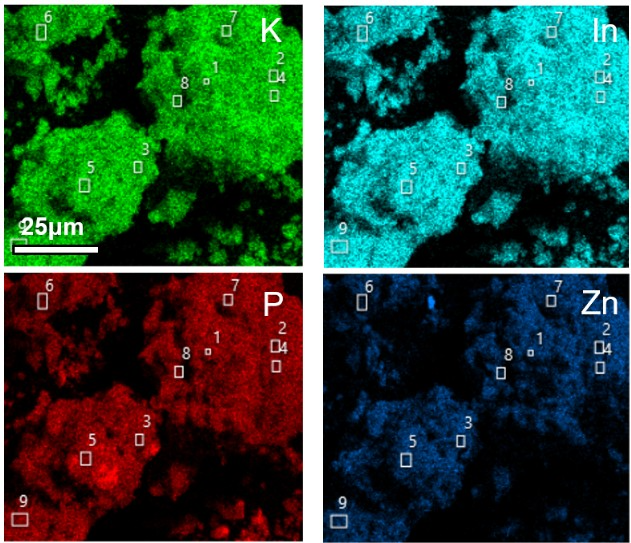}
    \caption*{\textbf{Supplementary Figure 13.} Elemental mapping from energy-dispersive X-ray spectroscopy to illustrate the distribution of K, Zn, In and P in a KZnInP\textsubscript{2} sample.. The scale is the same for all EDS maps. 
    \textit{Below}: Quantitative EDS results from multiple spots, normalized to K = 1, giving an average composition of \textbf{KZn\textsubscript{1.0(1)}In\textsubscript{1.00(5)}P\textsubscript{1.9(1)}} for the quaternary compound.}
\end{figure}
\begin{table}
\centering

\begin{tabular}{|l |l |l |l |l|}\hline   
 & \textbf{K} & \textbf{Zn} & \textbf{In} & \textbf{P} \\\hline
 & 1 & 1.06 & 1.06 & 2.02 \\\hline
 & 1 & 0.83 & 0.97 & 1.76 \\\hline
 & 1 & 1.06 & 0.99 & 1.96 \\\hline
 & 1 & 1.03 & 0.95 & 1.89 \\\hline
 & 1 & 1.11 & 1.04 & 2.03 \\\hline
\textbf{AVER.} & \textbf{1} & \textbf{1.0} & \textbf{1.00} & \textbf{1.9} \\\hline
\textbf{ST.DEV} & \textbf{0} & \textbf{0.1} & \textbf{0.05} & \textbf{0.1} \\ \hline

\end{tabular}

\end{table}

\clearpage

\begin{figure}
    \centering
    \includegraphics[width=0.5\linewidth]{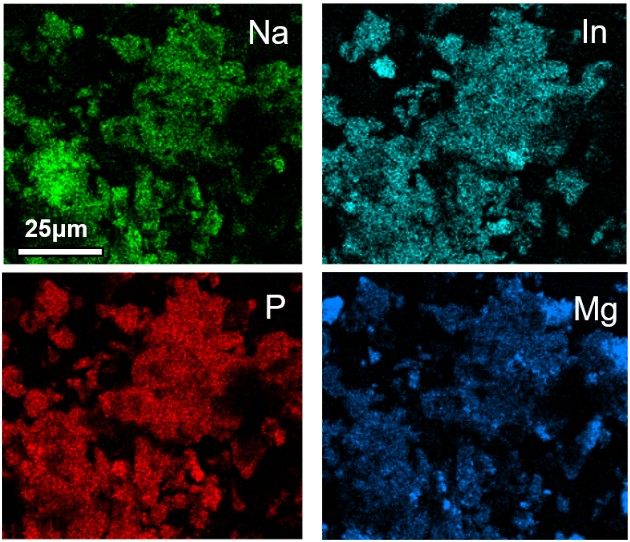}
    \caption*{\textbf{Supplementary Figure 14.} Elemental mapping from energy-dispersive X-ray spectroscopy to illustrate the distribution of Na, Mg, In and P in a NaMgInP\textsubscript{2} sample.. The brighter regions in the maps corresponds to impurity phases, InP and amorphous Mg-containing oxides that were not detected through PXRD. The scale is the same for all EDS maps. 
    \textit{Below}: Quantitative EDS results from multiple spots, normalized to Na = 1, giving an average composition of \textbf{NaMg\textsubscript{1.2(2)}In\textsubscript{0.9(2)}P\textsubscript{2.0(2)}} for the quaternary compound.}
\end{figure} 

\begin{table}
\centering

\begin{tabular}{|l |c|l |l |l|}\hline   
 & \textbf{Na} & \textbf{Mg} & \textbf{In} & \textbf{P} \\\hline
 & 1 & 1.19 & 0.74 & 1.78 \\\hline
 & 1 & 1.09 & 0.92 & 1.89 \\\hline
 & 1 & 1.62 & 0.93 & 1.97 \\\hline
 & 1 & 1.09 & 1.19 & 2.36 \\\hline
 & 1 & 1.01 & 0.84 & 2.11 \\\hline
\textbf{AVER.} & \textbf{1} & \textbf{1.2} & \textbf{0.9} & \textbf{2.0} \\\hline
\textbf{ST.DEV} & \textbf{0} & \textbf{0.2} & \textbf{0.2} & \textbf{0.2} \\ \hline

\end{tabular}

\end{table}

\clearpage

\setlength{\tabcolsep}{2pt}
\renewcommand{\arraystretch}{2.0}

\begin{longtable}{l
>{\centering\arraybackslash}p{4.0cm}
>{\centering\arraybackslash}p{4.0cm}
>{\centering\arraybackslash}p{4.0cm}}
\caption*{\textbf{Supplementary Table 1 (pages 25--28).} Calculated energies above hull for each composition in the ground-state structure, as well as for locally stable structures.}\\

\toprule
\textbf{Composition} & \textbf{$P3m1$} & \textbf{$P2/m$} & \textbf{$I\bar{4}m2$} \\
\midrule
\endfirsthead

\bottomrule
\endlastfoot

\ch{NaCdGaP2} &
\makecell[c]{0.082} &
\makecell[c]{0.025} &
\makecell[c]{--} \\[11pt]
\ch{NaCdInP2} &
\makecell[c]{-0.009} &
\makecell[c]{-0.011} &
\makecell[c]{--} \\
\ch{NaCdAlP2} &
\makecell[c]{0.058} &
\makecell[c]{-0.018} &
\makecell[c]{--} \\
\ch{NaCdScP2} &
\makecell[c]{0.069} &
\makecell[c]{0.092} &
\makecell[c]{--} \\
\ch{NaZnGaP2} &
\makecell[c]{0.027} &
\makecell[c]{0.023} &
\makecell[c]{--} \\
\ch{NaZnInP2} &
\makecell[c]{-0.004} &
\makecell[c]{0.024} &
\makecell[c]{--} \\
\ch{NaZnAlP2} &
\makecell[c]{-0.012} &
\makecell[c]{-0.022} &
\makecell[c]{--} \\
\ch{NaZnScP2} &
\makecell[c]{0.095} &
\makecell[c]{0.136} &
\makecell[c]{--} \\
\ch{NaMgGaP2} &
\makecell[c]{-0.002} &
\makecell[c]{-0.025} &
\makecell[c]{--} \\
\ch{NaMgInP2} &
\makecell[c]{-0.021} &
\makecell[c]{-0.022} &
\makecell[c]{--} \\
\ch{NaMgAlP2} &
\makecell[c]{0.004} &
\makecell[c]{-0.036} &
\makecell[c]{--} \\
\ch{NaMgScP2} &
\makecell[c]{0.071} &
\makecell[c]{0.081} &
\makecell[c]{--} \\
\ch{NaCaGaP2} &
\makecell[c]{0.181} &
\makecell[c]{0.094} &
\makecell[c]{--} \\
\ch{NaCaInP2} &
\makecell[c]{0.101} &
\makecell[c]{0.076} &
\makecell[c]{--} \\
\ch{NaCaAlP2} &
\makecell[c]{0.253} &
\makecell[c]{0.126} &
\makecell[c]{--} \\
\ch{NaCaScP2} &
\makecell[c]{0.124} &
\makecell[c]{0.076} &
\makecell[c]{--} \\

\ch{KCdGaP2} &
\makecell[c]{0.063} &
\makecell[c]{0.010} &
\makecell[c]{--} \\[11pt]
\ch{KCdInP2} &
\makecell[c]{-0.036} &
\makecell[c]{-0.041} &
\makecell[c]{--} \\
\ch{KCdAlP2} &
\makecell[c]{0.036} &
\makecell[c]{-0.032} &
\makecell[c]{--} \\
\ch{KCdScP2} &
\makecell[c]{0.048} &
\makecell[c]{--}  &
\makecell[c]{0.062} \\
\ch{KZnGaP2} &
\makecell[c]{0.026} &
\makecell[c]{0.021} &
\makecell[c]{--} \\
\ch{KZnInP2} &
\makecell[c]{-0.008} &
\makecell[c]{0.007} &
\makecell[c]{--} \\
\ch{KZnAlP2} &
\makecell[c]{-0.011} &
\makecell[c]{-0.019} &
\makecell[c]{--} \\
\ch{KZnScP2} &
\makecell[c]{--} &
\makecell[c]{--} &
\makecell[c]{0.076} \\
\ch{KMgGaP2} &
\makecell[c]{0.033} &
\makecell[c]{0.007} &
\makecell[c]{--} \\
\ch{KMgInP2} &
\makecell[c]{-0.025} &
\makecell[c]{-0.032} &
\makecell[c]{--} \\
\ch{KMgAlP2} &
\makecell[c]{0.012} &
\makecell[c]{-0.027} &
\makecell[c]{--} \\
\ch{KMgScP2} &
\makecell[c]{0.110} &
\makecell[c]{0.124} &
\makecell[c]{--} \\
\ch{KCaGaP2} &
\makecell[c]{0.152} &
\makecell[c]{0.069} &
\makecell[c]{--} \\
\ch{KCaInP2} &
\makecell[c]{0.054} &
\makecell[c]{0.023} &
\makecell[c]{--} \\
\ch{KCaAlP2} &
\makecell[c]{0.201} &
\makecell[c]{0.081} &
\makecell[c]{--} \\
\ch{KCaScP2} &
\makecell[c]{0.158} &
\makecell[c]{0.097} &
\makecell[c]{--} \\
\ch{RbCdGaP2} &
\makecell[c]{0.061} &
\makecell[c]{0.014} &
\makecell[c]{--} \\[11pt]
\ch{RbCdInP2} &
\makecell[c]{-0.030} &
\makecell[c]{-0.035} &
\makecell[c]{--} \\
\ch{RbCdAlP2} &
\makecell[c]{0.027} &
\makecell[c]{-0.040} &
\makecell[c]{--} \\
\ch{RbCdScP2} &
\makecell[c]{--} &
\makecell[c]{--} &
\makecell[c]{0.025} \\
\ch{RbZnGaP2} &
\makecell[c]{-0.027} &
\makecell[c]{-0.031} &
\makecell[c]{--} \\
\ch{RbZnInP2} &
\makecell[c]{-0.048} &
\makecell[c]{-0.038} &
\makecell[c]{--} \\
\ch{RbZnAlP2} &
\makecell[c]{-0.102} &
\makecell[c]{-0.112} &
\makecell[c]{-0.106} \\
\ch{RbZnScP2} &
\makecell[c]{--} &
\makecell[c]{--} &
\makecell[c]{-0.048} \\
\ch{RbMgGaP2} &
\makecell[c]{-0.007} &
\makecell[c]{-0.033} &
\makecell[c]{--} \\
\ch{RbMgInP2} &
\makecell[c]{-0.049} &
\makecell[c]{-0.059} &
\makecell[c]{--} \\
\ch{RbMgAlP2} &
\makecell[c]{-0.084} &
\makecell[c]{-0.123} &
\makecell[c]{-0.100}  \\
\ch{RbMgScP2} &
\makecell[c]{--} &
\makecell[c]{--} &
\makecell[c]{0.0} \\
\ch{RbCaGaP2} &
\makecell[c]{0.163} &
\makecell[c]{0.081} &
\makecell[c]{--} \\
\ch{RbCaInP2} &
\makecell[c]{0.44} &
\makecell[c]{0.015} &
\makecell[c]{--} \\
\ch{RbCaAlP2} &
\makecell[c]{0.151} &
\makecell[c]{0.034} &
\makecell[c]{--} \\
\ch{RbCaScP2} &
\makecell[c]{0.171} &
\makecell[c]{0.111} &
\makecell[c]{--} \\

\ch{CsCdGaP2} &
\makecell[c]{0.079} &
\makecell[c]{0.035} &
\makecell[c]{--} \\[11pt]
\ch{CsCdInP2} &
\makecell[c]{-0.012} &
\makecell[c]{-0.017} &
\makecell[c]{--} \\
\ch{CsCdAlP2} &
\makecell[c]{0.062} &
\makecell[c]{-0.002} &
\makecell[c]{--} \\
\ch{CsCdScP2} &
\makecell[c]{--} &
\makecell[c]{--} &
\makecell[c]{0.018} \\
\ch{CsZnGaP2} &
\makecell[c]{-0.006} &
\makecell[c]{-0.009} &
\makecell[c]{--} \\
\ch{CsZnInP2} &
\makecell[c]{-0.024} &
\makecell[c]{-0.015} &
\makecell[c]{--} \\
\ch{CsZnAlP2} &
\makecell[c]{--} &
\makecell[c]{--} &
\makecell[c]{-0.070} \\
\ch{CsZnScP2} &
\makecell[c]{--} &
\makecell[c]{--} &
\makecell[c]{-0.053} \\
\ch{CsMgGaP2} &
\makecell[c]{--} &
\makecell[c]{--} &
\makecell[c]{-0.025} \\
\ch{CsMgInP2} &
\makecell[c]{-0.031} &
\makecell[c]{-0.041} &
\makecell[c]{-0.037} \\
\ch{CsMgAlP2} &
\makecell[c]{--} &
\makecell[c]{--} &
\makecell[c]{-0.062} \\
\ch{CsMgScP2} &
\makecell[c]{--} &
\makecell[c]{--} &
\makecell[c]{-0.017} \\
\ch{CsCaGaP2} &
\makecell[c]{0.168} &
\makecell[c]{0.091} &
\makecell[c]{--} \\
\ch{CsCaInP2} &
\makecell[c]{0.058} &
\makecell[c]{0.028} &
\makecell[c]{--} \\
\ch{CsCaAlP2} &
\makecell[c]{0.206} &
\makecell[c]{0.090} &
\makecell[c]{--} \\
\ch{CsCaScP2} &
\makecell[c]{0.177} &
\makecell[c]{0.119} &
\makecell[c]{--} \\

\bottomrule
\end{longtable}

\clearpage

\setlength\LTleft{\fill}
\setlength\LTright{\fill}

\begin{longtable}{lcccc}
\caption*{\textbf{Supplementary Table 2 (pages 29--31).} HSE-relaxed lattice parameters and unit-cell volumes.}
\label{tab:relaxed_lattice} \\

\toprule
Compound & Structure & $a$ (\AA) & $c$ (\AA) & Volume (\AA$^{3}$) \\
\midrule
\endfirsthead

\bottomrule
\endlastfoot

\ch{NaCdGaP2} & $P2/m$ & 7.24 & 7.27 & 214.61 \\
\ch{NaCdInP2} & $P2/m$ & 7.38 & 7.42 & 233.52 \\
\ch{NaCdAlP2} & $P2/m$ & 7.23 & 7.25 & 212.73 \\
\ch{NaZnGaP2} & $P2/m$ & 6.87 & 7.26 & 197.00 \\
\ch{NaZnInP2} & $P3m1$ & 4.08 & 7.55 & 109.06 \\
\ch{NaZnAlP2} & $P2/m$ & 6.87 & 7.20 & 195.23 \\
\ch{NaZnAlP2} & $P3m1$ & 3.97 & 7.20 & 98.11 \\
\ch{NaMgGaP2} & $P2/m$ & 7.16 & 7.16 & 207.74 \\
\ch{NaMgInP2} & $P2/m$ & 7.24 & 7.38 & 227.00 \\
\ch{NaMgInP2} & $P3m1$ & 4.24 & 7.27 & 113.07 \\
\ch{NaMgAlP2} & $P2/m$ & 7.13 & 7.17 & 206.54 \\
\ch{KCdGaP2} & $P2/m$ & 7.30 & 7.97 & 240.11 \\
\ch{KCdInP2} & $P2/m$ & 7.50 & 8.07 & 260.46 \\
\ch{KCdAlP2} & $P2/m$ & 7.28 & 7.96 & 238.44 \\
\ch{KZnGaP2} & $P2/m$ & 6.95 & 7.95 & 220.64 \\
\ch{KZnInP2} & $P3m1$ & 4.13 & 8.27 & 121.89 \\
\ch{KZnAlP2} & $P2/m$ & 6.94 & 7.91 & 219.14 \\
\ch{KZnAlP2} & $P3m1$ & 4.00 & 7.92 & 109.94 \\
\ch{KMgGaP2} & $P2/m$ & 7.24 & 7.90 & 234.09 \\
\ch{KMgInP2} & $P2/m$ & 7.45 & 7.99 & 255.10 \\
\ch{KMgAlP2} & $P2/m$ & 7.23 & 7.90 & 233.12 \\
\ch{KCaInP2} & $P2/m$ & 7.97 & 8.10 & 286.19 \\
\ch{RbCdGaP2} & $P2/m$ & 7.33 & 8.27 & 251.15 \\
\ch{RbCdInP2} & $P2/m$ & 7.53 & 8.38 & 272.48 \\
\ch{RbCdAlP2} & $P2/m$ & 7.31 & 8.28 & 249.62 \\
\ch{RbCdScP2} & $I\bar4m2$ & 4.38 & 14.37 & 275.93 \\
\ch{RbZnGaP2} & $P2/m$ & 6.98 & 8.25 & 230.85 \\
\ch{RbZnInP2} & $P3m1$ & 4.14 & 8.56 & 127.24 \\
\ch{RbZnAlP2} & $P2/m$ & 6.97 & 8.22 & 229.58 \\
\ch{RbZnScP2} & $I\bar4m2$ & 4.23 & 14.34 & 257.06 \\
\ch{RbMgGaP2} & $P2/m$ & 7.27 & 8.22 & 245.33 \\
\ch{RbMgInP2} & $P2/m$ & 7.48 & 8.31 & 267.04 \\
\ch{RbMgAlP2} & $P2/m$ & 7.26 & 8.22 & 244.57 \\
\ch{RbMgScP2} & $I\bar4m2$ & 4.42 & 14.25 & 278.65 \\
\ch{RbCaInP2} & $P2/m$ & 8.13 & 8.32 & 300.48 \\
\ch{RbCaAlP2} & $P2/m$ & 7.99 & 8.26 & 277.11 \\
\ch{CsCdGaP2} & $P2/m$ & 7.36 & 8.63 & 264.16 \\
\ch{CsCdInP2} & $P2/m$ & 7.56 & 8.74 & 286.44 \\
\ch{CsCdAlP2} & $P2/m$ & 7.33 & 8.64 & 262.58 \\
\ch{CsCdScP2} & $I\bar4m2$ & 4.41 & 14.96 & 291.21 \\
\ch{CsZnGaP2} & $P2/m$ & 7.01 & 8.59 & 242.63 \\
\ch{CsZnInP2} & $P3m1$ & 4.16 & 8.91 & 133.62 \\
\ch{CsZnAlP2} & $I\bar4m2$ & 4.03 & 15.07 & 244.44 \\
\ch{CsZnScP2} & $I\bar4m2$ & 4.26 & 14.97 & 272.01 \\
\ch{CsMgGaP2} & $I\bar4m2$ & 4.15 & 15.05 & 259.66 \\
\ch{CsMgInP2} & $P2/m$ & 7.51 & 8.68 & 281.42 \\
\ch{CsMgAlP2} & $I\bar4m2$ & 4.17 & 14.96 & 260.27 \\
\ch{CsMgScP2} & $I\bar4m2$ & 4.46 & 14.78 & 293.34 \\
\ch{CsCaInP2} & $P2/m$ & 8.15 & 8.71 & 316.64 \\
\bottomrule
\end{longtable}
\clearpage

\clearpage 

\setlength{\LTleft}{0pt}
\setlength{\LTright}{0pt}

\begin{longtable}{@{}
>{\raggedright\arraybackslash}m{3.2cm}
>{\centering\arraybackslash}m{3.8cm}
>{\centering\arraybackslash}m{3.8cm}
>{\centering\arraybackslash}m{3.8cm}
@{}}
\caption*{\textbf{Supplementary Table 3 (pages 32--35).} Calculated band gaps (eV) for each composition in the ground-state structure, as well as for locally stable structures.}\\

\toprule
\textbf{Composition} & \textbf{\(P3m1\)} & \textbf{\(P2/m\)} & \textbf{\(I\bar{4}m2\)} \\
\midrule
\endfirsthead

\bottomrule
\endlastfoot

\ch{NaCdGaP2} &
\makecell[c]{--} &
\makecell[c]{1.09 ($\Gamma$--Y)\\1.18 ($\Gamma$--$\Gamma$)} &
\makecell[c]{--} \\[11pt]
\ch{NaCdInP2} &
\makecell[c]{0.78 ($\Gamma$--$\Gamma$)} &
\makecell[c]{1.29 ($\Gamma$--$\Gamma$)} &
\makecell[c]{--} \\[11pt]
\ch{NaCdAlP2} &
\makecell[c]{--} &
\makecell[c]{1.96 ($\Gamma$--X)\\2.02 ($\Gamma$--$\Gamma$)} &
\makecell[c]{--} \\[11pt]
\ch{NaZnGaP2} &
\makecell[c]{1.27 ($\Gamma$--$\Gamma$)} &
\makecell[c]{1.50 \\($\Gamma$--0.0,0.0,0.3)\\1.52 ($\Gamma$--$\Gamma$)} &
\makecell[c]{--} \\[11pt]
\ch{NaZnInP2} &
\makecell[c]{1.81 ($\Gamma$--$\Gamma$)} &
\makecell[c]{1.80 ($\Gamma$--$\Gamma$)} &
\makecell[c]{--} \\[11pt]
\ch{NaZnAlP2} &
\makecell[c]{1.86 ($\Gamma$--M)\\
2.18 ($\Gamma$--$\Gamma$)} &
\makecell[c]{2.17 ($\Gamma$--X)\\
2.18 ($\Gamma$--$\Gamma$)} &
\makecell[c]{--} \\[11pt]
\ch{NaMgGaP2} &
\makecell[c]{1.13 ($\Gamma$--$\Gamma$)} &
\makecell[c]{1.65 ($\Gamma$--$\Gamma$)} &
\makecell[c]{--} \\[11pt]
\ch{NaMgInP2} &
\makecell[c]{1.38 ($\Gamma$--$\Gamma$)} &
\makecell[c]{1.75 ($\Gamma$--$\Gamma$)} &
\makecell[c]{--} \\[11pt]
\ch{NaMgAlP2} &
\makecell[c]{2.21 ($\Gamma$--M)\\
2.25 ($\Gamma$--$\Gamma$)} &
\makecell[c]{2.15 ($\Gamma$--X)\\
2.29 ($\Gamma$--$\Gamma$)} &
\makecell[c]{--} \\[11pt]
\ch{KCdGaP2} &
\makecell[c]{1.00 ($\Gamma$--Y)\\
1.11 ($\Gamma$--$\Gamma$)} &
\makecell[c]{--} &
\makecell[c]{--} \\[11pt]
\ch{KCdInP2} &
\makecell[c]{0.72 ($\Gamma$--$\Gamma$)} &
\makecell[c]{1.28 ($\Gamma$--$\Gamma$)} &
\makecell[c]{--} \\[11pt]
\ch{KCdAlP2} &
\makecell[c]{1.09 ($\Gamma$--$\Gamma$)} &
\makecell[c]{1.91 ($\Gamma$--$\Gamma$)} &
\makecell[c]{--} \\[11pt]
\ch{KZnGaP2} &
\makecell[c]{1.06 ($\Gamma$--$\Gamma$)} &
\makecell[c]{1.31 ($\Gamma$--Y)\\
1.39 ($\Gamma$--$\Gamma$)} &
\makecell[c]{--} \\[11pt]
\ch{KZnInP2} &
\makecell[c]{1.73 ($\Gamma$--$\Gamma$)} &
\makecell[c]{1.56 ($\Gamma$--$\Gamma$)} &
\makecell[c]{--} \\[11pt]
\ch{KZnAlP2} &
\makecell[c]{1.78 ($\Gamma$--Y)\\
2.03 ($\Gamma$--$\Gamma$)} &
\makecell[c]{2.05 ($\Gamma$--$\Gamma$)} &
\makecell[c]{--} \\[11pt]
\ch{KMgGaP2} &
\makecell[c]{1.00 ($\Gamma$--$\Gamma$)} &
\makecell[c]{1.61 ($\Gamma$--$\Gamma$)} &
\makecell[c]{--} \\[11pt]
\ch{KMgInP2} &
\makecell[c]{1.30 ($\Gamma$--$\Gamma$)} &
\makecell[c]{1.75 ($\Gamma$--$\Gamma$)} &
\makecell[c]{--} \\[11pt]
\ch{KMgAlP2} &
\makecell[c]{2.10 ($\Gamma$--$\Gamma$)} &
\makecell[c]{2.09 ($\Gamma$--X)\\
2.16 ($\Gamma$--$\Gamma$)} &
\makecell[c]{--} \\[11pt]
\ch{KCaInP2} &
\makecell[c]{--} &
\makecell[c]{1.51 ($\Gamma$--Z)\\
1.65 ($\Gamma$--$\Gamma$)} &
\makecell[c]{--} \\[11pt]
\ch{RbCdGaP2} &
\makecell[c]{--} &
\makecell[c]{0.94 ($\Gamma$--Y)\\
1.04 ($\Gamma$--$\Gamma$)} &
\makecell[c]{--} \\[11pt]
\ch{RbCdInP2} &
\makecell[c]{0.66 ($\Gamma$--$\Gamma$)} &
\makecell[c]{1.21 ($\Gamma$--Y)\\
1.25 ($\Gamma$--$\Gamma$)} &
\makecell[c]{--} \\[11pt]
\ch{RbCdAlP2} &
\makecell[c]{1.05 ($\Gamma$--$\Gamma$)} &
\makecell[c]{1.82 ($\Gamma$--$\Gamma$)} &
\makecell[c]{--} \\[11pt]
\ch{RbCdScP2} &
\makecell[c]{--} &
\makecell[c]{--} &
\makecell[c]{2.03 \\(0.0,0.0,0.2--X)\\
2.61 ($\Gamma$--$\Gamma$)} \\ 
[11pt]
\ch{RbZnGaP2} &
\makecell[c]{0.99 ($\Gamma$--$\Gamma$)} &
\makecell[c]{1.22 ($\Gamma$--Y)\\
1.31 ($\Gamma$--$\Gamma$)} &
\makecell[c]{--} \\[11pt]
\ch{RbZnInP2} &
\makecell[c]{1.62 ($\Gamma$--$\Gamma$)} &
\makecell[c]{1.45 ($\Gamma$--Y)\\
1.47 ($\Gamma$--$\Gamma$)} &
\makecell[c]{--} \\[11pt]
\ch{RbZnAlP2} &
\makecell[c]{1.72 ($\Gamma$--M)\\
1.94 ($\Gamma$--$\Gamma$)} &
\makecell[c]{1.97 ($\Gamma$--$\Gamma$)} &
\makecell[c]{1.64 ($\Gamma$--Z)\\
1.71 ($\Gamma$--$\Gamma$)}\\[11pt]
\ch{RbZnScP2} &
\makecell[c]{--} &
\makecell[c]{--} &
\makecell[c]{2.14 \\(0.0,0.0,0.2--X)\\
2.68 ($\Gamma$--$\Gamma$)} \\[11pt]
\ch{RbMgGaP2} &
\makecell[c]{0.93 ($\Gamma$--$\Gamma$)} &
\makecell[c]{1.56 ($\Gamma$--$\Gamma$)} &
\makecell[c]{--} \\[11pt]
\ch{RbMgInP2} &
\makecell[c]{1.24 ($\Gamma$--$\Gamma$)} &
\makecell[c]{1.69 ($\Gamma$--$\Gamma$)} &
\makecell[c]{--} \\[11pt]
\ch{RbMgAlP2} &
\makecell[c]{2.02 ($\Gamma$--$\Gamma$)} &
\makecell[c]{2.04 ($\Gamma$--X)\\
2.09 ($\Gamma$--$\Gamma$)} &
\makecell[c]{2.18 \\(0.0,0.0,0.2--Z)\\
2.39 ($\Gamma$--$\Gamma$)} \\[11pt]
\ch{RbMgScP2} &
\makecell[c]{--} &
\makecell[c]{--} &
\makecell[c]{2.20 
\\(0.0,0.0,0.3--X)\\2.52 ($\Gamma$--$\Gamma$)} \\
[11pt]
\ch{RbCaInP2} &
\makecell[c]{--} &
\makecell[c]{1.49 \\(0.5,-0.0,0.0--$\Gamma$)\\
1.62 ($\Gamma$--$\Gamma$)} &
\makecell[c]{--} \\[11pt]
\ch{RbCaAlP2} &
\makecell[c]{--} &
\makecell[c]{1.84 \\(0.5,-0.0,0.1--$\Gamma$)\\
1.97 ($\Gamma$--$\Gamma$)} &
\makecell[c]{--} \\[11pt]
\ch{CsCdGaP2} &
\makecell[c]{--} &
\makecell[c]{0.86 $\Gamma$--Y)\\
0.96 ($\Gamma$--$\Gamma$)} &
\makecell[c]{--} \\[11pt]
\ch{CsCdInP2} &
\makecell[c]{0.67 ($\Gamma$--$\Gamma$)} &
\makecell[c]{1.13 $\Gamma$--Y)\\
1.21 ($\Gamma$--$\Gamma$)} &
\makecell[c]{--} \\[11pt]
\ch{CsCdAlP2} &
\makecell[c]{--} &
\makecell[c]{1.63 $\Gamma$--X)\\
1.69 ($\Gamma$--$\Gamma$)} &
\makecell[c]{--} \\[11pt]
\ch{CsCdScP2} &
\makecell[c]{--} &
\makecell[c]{--} &
\makecell[c]{2.10 \\(0.0,0.0,0.2--X)\\
2.66 ($\Gamma$--$\Gamma$)}  \\[11pt]
\ch{CsZnGaP2} &
\makecell[c]{0.95 ($\Gamma$--$\Gamma$)} &
\makecell[c]{1.09 ($\Gamma$--Y)\\
1.18 ($\Gamma$--$\Gamma$)} &
\makecell[l]{--} \\[11pt]
\ch{CsZnInP2} &
\makecell[c]{1.61 ($\Gamma$--$\Gamma$)} &
\makecell[c]{1.32 ($\Gamma$--Y)\\
1.39 ($\Gamma$--$\Gamma$)} &
\makecell[c]{--} \\[11pt]
\ch{CsZnAlP2} &
\makecell[c]{--} &
\makecell[c]{--} &
\makecell[c]{1.48 \\($\Gamma$--Z)\\ 1.61 ($\Gamma$--$\Gamma$)}  \\ [11pt]
\ch{CsZnScP2} &
\makecell[c]{--} &
\makecell[c]{--} &
\makecell[c]{2.21 \\(0.0,0.0,0.2--X)\\
2.74 ($\Gamma$--$\Gamma$)}  \\[11pt]
\ch{CsMgGaP2} &
\makecell[c]{--} &
\makecell[c]{--} &
\makecell[c]{1.47 ($\Gamma$--$\Gamma$)}  \\ [11pt]
\ch{CsMgInP2} &
\makecell[c]{1.22 ($\Gamma$--$\Gamma$)} &
\makecell[c]{1.67 ($\Gamma$--$\Gamma$)} &
\makecell[c]{1.80 ($\Gamma$--$\Gamma$)} \\ [11pt]
\ch{CsMgAlP2} &
\makecell[c]{--} &
\makecell[c]{--} &
\makecell[c]{2.13 \\(0.0,0.0,0.2--Z)\\
2.27 ($\Gamma$--$\Gamma$)} \\ [11pt]
\ch{CsMgScP2} &
\makecell[c]{--} &
\makecell[c]{--} &
\makecell[c]{2.24 \\(-0.2,0.2,0.3--X)\\
2.58 ($\Gamma$--$\Gamma$)}  \\ [11pt]
\ch{CsCaInP2} &
\makecell[c]{--} &
\makecell[c]{1.51 \\(0.5,-0.0,0.3--$\Gamma$)\\
1.63 ($\Gamma$--$\Gamma$)} &
\makecell[c]{--} \\ [11pt]

\bottomrule
\end{longtable}

\clearpage

\begin{table}[!htbp]
\centering
\footnotesize 
\setlength{\tabcolsep}{10pt}
\renewcommand{\arraystretch}{2.15}
\caption*{\textbf{Supplementary Table 4.} Charge-transition levels for selected defects. All values are reported in eV relative to the VBM.}
\label{tab:ctl}
\begin{tabular}{lccccccc}
\toprule
\textbf{Defect} & \textbf{(0/$-$1)} & \textbf{(0/$-$2)} & \textbf{($-$/$-$2)} & \textbf{($-$/$-$3)} & \textbf{(+/0)} &  \textbf{(+2/+)} & \textbf{(+2/0)}
\\
\midrule
Na$_\mathrm{Al}$ & 0.236 & -- & 0.525 & -- & -- & -- & --\\
Na$_\mathrm{Zn}$ & 0.333 & -- & -- & -- & 0.064 & -- & -- \\
Na$_\mathrm{P}$ & -- & -- & -- & -- & -- & -- & 1.308 \\
V$_\mathrm{Na}$ & 0.137 & -- & -- & -- & -- & -- & --\\
Na$_i$         & -- & -- & -- & -- & 1.700 & -- & -- \\
Zn$_\mathrm{Al}$ & 0.240 & -- & -- & -- & -- & -- & --\\
Zn$_\mathrm{P}$ & -- & -- & -- & -- & 0.928 & 0.747 & -- \\
V$_\mathrm{Zn}$ & 0.464 & -- & 0.740 & -- & -- & -- & -- \\
Zn$_i$          & -- & -- & -- & -- & 1.126 & --  & --\\
Al$_\mathrm{Na}$ & -- & -- & -- & -- & 0.560 & 0.219 & -- \\
Al$_\mathrm{Zn}$ & -- & -- & -- & -- & 1.567 & -- & -- \\
Al$_\mathrm{P}$ & -- & -- & -- & -- & 0.338 & -- & -- \\
V$_\mathrm{Al}$ & -- & -- & -- & 0.734 & -- & -- & --\\
P$_\mathrm{Zn}$ & 1.081 & -- & -- & -- & 1.023 & -- & --\\
P$_\mathrm{Al}$ & 1.275 & -- & 1.303 & -- & 0.408 & 0.294 & --\\
V$_\mathrm{P}$ & -- & -- & -- & -- & 1.673 & -- & --\\
P$_i$          & 0.275 & -- & -- & -- & 0.090 & -- & -- \\
\bottomrule
\end{tabular}
\end{table}

\clearpage

\begin{table}[!htbp]
\centering
\footnotesize
\setlength{\tabcolsep}{10pt}
\renewcommand{\arraystretch}{1.7}

\caption*{\textbf{Supplementary Table 5.} Single-crystal data collection and structure refinement parameters for NaZnAlP$_2$ (CSD no: 2552855).}

\begin{tabular}{@{}ll@{}}
\toprule
\textbf{Parameter} & \textbf{Value} \\
\midrule
Chemical formula & NaZnAlP$_2$ \\
Formula weight / g mol$^{-1}$ & 177.28 \\
Crystal system & Trigonal \\
Space group & $P\bar{3}m1$ \\
$Z$ & 1 \\
$T$, K & 173 \\
$a$, \AA & 3.9610(3) \\
$c$, \AA & 7.1752(2) \\
$V$, \AA$^3$ & 97.49(2) \\
$\lambda$, \AA & 0.71073 \\
$\rho_c$, g\,cm$^{-3}$ & 3.019 \\
$\mu$, mm$^{-1}$ & 7.206 \\
Reflections collected & 1152 \\
Independent reflections/refined parameters & 137/10 \\
$R_\mathrm{int}$ & 0.0648 \\
Goodness-of-fit & 1.141 \\
$R_1$ $(I > 2\sigma(I))$ & 0.0353 \\
$wR_2$ $(I > 2\sigma(I))$ & 0.0615 \\
$R_1$ (all data) & 0.0470 \\
$wR_2$ (all data) & 0.0690 \\
Largest peak and hole / e\,\AA$^{-3}$ & 0.913; $-0.769$ \\
\bottomrule
\end{tabular}
\end{table}

\clearpage
\begin{table}[!htbp]
\centering
\footnotesize
\setlength{\tabcolsep}{10pt}
\renewcommand{\arraystretch}{1.7}

\caption*{\textbf{Supplementary Table 6.} Single-crystal data collection and structure refinement parameters for NaZn$_4$P$_3$ (CSD no: 2604372).}

\begin{tabular}{@{}ll@{}}
\toprule
\textbf{Parameter} & \textbf{Value} \\
\midrule
Chemical formula & NaZn$_4$P$_3$\\
Formula weight / g mol$^{-1}$ & 377.38\\
Crystal system & Trigonal \\
Space group & $R\bar{3}m$\\
$Z$ & 3\\
$T$, K & 173 \\
$a$, \AA & 4.0241(4)\\
$c$, \AA & 32.027(4)\\
$V$, \AA$^3$ & 449.15(11)\\
$\lambda$, \AA & 0.71073 \\
$\rho_c$, g\,cm$^{-3}$ & 4.186\\
$\mu$, mm$^{-1}$ & 16.555\\
Reflections collected & 1140\\
Independent reflections/refined parameters & 206/14\\
$R_\mathrm{int}$ & 0.0454\\
Goodness-of-fit & 1.319\\
$R_1$ $(I > 2\sigma(I))$ & 0.0287\\
$wR_2$ $(I > 2\sigma(I))$ & 0.0699\\
$R_1$ (all data) & 0.0301\\
$wR_2$ (all data) & 0.0701\\
Largest peak and hole / e\,\AA$^{-3}$ & 1.213; -1.279\\
\bottomrule
\end{tabular}
\end{table}

\clearpage
\setlength{\LTleft}{0pt}
\setlength{\LTright}{0pt}

\begin{longtable}{|>{\centering\arraybackslash}p{\dimexpr0.30\linewidth-2\tabcolsep\relax}|
                  >{\centering\arraybackslash}p{\dimexpr0.40\linewidth-2\tabcolsep\relax}|
                  >{\centering\arraybackslash}p{\dimexpr0.30\linewidth-2\tabcolsep\relax}|}
\caption*{\textbf{Supplementary Table 7 (pages 39 and 40).}  Selected reaction conditions targeted for the $\mathrm{AMM^{\prime}P_2}$ compounds.}\\
\hline
\textbf{Starting reagents} & \textbf{Profile} & \textbf{Products} \\
\hline
Na + Zn + Al + 2P  & Ramp to 650 °C for 11hr; dwell for 72 hr & NaZnP, AlP \\
\hline
Na + Zn + Al + 2P (10Sn + 20In)& Ramp to 850 °C for 2hr; dwell for 2 hr; cool to 750 °C over 48hr; dwell for 24 hr; cool to 400 °C over 12hr; centrifuge off In flux & NaZnAlP\textsubscript{2}, AlP, In \\
\hline
Na + Zn + Al + 2P (30Al) & Ramp to 950 °C for 10hr; dwell for 24 hr; cool to 700 °C over 48hr; centrifuge off Al flux & AlP + amorphous compounds \\
\hline
Na + Zn + Al + 2P (20Al + 20In) & Ramp to 950 °C for 10hr; dwell for 24 hr; cool to 700 °C over 48hr; centrifuge off Al/In flux & NaZnAlP\textsubscript{2}, AlP \\
\hline
Na + Zn + Al + 2P (30In) & Ramp to 950 °C for 10hr; dwell for 24 hr; cool to 700 °C over 48hr; centrifuge off In flux & AlP, InP, In + amorphous compounds \\
\hline
Na + Zn + Al + 2P (CsCl) & Ramp to 630 °C for 11hr; dwell for 72 hr & After water washing - Monoclinic ZnP\textsubscript{2}, Zn\textsubscript{3}P\textsubscript{2}, NaCl \\
\hline
Na + Zn + Al + 2P (LiI+KI) & Ramp to 630 °C for 11hr; dwell for 72 hr & Before water washing -LiZnP, KI

After washing – Zn\textsubscript{3}P\textsubscript{2}, AlP \\
\hline
Na + Zn + Al + 2P & Ramp to 850 °C for 2hr; dwell for 2 hr; cool to 750 °C over 48hr; dwell for 24hr & NaZnAlP\textsubscript{2}, AlP \\
\hline
Na + Zn + Al + 2P (3AlCl\textsubscript{3 }+ NaCl) & Ramp to 800 °C for 12hr; dwell for 7 days & ZnCl\textsubscript{2}, NaCl + amorphous compounds \\
\hline
Na + Zn + In + 2P & Ramp to 850 °C for 2hr; dwell for 2 hr; ground and put in for second annealing (Ramp to 750 °C for 12hr; dwell for 72 hr) & NaZn\textsubscript{4}P\textsubscript{3}, InP \\
\hline
Na + Mg + In + 2P & Ramp to 700 °C for 12hr; dwell for 72 hr & InP, NaMgInP\textsubscript{2} \\
\hline
Na + Mg + In + 2P & Ramp to 850 °C for 2hr; dwell for 2 hr; cool to 750 °C over 48hr; dwell for 24hr & InP, NaMgInP\textsubscript{2}, In \\
\hline
Na + Mg + Ga + 2P & Ramp to 700 °C for 12hr; dwell for 72 hr & GaP, Mg\textsubscript{3}P\textsubscript{2} \\
\hline
Na + Mg + Ga + 2P & Ramp to 850 °C for 2hr; dwell for 2 hr; cool to 750 °C over 48hr; dwell for 24hr & GaP, Mg\textsubscript{3}P\textsubscript{2} + amorphous compounds \\
\hline
K + Zn + In + 2P & Ramp to 720 °C for 12hr; cool to 490 °C over 4hr; dwell for 72hr & InP, KZnInP\textsubscript{2}, KZn\textsubscript{4}P\textsubscript{3} \\
\hline
K + Zn + In + 2P & Ramp to 900 °C for 15hr; dwell for 72 hr & InP, KZnInP\textsubscript{2} \\
\hline
K + Zn + Al + 2P & Ramp to 850 °C for 2hr; dwell for 2 hr; cool to 750 °C over 48hr; dwell for 24hr & KZn\textsubscript{4}P\textsubscript{3}, AlP, KZnAlP\textsubscript{2}, Zn \\
\hline
\end{longtable}

\clearpage

\begin{table}[htbp]
\centering
\caption*{\textbf{Supplementary Table 8.}
Experimentally refined lattice parameters, densities,
and phase weight fractions of compounds \ch{KZnAlP2}, \ch{KZnInP2}, and \ch{NaMgInP2}.}

\small
\renewcommand{\arraystretch}{1.3}
\setlength{\tabcolsep}{5pt}

\begin{tabular}{lccccc}
\toprule
\textbf{Compound}
& $a$ (\AA)
& $c$ (\AA)
& $V$ (\AA$^3$)
& $\rho$ (g cm$^{-3}$)
& \textbf{Impurity (wt.\,\%)} \\
\midrule

\ch{KZnAlP2} & 3.9996(5) & 7.8929(8) & 109.345(16) & 2.932 & 5.9 \\

\ch{KZnInP2} & 4.13676(20) & 8.0797(3) & 119.742(6) & 3.869 & 0.5 \\

\ch{NaMgInP2} & 4.24053(30) & 7.2344(3) & 112.661(9) & 3.311 & 13 \\

\bottomrule
\end{tabular}
\end{table}

\clearpage

\begin{table}[htbp]
\centering
\caption*{\textbf{Supplementary Table 9.} Chemical potentials (eV) of constituent elements under P-poor and P-rich conditions.}
\begin{tabular}{l c c c c c c c c c}
\toprule
        & Na & Zn & Al & P \\
\midrule
P-poor  & -1.73 & -1.29 & -4.48 & -7.56 \\
P-rich  & -2.09 & -1.84 & -5.39 & -6.65 \\
\bottomrule
\end{tabular}
\end{table}

%% file: main.bbl
\begin{thebibliography}{10}

\bibitem{kirchartz2025state}
Thomas Kirchartz, Genghua Yan, Ye~Yuan, Brijesh~K Patel, David Cahen, and
  Pabitra~K Nayak.
\newblock The state of the art in photovoltaic materials and device research.
\newblock {\em Nature Reviews Materials}, 10(5):335--354, 2025.

\bibitem{wang2022cation}
Yongjie Wang, Se{\'a}n~R Kavanagh, Ignasi Burgu{\'e}s-Ceballos, Aron Walsh,
  David~O Scanlon, and Gerasimos Konstantatos.
\newblock Cation disorder engineering yields agbis2 nanocrystals with enhanced
  optical absorption for efficient ultrathin solar cells.
\newblock {\em Nature Photonics}, 16(3):235--241, 2022.

\bibitem{sun2024device}
Yuqi Sun, Si~Chen, Jun-Yu Huang, Yuh-Renn Wu, and Neil~C Greenham.
\newblock Device physics of perovskite light-emitting diodes.
\newblock {\em Applied Physics Reviews}, 11(4), 2024.

\bibitem{yuan2026long}
Zhenkun Yuan, Genevieve Amobi, Shaham Quadir, Smitakshi Goswami, Guillermo~L
  Esparza, Gideon Kassa, Gayatri Viswanathan, Joseph~T Race, Muhammad~R Hasan,
  Jack~R Palmer, et~al.
\newblock Long photoexcited carrier lifetime in a stable and earth-abundant
  zinc polyphosphide.
\newblock {\em arXiv preprint arXiv:2603.18263}, 2026.

\bibitem{kumar2023photodetector}
Manoj Kumar, Kuldeep~Singh Gour, and VN~Singh.
\newblock Photodetector performance limitations: Recombination or
  trapping---power exponent variation with the applied bias to rescue.
\newblock {\em Journal of materials research}, 38(7):1813--1823, 2023.

\bibitem{yuan2024discovery}
Zhenkun Yuan, Diana Dahliah, Muhammad~Rubaiat Hasan, Gideon Kassa, Andrew Pike,
  Shaham Quadir, Romain Claes, Cierra Chandler, Yihuang Xiong, Victoria
  Kyveryga, et~al.
\newblock Discovery of the zintl-phosphide bacd2p2 as a long carrier lifetime
  and stable solar absorber.
\newblock {\em Joule}, 8(5):1412--1429, 2024.

\bibitem{quadir2024low}
Shaham Quadir, Zhenkun Yuan, Guillermo~L Esparza, Sita Dugu, John~S Mangum,
  Andrew Pike, Muhammad~Rubaiat Hasan, Gideon Kassa, Xiaoxin Wang, Yagmur
  Coban, et~al.
\newblock Low-temperature synthesis of stable cazn2p2 zintl phosphide thin
  films as candidate top absorbers.
\newblock {\em Advanced Energy Materials}, 14(44):2402640, 2024.

\bibitem{kassa2025bacd2p2}
Gideon Kassa, Zhenkun Yuan, Muhammad~R Hasan, Guillermo~L Esparza, David~P
  Fenning, Geoffroy Hautier, Kirill Kovnir, and Jifeng Liu.
\newblock Bacd2p2: A promising impurity-tolerant counterpart of gaas for
  photovoltaics.
\newblock {\em Advanced Optical Materials}, page e03820, 2025.

\bibitem{dugu2026thin}
Sita Dugu, Shaham Quadir, Christopher~P Muzzillo, Zhenkun Yuan, Smitakshi
  Goswami, Xiaojing Hao, Jialiang Huang, Guillermo Esparza, Baptiste Julien,
  David Fenning, et~al.
\newblock Thin film synthesis of srzn2p2 with sri2 post-annealing for enhanced
  crystallinity and optoelectronic quality.
\newblock {\em arXiv preprint arXiv:2604.26995}, 2026.

\bibitem{esparza2026cacd2p2}
Guillermo~L Esparza, Zhenkun Yuan, Muhammad~Rubaiat Hasan, Yagmur Coban, Gideon
  Kassa, Tejas Nivarty, Darya Kamiyama, Vivek~Shastry Devalla, Jack~R Palmer,
  Dean Chen, et~al.
\newblock Cacd2p2: A visible-light absorbing zintl phosphide stable under
  photoelectrochemical water oxidation.
\newblock {\em Advanced Energy Materials}, page e05089, 2026.

\bibitem{yu2016selecting}
Zhengshan~Jason Yu, Mehdi Leilaeioun, and Zachary Holman.
\newblock Selecting tandem partners for silicon solar cells.
\newblock {\em Nature Energy}, 1(11):16137, 2016.

\bibitem{karade2025opportunities}
Vijay~C Karade, Mingrui He, Zhaoning Song, Abasi Abudulimu, Yeonwoo Park,
  Donghoon Song, Yanfa Yan, Jin~Hyeok Kim, Randy~J Ellingson, Jae~Ho Yun,
  et~al.
\newblock Opportunities and challenges for emerging inorganic
  chalcogenide--silicon tandem solar cells.
\newblock {\em Energy \& Environmental Science}, 18(14):6899--6933, 2025.

\bibitem{he2025top}
Mingrui He, Meng Zhang, Zhen Li, Xu~Liu, Kaiwen Sun, Ziheng Liu, and Xiaojing
  Hao.
\newblock Top cells for silicon-based tandem photovoltaics.
\newblock {\em Advanced Materials}, 37(40):2411858, 2025.

\bibitem{pike2025map}
Andrew Pike, Zhenkun Yuan, Gideon Kassa, Muhammad~Rubaiat Hasan, Smitakshi
  Goswami, Sita Dugu, Shaham Quadir, Andriy Zakutayev, Sage~R Bauers, Kirill
  Kovnir, et~al.
\newblock Map of the zintl am2pn2 compounds: Influence of chemistry on
  stability and electronic structure.
\newblock {\em Chemistry of Materials}, 37(13):4684--4694, 2025.

\bibitem{pike2026alloying}
Andrew Pike, Zhenkun Yuan, Muhammad~Rubaiat Hasan, Smitakshi Goswami, Krishanu
  Samanta, Miguel~I Gonzalez, Jifeng Liu, Kirill Kovnir, and Geoffroy Hautier.
\newblock Alloying to tune the bandgap of the am 2 pn 2 zintl compounds.
\newblock {\em Journal of Physics: Energy}, 8(1):015021, 2026.

\bibitem{jaffe1984theory}
JE~Jaffe and Alex Zunger.
\newblock Theory of the band-gap anomaly in ab c 2 chalcopyrite semiconductors.
\newblock {\em Physical Review B}, 29(4):1882, 1984.

\bibitem{di1997semiempirical}
F~Di~Quarto, C~Sunseri, S~Piazza, and MC~Romano.
\newblock Semiempirical correlation between optical band gap values of oxides
  and the difference of electronegativity of the elements. its importance for a
  quantitative use of photocurrent spectroscopy in corrosion studies.
\newblock {\em The Journal of Physical Chemistry B}, 101(14):2519--2525, 1997.

\bibitem{shatruk2019thcr2si2}
Michael Shatruk.
\newblock Thcr2si2 structure type: The ``perovskite'' of intermetallics.
\newblock {\em Journal of Solid State Chemistry}, 272:198--209, 2019.

\bibitem{sarkar2024bacu}
Arka Sarkar, Andrew~P Porter, Gayatri Viswanathan, Philip Yox, Rae~Ann Earnest,
  Jian Wang, Aaron~J Rossini, and Kirill Kovnir.
\newblock Bacu tp 2 (t= al, ga, in): a semiconducting black sheep in the thcr 2
  si 2 intermetallic family.
\newblock {\em Journal of Materials Chemistry A}, 12(17):10481--10493, 2024.

\bibitem{jain2013commentary}
Anubhav Jain, Shyue~Ping Ong, Geoffroy Hautier, Wei Chen, William~Davidson
  Richards, Stephen Dacek, Shreyas Cholia, Dan Gunter, David Skinner, Gerbrand
  Ceder, et~al.
\newblock Commentary: The materials project: A materials genome approach to
  accelerating materials innovation.
\newblock {\em APL materials}, 1(1), 2013.

\bibitem{horton2025accelerated}
Matthew~K Horton, Patrick Huck, Ruo~Xi Yang, Jason~M Munro, Shyam Dwaraknath,
  Alex~M Ganose, Ryan~S Kingsbury, Mingjian Wen, Jimmy~X Shen, Tyler~S Mathis,
  et~al.
\newblock Accelerated data-driven materials science with the materials project.
\newblock {\em Nature Materials}, 24(10):1522--1532, 2025.

\bibitem{sun2016thermodynamic}
Wenhao Sun, Stephen~T Dacek, Shyue~Ping Ong, Geoffroy Hautier, Anubhav Jain,
  William~D Richards, Anthony~C Gamst, Kristin~A Persson, and Gerbrand Ceder.
\newblock The thermodynamic scale of inorganic crystalline metastability.
\newblock {\em Science advances}, 2(11):e1600225, 2016.

\bibitem{hautier2012accuracy}
Geoffroy Hautier, Shyue~Ping Ong, Anubhav Jain, Charles~J Moore, and Gerbrand
  Ceder.
\newblock Accuracy of density functional theory in predicting formation
  energies of ternary oxides from binary oxides and its implication on phase
  stability.
\newblock {\em Physical Review B---Condensed Matter and Materials Physics},
  85(15):155208, 2012.

\bibitem{chen2021origin}
Wei Chen, Diana Dahliah, Gian-Marco Rignanese, and Geoffroy Hautier.
\newblock Origin of the low conversion efficiency in cu2znsns4 kesterite solar
  cells: the actual role of cation disorder.
\newblock {\em Energy \& Environmental Science}, 14(6):3567--3578, 2021.

\bibitem{greenaway2022zinc}
Ann~L Greenaway, Sijia Ke, Theodore Culman, Kevin~R Talley, John~S Mangum,
  Karen~N Heinselman, Ryan~S Kingsbury, Rebecca~W Smaha, Melissa~K Gish,
  Elisa~M Miller, et~al.
\newblock Zinc titanium nitride semiconductor toward durable
  photoelectrochemical applications.
\newblock {\em Journal of the American Chemical Society}, 144(30):13673, 2022.

\bibitem{cordell2022bandgap}
Jacob~J Cordell, Garritt~J Tucker, Adele Tamboli, and Stephan Lany.
\newblock Bandgap analysis and carrier localization in cation-disordered
  zngen2.
\newblock {\em APL Materials}, 10(1), 2022.

\bibitem{lany2017monte}
Stephan Lany, Angela~N Fioretti, Pawe{\l}~P Zawadzki, Laura~T Schelhas, Eric~S
  Toberer, Andriy Zakutayev, and Adele~C Tamboli.
\newblock Monte carlo simulations of disorder in znsn n 2 and the effects on
  the electronic structure.
\newblock {\em Physical Review Materials}, 1(3):035401, 2017.

\bibitem{ke2024first}
Sijia Ke, John~S Mangum, Andriy Zakutayev, Ann~L Greenaway, and Jeffrey~B
  Neaton.
\newblock First-principles studies of the electronic and optical properties of
  zinc titanium nitride: The role of cation disorder.
\newblock {\em Chemistry of Materials}, 36(7):3164--3176, 2024.

\bibitem{makin2019alloy}
Robert~A Makin, Krystal York, Steven~M Durbin, Nancy Senabulya, James Mathis,
  Roy Clarke, Nathaniel Feldberg, Patrice Miska, Christina~M Jones, Zihao Deng,
  et~al.
\newblock Alloy-free band gap tuning across the visible spectrum.
\newblock {\em Physical Review Letters}, 122(25):256403, 2019.

\bibitem{schnepf2020utilizing}
Rekha~R Schnepf, Jacob~J Cordell, M~Brooks Tellekamp, Celeste~L Melamed, Ann~L
  Greenaway, Allison Mis, Geoff~L Brennecka, Steven Christensen, Garritt~J
  Tucker, Eric~S Toberer, et~al.
\newblock Utilizing site disorder in the development of new energy-relevant
  semiconductors.
\newblock {\em ACS Energy Letters}, 5(6):2027--2041, 2020.

\bibitem{shockley1952statistics}
WTRW Shockley and WT~Read~Jr.
\newblock Statistics of the recombinations of holes and electrons.
\newblock {\em Physical review}, 87(5):835, 1952.

\bibitem{hall1952electron}
Re~N Hall.
\newblock Electron-hole recombination in germanium.
\newblock {\em Physical review}, 87(2):387, 1952.

\bibitem{queisser1998defects}
Hans~J Queisser and Eugene~E Haller.
\newblock Defects in semiconductors: some fatal, some vital.
\newblock {\em Science}, 281(5379):945--950, 1998.

\bibitem{blank2017selection}
Beatrix Blank, Thomas Kirchartz, Stephan Lany, and Uwe Rau.
\newblock Selection metric for photovoltaic materials screening based on
  detailed-balance analysis.
\newblock {\em Physical review applied}, 8(2):024032, 2017.

\bibitem{das2020deep}
Basita Das, Irene Aguilera, Uwe Rau, and Thomas Kirchartz.
\newblock What is a deep defect? combining shockley-read-hall statistics with
  multiphonon recombination theory.
\newblock {\em Physical Review Materials}, 4(2):024602, 2020.

\bibitem{bischoff2019adjustable}
Thomas Bischoff, Igor Reshetnyak, and Alfredo Pasquarello.
\newblock Adjustable potential probes for band-gap predictions of extended
  systems through nonempirical hybrid functionals.
\newblock {\em Physical Review B}, 99(20):201114, 2019.

\bibitem{savenije_revealing_2013}
Tom~J Savenije, Andrew~J Ferguson, Nikos Kopidakis, and Garry Rumbles.
\newblock Revealing the {Dynamics} of {Charge} {Carriers} in
  {Polymer}:{Fullerene} {Blends} {Using} {Photoinduced} {Time}-{Resolved}
  {Microwave} {Conductivity}.
\newblock {\em The Journal of Physical Chemistry C}, 117(46):24085--24103,
  October 2013.

\bibitem{reid_quantitative_2017}
Obadiah~G Reid, David~T Moore, Zhen Li, Dewei Zhao, Yanfa Yan, Kai Zhu, and
  Garry Rumbles.
\newblock Quantitative analysis of time-resolved microwave conductivity data.
\newblock {\em Journal of Physics D: Applied Physics}, 50(49):493002, November
  2017.

\bibitem{hempel_predicting_nodate}
Hannes Hempel, Tom~J. Savenjie, Martin Stolterfoht, Jens Neu, Michele Failla,
  Vaisakh~C. Paingad, Petr Ku{\v{z}}el, Edwin~J. Heilweil, Jacob~A. Spies,
  Markus Schleuning, Jiashang Zhao, Dennis Friedrich, Klaus Schwarzburg,
  Laurens~D.A. Siebbeles, Patrick Dörflinger, Vladimir Dyakonov, Ryuzi Katoh,
  Min~Ji Hong, John~G. Labram, Maurizio Monti, Edward Butler-Caddle, James
  Lloyd-Hughes, Mohammad~M. Taheri, Jason~B. Baxter, Timothy~J. Magnanelli,
  Simon Luo, Joseph~M. Cardon, Shane Ardo, and Thomas Unold.
\newblock Predicting {Solar} {Cell} {Performance} from {Terahertz} and
  {Microwave} {Spectroscopy}.
\newblock {\em Advanced Energy Materials}, (n/a):2102776, 2022.
\newblock \_eprint:
  https://onlinelibrary.wiley.com/doi/pdf/10.1002/aenm.202102776.

\bibitem{reid_conductivity_2026}
Obadiah~G. Reid and Bryon~W. Larson.
\newblock Conductivity {Spectroscopy} for {Investigation} and {Discovery} of
  {Photovoltaic} {Materials}.
\newblock {\em Chemical Reviews}, May 2026.
\newblock Publisher: American Chemical Society.

\bibitem{metzger2008long}
Wyatt~K Metzger, Ingrid~L Repins, and Miguel~A Contreras.
\newblock Long lifetimes in high-efficiency cu (in, ga) se2 solar cells.
\newblock {\em Applied Physics Letters}, 93(2), 2008.

\bibitem{li2022unveiling}
Jianjun Li, Jialiang Huang, Fajun Ma, Heng Sun, Jialin Cong, Karen Privat,
  Richard~F Webster, Soshan Cheong, Yin Yao, Robert~Lee Chin, et~al.
\newblock Unveiling microscopic carrier loss mechanisms in 12\% efficient
  cu2znsnse4 solar cells.
\newblock {\em Nature Energy}, 7(8):754--764, 2022.

\bibitem{zhang2020intrinsic}
Sam Zhang and Guifang Han.
\newblock Intrinsic and environmental stability issues of perovskite
  photovoltaics.
\newblock {\em Progress in Energy}, 2(2):022002, 2020.

\bibitem{senocrate2019thermochemical}
Alessandro Senocrate, Gee~Yeong Kim, Michael Gr{\"a}tzel, and Joachim Maier.
\newblock Thermochemical stability of hybrid halide perovskites.
\newblock {\em ACS Energy Letters}, 4(12):2859--2870, 2019.

\bibitem{pei2025stability}
Fengtao Pei, Qi~Chen, and Yan Jiang.
\newblock Stability of wide-bandgap perovskites for tandem applications: a
  review.
\newblock {\em Energy Material Advances}, 6:0172, 2025.

\bibitem{kresse1996efficiency}
Georg Kresse and J{\"u}rgen Furthm{\"u}ller.
\newblock Efficiency of ab-initio total energy calculations for metals and
  semiconductors using a plane-wave basis set.
\newblock {\em Computational materials science}, 6(1):15--50, 1996.

\bibitem{kresse1996efficient}
Georg Kresse and J{\"u}rgen Furthm{\"u}ller.
\newblock Efficient iterative schemes for ab initio total-energy calculations
  using a plane-wave basis set.
\newblock {\em Physical review B}, 54(16):11169, 1996.

\bibitem{kresse1993software}
G~Kresse and J~Furhmuller.
\newblock Software vasp, vienna (1999); kresse g. and hafner.
\newblock {\em Phys. Rev. B}, 47(R558), 1993.

\bibitem{perdew1996generalized}
John~P Perdew, Kieron Burke, and Matthias Ernzerhof.
\newblock Generalized gradient approximation made simple.
\newblock {\em Physical review letters}, 77(18):3865, 1996.

\bibitem{ong2013python}
Shyue~Ping Ong, William~Davidson Richards, Anubhav Jain, Geoffroy Hautier,
  Michael Kocher, Shreyas Cholia, Dan Gunter, Vincent~L Chevrier, Kristin~A
  Persson, and Gerbrand Ceder.
\newblock Python materials genomics (pymatgen): A robust, open-source python
  library for materials analysis.
\newblock {\em Computational Materials Science}, 68:314--319, 2013.

\bibitem{heyd2003hybrid}
Jochen Heyd, Gustavo~E Scuseria, and Matthias Ernzerhof.
\newblock Hybrid functionals based on a screened coulomb potential.
\newblock {\em The Journal of chemical physics}, 118(18):8207--8215, 2003.

\bibitem{kresse1999ultrasoft}
Georg Kresse and Daniel Joubert.
\newblock From ultrasoft pseudopotentials to the projector augmented-wave
  method.
\newblock {\em Physical review b}, 59(3):1758, 1999.

\bibitem{ganose2018sumo}
Alex~M Ganose, Adam~J Jackson, and David~O Scanlon.
\newblock sumo: Command-line tools for plotting and analysis of periodic* ab
  initio* calculations.
\newblock {\em Journal of Open Source Software}, 3(28):717, 2018.

\bibitem{broberg2018pycdt}
Danny Broberg, Bharat Medasani, Nils~ER Zimmermann, Guodong Yu, Andrew Canning,
  Maciej Haranczyk, Mark Asta, and Geoffroy Hautier.
\newblock Pycdt: A python toolkit for modeling point defects in semiconductors
  and insulators.
\newblock {\em Computer Physics Communications}, 226:165--179, 2018.

\bibitem{freysoldt2014first}
Christoph Freysoldt, Blazej Grabowski, Tilmann Hickel, J{\"o}rg Neugebauer,
  Georg Kresse, Anderson Janotti, and Chris~G Van~de Walle.
\newblock First-principles calculations for point defects in solids.
\newblock {\em Reviews of modern physics}, 86(1):253--305, 2014.

\bibitem{kumagai2014electrostatics}
Yu~Kumagai and Fumiyasu Oba.
\newblock Electrostatics-based finite-size corrections for first-principles
  point defect calculations.
\newblock {\em Physical Review B}, 89(19):195205, 2014.

\bibitem{buckeridge2014automated}
John Buckeridge, David~O Scanlon, Aron Walsh, and C~Richard~A Catlow.
\newblock Automated procedure to determine the thermodynamic stability of a
  material and the range of chemical potentials necessary for its formation
  relative to competing phases and compounds.
\newblock {\em Computer Physics Communications}, 185(1):330--338, 2014.

\bibitem{bruker2002bruker}
SAINT Bruker and SADABS SAINT.
\newblock Bruker axs inc.
\newblock {\em Madison, Wisconsin, USA}, 2002.

\bibitem{sheldrick2015crystal}
George~M Sheldrick.
\newblock Crystal structure refinement with shelxl.
\newblock {\em Crystal Structure Communications}, 71(1):3--8, 2015.

\bibitem{peters_shifting_2026}
Autumn~N. Peters, Persephone~A. Jordano, Jennifer~A. Taylor, Obadiah~G. Reid,
  and James~R. Neilson.
\newblock Shifting {Defect} {Self}-{Regulation} via {Disordered} {Vacancies} in
  {Hollow} {Tin} {Perovskites}.
\newblock {\em Chemistry of Materials}, March 2026.
\newblock Publisher: American Chemical Society.

\bibitem{comsol2024}
{COMSOL AB}.
\newblock {COMSOL Multiphysics v. 6.3}.
\newblock www.comsol.com, 2024.

\bibitem{setyawan2010high}
Wahyu Setyawan and Stefano Curtarolo.
\newblock High-throughput electronic band structure calculations: Challenges
  and tools.
\newblock {\em Computational materials science}, 49(2):299--312, 2010.

\end{thebibliography}
